\RequirePackage{silence} 
\input{t1lmss.fd}
\DeclareFontShape{T1}{lmss}{m}{sc}{<->ssub*lmr/m/sc}{}
\DeclareFontShape{T1}{lmss}{b}{sc}{<->ssub*lmr/b/sc}{}
\DeclareFontShape{T1}{lmss}{bx}{sc}{<->ssub*lmr/bx/sc}{}

\documentclass[a4paper,USenglish, autoref, cleveref, thm-restate, numberwithinsect, notab, nolineno]{socg-lipics-v2021}

\usepackage{tcolorbox}
\usepackage{xspace}
\usepackage{xcolor}
\usepackage[ruled]{algorithm}
\usepackage{algpseudocode}
\usepackage{siunitx}
\usepackage{asymptote}

\Crefname{observation}{Observation}{Observations}
\Crefname{case}{Case}{Cases}

\title{A Near Linear EPTAS for Square Packing in Polygonal Domains}

\author{Reilly Browne}{Department of Computer Science, Dartmouth College, Hanover, NH, USA}{reilly.browne.gr@dartmouth.edu}{https://orcid.org/0000-0003-3725-5245}{}
\author{Mayank Goswami}{Department of Computer Science, Queens College CUNY, New York}{mayank.goswami@qc.cuny.edu}{https://orcid.org/0000-0002-2111-3210}{Supported by National Science Foundation CCF-2503086}
\author{Prahlad Narasimhan Kasthurirangan}{Department of Applied Mathematics and Statistics, Stony Brook University, USA}{prahladnarasim.kasthurirangan@stonybrook.edu}{https://orcid.org/0000-0002-8518-7745}{Partially supported by the US Office of Naval Research under grant no. N00014-26-1-2088.}
\author{Joseph S. B. Mitchell}{Department of Applied Mathematics and Statistics, Stony Brook University, USA}{joseph.mitchell@stonybrook.edu}{[http://orcid.org/0000-0002-0152-2279]}{}
\author{Valentin Polishchuk}{Communications and Transport Systems, Linköping Univeristy, Sweden}{valentin.polishchuk@liu.se}{https://orcid.org/0000-0002-8292-2281}{}

\authorrunning{R. Browne, M. Goswami, P.N. Kasthurirangan, J.S.B. Mitchell, V. Polishchuk} 

\Copyright{Jane Open Access and Joan R. Public} 

\ccsdesc[500]{Theory of computation~Computational geometry}

\keywords{Packing, Efficient Polynomial Time Approximation Scheme, Fixed-Parameter Tractability} 

\EventEditors{John Q. Open and Joan R. Access}
\EventNoEds{2}
\EventLongTitle{42nd Conference on Very Important Topics (CVIT 2016)}
\EventShortTitle{CVIT 2016}
\EventAcronym{CVIT}
\EventYear{2016}
\EventDate{December 24--27, 2016}
\EventLocation{Little Whinging, United Kingdom}
\EventLogo{}
\SeriesVolume{42}
\ArticleNo{23}

\definecolor{darkgreen}{HTML}{1B4D3E}
\definecolor{gold}{HTML}{D4AF37}

\theoremstyle{claimstyle}
\newtheorem{case}{Case}[theorem]
\newtheorem{myclaim}{Claim}[theorem]

\hypersetup{
    colorlinks=true,       
    linkcolor=blue,        
    filecolor=magenta,     
    urlcolor=darkgreen,         
    citecolor=blue,       
}

\definecolor{seagreen}{RGB}{46,139,87}

\newcommand{\defproblem}[3]
{
	\begin{tcolorbox}[colback=lipicsLightGray,colframe=lipicsGray]
		\vspace{-1mm}
			\begin{tabular*}{\textwidth}{@{\extracolsep{\fill}}lr} #1   \\ \end{tabular*}
			{\bf{Input:}} #2  \\
			{\bf{Determine:}} #3
		\end{tcolorbox}
}

\newcommand{\eps}{\varepsilon}

\newcommand{\A}{\mathcal{A}}
\newcommand{\B}{\mathcal{B}}
\newcommand{\C}{\mathcal{C}}

\newcommand{\F}{\mathcal{F}}

\newcommand{\M}{\mathcal{M}}

\newcommand{\K}{\mathcal{K}}
\renewcommand{\S}{\mathcal{S}}
\renewcommand{\O}{\mathcal{O}}
\newcommand{\I}{\mathcal{I}}

\newcommand{\reals}{\mathbb{R}}
\newcommand{\extreals}{\overline{\mathbb{R}}}
\newcommand{\naturals}{\mathbb{N}}

\newcommand{\order}[2][]{\mathcal{O}_{#1}(#2)}
\newcommand{\nph}{\textup{\textsc{NP-Hard}}\xspace}
\newcommand{\npc}{\textup{\textsc{NP-Complete}}\xspace}

\newcommand{\yes}{\textup{\textsc{yes}}\xspace}
\newcommand{\no}{\textup{\textsc{no}}\xspace}

\newcommand{\nullpoint}{\textup{\texttt{null}}\xspace}
\newcommand{\emptypoint}{\textup{\texttt{empty}}\xspace}
\newcommand{\opt}{\textup{\textsc{opt}}\xspace}

\newcommand{\weaklyincreasing}{nc-increasing\xspace}
\newcommand{\weaklydecreasing}{nc-decreasing\xspace}

\newcommand{\dom}[2][]{\textup{\textsc{dom}}_{#1}(#2)\xspace}
\newcommand{\im}[1]{\textup{\textsc{im}}(#1)\xspace}

\newcommand{\proj}[3][\cdot]{\textup{\textsc{proj}}^{#3}_{#2}(#1)\xspace}
\newcommand{\sizeof}[1]{\textup{\textsc{comp}}(#1)}

\newcommand{\optpacking}{\S_{\opt}}
\newcommand{\instances}{\mathscr{I}}
\newcommand{\realization}[1][z]{\hat{\mathbf{#1}}}
\newcommand{\tokens}[1]{\tau(#1)}

\newcommand{\topfn}[2][]{\textup{\textsc{top}}_{#1}(#2)\xspace}
\newcommand{\botfn}[2][]{\textup{\textsc{bot}}_{#1}(#2)\xspace}
\newcommand{\leftfn}[2][]{\textup{\textsc{left}}_{#1}(#2)\xspace}
\newcommand{\rightfn}[2][]{\textup{\textsc{right}}_{#1}(#2)\xspace}

\newcommand{\topfngen}[3][\cdot]{\textup{\textsc{top}}^{#3}_{#2}(#1)\xspace}
\newcommand{\botfngen}[3][\cdot]{\textup{\textsc{bot}}^{#3}_{#2}(#1)\xspace}
\newcommand{\pseudotopfngen}[3][\cdot]{\widetilde{\textup{\textsc{top}}}^{#3}_{#2}(#1)\xspace}
\newcommand{\pseudobotfngen}[3][\cdot]{\widetilde{\textup{\textsc{bot}}}^{#3}_{#2}(#1)\xspace}

\newcommand{\SquarePacking}{\textup{\textsc{Square Packing}}\xspace}
\newcommand{\SquarePackingEstimate}{\textup{\textsc{Square Packing Estimation}}\xspace}
\newcommand{\DiscreteSquarePacking}{\textup{\textsc{Discrete Square Packing}}\xspace}

\newcommand{\DiscoMonTwoSAT}{\textup{\textsc{Disco}}-$\M$--\textup{\textsc{2SAT}}\xspace}
\newcommand{\AnnDiscoMonTwoSAT}{\textup{\textsc{Annotated Disco}}-$\M$--\textup{\textsc{2SAT}}\xspace}

\newcommand{\lmagroupmonotonicity}{{\hyperref[lma:group_monotonicity]{\textup{Group Monotonicity Lemma}}}\xspace}
\newcommand{\lmastrongmonotonicity}{{\hyperref[lma:strong_monotonicity]{\textup{Constraint Monotonicity Lemma}}}\xspace}
\newcommand{\lmamonotonicity}{{\hyperref[lma:weaker_monotonicity]{\textup{Monotonicity Lemma}}}\xspace}

\newcommand{\invintrabubble}
{{\hyperref[inv:invintrabubble]{\textup{Intrabubble Constraint Invariant}}}\xspace}

\newcommand{\invprojectionimage}{{\hyperref[inv:invprojectionimage]{\textup{Projection Invariant}}}\xspace}

\newcommand{\invnice}{{\hyperref[inv:invnice]{\textup{Nice Instance Invariant}}}\xspace}

\newcommand{\algdecomposeintocells}{{{\textup{\textsc{DecomposeIntoPerfectCells}}}}\xspace}

\newcommand{\algcomputechains}{{\textup{\textsc{ComputeBoundaryCurves}}}\xspace}
\newcommand{\algmakecont}{\textup{\textsc{MakeContinuous}}\xspace}

\newcommand{\algcomputepi}{\hyperref[alg:construct_pi]{\textup{\textsc{ComputeRealizations}}}\xspace}

\newcommand{\algcomputepseudotops}{\textup{\textsc{ComputePseudoTops}}\xspace}
\newcommand{\algretire}{\textup{\textsc{Retire}}\xspace}
\newcommand{\algcollision}{\textup{\textsc{Collide}}\xspace}
\newcommand{\algcleaning}{\textup{\textsc{Clean}}\xspace}
\newcommand{\algdisco}{\hyperref[alg:fpt_two_sat]{\textup{\textsc{Solve\DiscoMonTwoSAT}}}\xspace}
\newcommand{\algpreprocess}{\textup{\textsc{Preprocess}}\xspace}
\newcommand{\algremoveisolated}{\textup{\textsc{RemoveIsolated}}\xspace}
\newcommand{\algdoublevariables}{\textup{\textsc{DoubleVariables}}\xspace}
\newcommand{\algmakeinvertible}{\textup{\textsc{MakeInvertible}}\xspace}
\newcommand{\algmakenewleader}{\textup{\textsc{MakeLeadingVariable}}\xspace}

\newcommand{\mayank}[1]{}
\newcommand{\reilly}[1]{}

\definecolor{BrickRed}{rgb}{.72,0,0}
\def\EMPH#1{\emph{\textcolor{BrickRed} {#1}}}

\linenumbers

\begin{document}
\nolinenumbers
	\maketitle

\begin{abstract}
    Given a polygonal domain $P$ (possibly with holes) of $n$ vertices, \SquarePacking seeks to find the maximum number of axis-aligned interior-disjoint unit squares that can fit inside of $P$.

The problem was recently proved to be \nph even in the case of simple polygons due to Abrahamsen and Stade (FOCS 2024), who also ruled out an FPTAS. However, the best known approximation algorithm due to Hochbaum and Maas (JACM 1985) is a pseudopolynomial time approximation scheme (pseudo-PTAS) that is restricted to the case of \emph{orthogonal} polygons.

 In this work we resolve the complexity of \SquarePacking by giving a near-linear EPTAS for \emph{arbitrary polygonal domains}. Our algorithm reports an explicit set of at least $(1-\eps)\opt$ squares in time $\order[\eps]{n \log n + \opt}$. We also provide an algorithm that computes an estimate, $k\in [(1-\eps)\opt,\opt]$, of the maximum number of squares in time $\order[\eps]{n \log n}$. This is in stark contrast to \DiscreteSquarePacking{}, where we are additionally given a \emph{candidate} set of squares from which we need to select which ones to pack into $P$ --- a result by Marx (ESA 2005) rules out any EPTAS for \DiscreteSquarePacking.   
 

   We achieve our results via a reduction from \SquarePacking to several instances of \DiscoMonTwoSAT{}, a continuous constraint satisfaction program with arity two, in which the domains of the variables are a union of \emph{disconnected intervals} and the constraint functions are \textit{monotone} and \textit{semicontinuous}.
   A significant portion of this work is dedicated to proving that \DiscoMonTwoSAT{} is fixed-parameter tractable with respect to the number of variables and constraints, a result that may be of independent interest.

\end{abstract}

\section{Introduction}

In this paper we consider the following classical packing problem in computational geometry: How many axis-aligned unit squares can you pack into a polygon? 
Formally, we study:

\defproblem{\SquarePackingEstimate}{A polygon $P$ (possibly with polygonal holes) of total complexity $n$.}{The maximum number of interior-disjoint axis-aligned unit squares that can be packed into $P$.}

When the goal is to return a maximum packing (i.e., the placement of the squares), we call the problem \SquarePacking \reilly{Later we use this to refer to an instance $(P,k)$ of the decision version}. Proven to be \npc for polygons with holes~\cite{fowler1981optimal,el2009packing}, \SquarePackingEstimate was conjectured to be polynomial-time solvable for polygons without holes by Baur and Fekete~\cite{baur2001approximation}. Its complexity for polygons without holes remained open for two decades, posed as Problem 56 in The Open Problems Project~\cite{topp}. With the remarkable result by Abrahamsen and Stade~\cite{abrahamsen2024hardnesspackingcoveringpartitioning} showing that the problem is \nph for polygons without holes, the complexity of \SquarePackingEstimate is now marked as ``resolved''.

What about approximation algorithms for \SquarePackingEstimate? The reduction of Abrahamsen and Stade (\cite{abrahamsen2024hardnesspackingcoveringpartitioning}, Theorem 2.10) works even in a \EMPH{half-grid polygon} (an orthogonal polygon with vertices at half-integer coordinates\footnote{Like previous works, they study the equivalent problem of packing 2$\times$2 squares inside a an orthogonal polygon with integer coordinates.}) with unary coordinates, and hence rules out an FPTAS. Surprisingly, for arbitrary polygons, no result has been known prior to our work. For grid polygons (orthogonal polygons having vertices only at integer coordinates, in other words a polyomino), the only result is via an application of the shifting strategy of Hochbaum and Maass~\cite{Hochbaum}, who gave an $\beta^2 N^{\O({\varepsilon}^{-2})}$ time, $(1-\varepsilon)$-approximation algorithm  for the problem of \emph{packing a maximum number of $\beta \times \beta$ squares into a domain that is the union of $N$ unit squares of a grid}. Notice that in addition to the requirement that the domain is orthogonal, $N$ denotes the \emph{area} of the domain and therefore the above algorithm is a \emph{pseudo-PTAS}.  

A closely related problem is that of selecting a maximum independent set in the intersection graph of a collection of $n$ squares or rectangles. This is known to be NP-hard even for unit squares~\cite{fowler1981optimal}, and Agarwal, van Kreveld and Suri~\cite{AGARWAL1998209} provide a PTAS. While Marx~\cite{Marx2005} ruled out an EPTAS in the general setting (i.e., an arbitrary collection of squares), the seminal work by Hunt et al.~\cite{hunt1998nc} showed an EPTAS for the special case of $\lambda$-precision graphs, where all centers of squares are distance at least $\lambda$ apart. Using a different parameterization, Chan~\cite{CHAN200419} gave an algorithm running in time $\O(n \log n+ n \Delta^{\O(1/\varepsilon)})$ where $\Delta$ is the \emph{ply}, defined as the maximum number of squares a point can be in. The relevance of these works to our problem is as follows. Assume we are given with a half-grid polygon and have to pack unit squares. While the number of candidate squares in \SquarePacking is infinite, one can show that it is enough to place a discrete set of candidate squares with constant ply $\Delta=O(1)$, or separation $\lambda=0.5$. However, even after reducing, the number of candidate squares is still roughly $\Omega(N)$ where $N$ is the area of the polygon (as in the Hochbaum-Maass result), and so this translates to a better runtime of $\O(N 2^{\O(1/\varepsilon)})$ for \SquarePackingEstimate in half-grid polygons.

This dependence on $N$ even for unit squares in orthogonal half-grid polygons leaves a large gap in our understanding of \SquarePackingEstimate: for an arbitrary, i.e., non-orthogonal, polygon with $n$ vertices, the best result one can hope for is an EPTAS, but we do not even know a PTAS for half-grid polygons without holes. 

We will study arbitrary polygonal domains (possibly with holes) of total complexity $n$, and assume all vertices have integer coordinates. We will aim to pack unit squares, and our results can easily be extended to packing $\ell \times \ell $ squares for any integer $\ell \geq 1$.


\vspace{2mm}\noindent\textbf{Our Result.} In this work we \emph{completely resolve the algorithmic complexity of \SquarePackingEstimate in the most general setting}: we provide an EPTAS for arbitrary polygons with holes, i.e., a $(1-\varepsilon)$ approximation algorithm with runtime $\O(f(\varepsilon)n\log n)$ for a computable function $f$. We also give an analogous result for \SquarePacking with $n\log n$ replaced by $n\log n+\opt$ in the runtime, where \opt denotes the number of squares in an optimal packing. Since the result by Abrahamsen and Stade \cite{abrahamsen2024hardnesspackingcoveringpartitioning} rules out an FPTAS, a near-linear EPTAS is the best we can hope for, up to the $\log n$ factor. 


\vspace{2mm}\noindent\textbf{Our approach.} Denote by $L$ the diameter of the polygonal domain $P$. Our first result is the following algorithm that is fixed-parameter tractable (FPT) in $L$. Observe that $\opt = \O(L^2)$.




\begin{restatable}{theorem}{fpttheorem}
\label{thm:fpt}
There is an algorithm for \SquarePacking that runs in $2^{\O(L^2 \log L)}n\log n$ time.
\end{restatable}

The above theorem is achieved by reducing \SquarePacking in $P$ to $2^{\O(L^2)}$ many instances of a special continuous constraint satisfaction problem, that we term  \DiscoMonTwoSAT. Intuitively, these problems have variables that can take values in a union of \emph{disjoint} intervals in $\mathbb{R}$ (i.e. \emph{disco}nnected intervals), and constraints of arity 2, but each constraint is represented (roughly) by a polyline. Every obtained instance of \DiscoMonTwoSAT problem has $\O(L^2)$ variables and $\O(L^2)$ constraints, and the ``complexity'' of a variable (the number of intervals in its domain) or constraint (the number of polylines in its representation) is bounded by $n$ (the number of vertices of the polygon). The bulk of effort in this paper is to show how to solve such an instance in $((L^2)^{\O(L^2)})n \log n = 2^{\O(L^2 \log L)}n\log n$ time. Multiplying the run time of each instance by the number of instances only changes the constant in $\O$, obtaining the above theorem.

We then show how to extend the FPT($L$) algorithm to get an EPTAS (with no dependence on $L$) by adapting a recently proposed technique in~\cite{socg26}. This technique decomposes $P$ into ``vertex-dense'' regions where we solve \SquarePacking explicitly, and ``vertex-sparse''  regions where we solve it implicitly. Applying this technique, we obtain the following.


\begin{restatable}{theorem}{eptastheoremestimate}
\label{thm:eptastheoremestimate}
There is an EPTAS for \SquarePackingEstimate that runs in $2^{\O(\frac{1}{\eps^2} \log \frac{1}{\eps})} n \log n$ time.
\end{restatable}

If our interest is in explicitly constructing these square positions, then the algorithm can be minimally modified to report these explicitly.

\begin{restatable}{theorem}{eptastheoremexplicit}
\label{thm:eptastheoremexplicit}
There is an EPTAS for \SquarePacking that runs in $2^{\O(\frac{1}{\eps^2} \log \frac{1}{\eps})} (n \log n + \opt)$ time.
\end{restatable}


\section{Technical Overview}
Recall that $L$ denotes the diameter of $P$. We first target the FPT($L$) algorithm in Theorem~\ref{thm:fpt}. We will achieve this by reducing \SquarePacking to a collection of a special type of constraint satisfaction programs in Section~\ref{sec:overview_cells}. We then show how to solve such programs in Section~\ref{sec:overview_CSP}. Finally, Section~\ref{sec:overvieweptas} shows how to obtain Theorems~\ref{thm:eptastheoremestimate}~and~\ref{thm:eptastheoremexplicit} by combining Theorem~\ref{thm:fpt} with an application of the sparse-regions technique. For the sake of completeness, we also discuss where existing techniques fall short in Section~\ref{sec:refutations}.

\subsection{Reducing to a constraint satisfaction program}\label{sec:overview_cells}
Consider the decision problem $(P,k)$ of \SquarePacking: Can we pack $k$ disjoint unit squares in $P$? If we are able to solve this decision version in FPT($L$) time, then, since $k = O(L^2)$, we can solve \SquarePackingEstimate in FPT($L$) time too, obtaining Theorem~\ref{thm:fpt}. We will refer to this decision problem as \EMPH{\SquarePacking with $k$ squares}.

We start by reducing \SquarePacking with $k$ squares to a set of \EMPH{continuous constraint satisfaction program (CCSP)} instances. A CCSP (we use the definition in \cite{stadeartgallery}) consists of a set of variables $Z$ and a set of constraints $\K$, where each variable $z \in Z$ can take on a value within $\mathbb{R}$ and each constraint defines a relationship between one or more variables, restricting which value assignments are compatible with each other. We are particularly concerned with programs, refered to as \EMPH{2CCSPs}, that have \EMPH{arity} 2, meaning that each constraint in $\K$ relates at most 2 variables. 

In particular, we focus on \emph{2CCSPs} whose constraints, for two variables $x,y\in Z$, have the form $y \leq f(x)$ or $y \geq f(x)$, for a constraint function $f$ defined on the \EMPH{domain} of $x$, denoted \EMPH{$\dom{x}$}. For our purposes, each $\dom{x}$ is a disjoint union of {closed} intervals within $\mathbb{R}$. (We can think of the domains as arity 1 constraints.)

\begin{figure}[ht]
    \centering
    \includegraphics[width=0.6\linewidth,page=19]{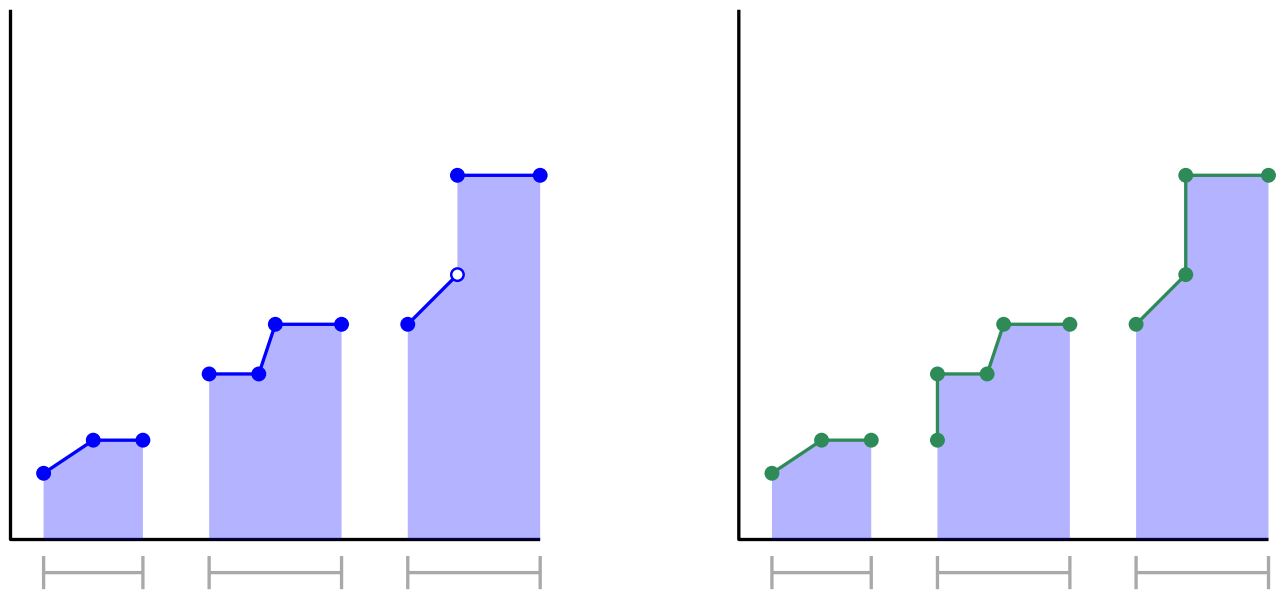}
    \caption{A monotone function $f$ with permissive discontinuity. Right: We can represent $y \leq f(x)$ with a collection of polygonal chains.}
    \label{fig:vertical_closure}
\end{figure}

Before we define the specific family of 2CCSP to which we are able to reduce \SquarePacking, we need to describe our notion of \EMPH{permissive discontinuity}.
Informally, it means that for a constraint $y \leq f(x)$, any discontinuities in $f$ can only permit $y$ to take on more values.
More formally, consider $a \in \dom{x}$.
If $\lim_{\hat{x} \to a^+} f(\hat{x}) \neq \lim_{\hat{x} \to a^-} f(\hat{x})$, then $f(a)$ must be equal to the \emph{larger} of the two limits.
In contrast, for constraints of the form $y \geq f(x)$, the $f(a)$ must be equal to the \emph{smaller} of the two limits\footnote{In other words, constraints of the the form $y \leq f(x)$ are \textit{upper semicontinuous} while constraints of the the form $y \geq f(x)$ are \textit{lower semicontinuous}; see, for example, Rudin~\cite{rudin1987real}.}. We give an example in Figure~\ref{fig:vertical_closure}.

Furthermore, our constraints are assumed to be monotone and piecewise linear.
Crucially, we cannot assume that our functions are \emph{bijective}, an important distinction from similar work by Stade \cite{stadeartgallery}. In \cite{stadeartgallery}, the author is concerned with solving a 2CCSPs version they call $\M$-2SAT where the constraint functions are monotone and piecewise \emph{fractional} linear (a generalization of linear). Instead we define a new variant, \EMPH{\DiscoMonTwoSAT}, which allows for \emph{disconnected variable domains} and \emph{discontinuous} monotone (``{\sc Disco}-$\M$") constraint functions that are piecewise linear.
 
\textbf{Disconnected $\M$-2SAT} (\DiscoMonTwoSAT): Given a set of variables $Z$ such that for all $z\in Z$, $\dom{z}$ is a union of closed intervals in $\mathbb{R}$ and a set of arity 2 constraints $\K$ of the form $z \leq f(z')$ such that every constraint function $f$ is monotone, piecewise linear, and is permissively discontinuous, decide whether there is an assignment of real values to $Z$ such that every constraint in $\K$ is satisfied. 


For each $z \in Z$, we use $\sizeof{\dom{z}}$ (the \EMPH{complexity of $\dom{z}$}) to denote the number of interval endpoints in $\dom{z}$; the \EMPH{complexity of $Z$}, $\sizeof{Z}$, is $\sum_{z \in Z} \sizeof{\dom{z}}$.  
Similarly, we use $\sizeof{f}$, for a constraint $f \in \K$, to denote the \EMPH{complexity of the constraint}; i.e., $\sizeof{f}$ is the number of vertices in the collection of polylines representing $f$.
The \EMPH{complexity of $\K$}, $\sizeof{\K}$, is defined to be $\sum_{f \in \K} \sizeof{f}$.  
Finally, the \EMPH{complexity of the instance $(Z,\K)$} (or succinctly the \EMPH{total complexity}) is denoted by $\sizeof{Z,\K}$; $\sizeof{Z,\K} := \sizeof{Z} + \sizeof{\K}$.

\vspace{2mm}\noindent\textbf{Parameters of Disconnected $\M$-2SAT.} For an instance $(Z,\K)$ of \DiscoMonTwoSAT, we use $k$ to denote the number of constraints and $n$ to denote its total complexity; i.e., \EMPH{$k = |\K|$} and \EMPH{$n = \sizeof{Z,\K}$}.

For readers familiar with algorithms for $\M$-2SAT, we refer to Section~\ref{sec:refutations} where we outline why new algorithms are needed to solve \DiscoMonTwoSAT. We will describe our algorithm for \DiscoMonTwoSAT soon, but first we show the reduction.

\begin{figure}[ht]
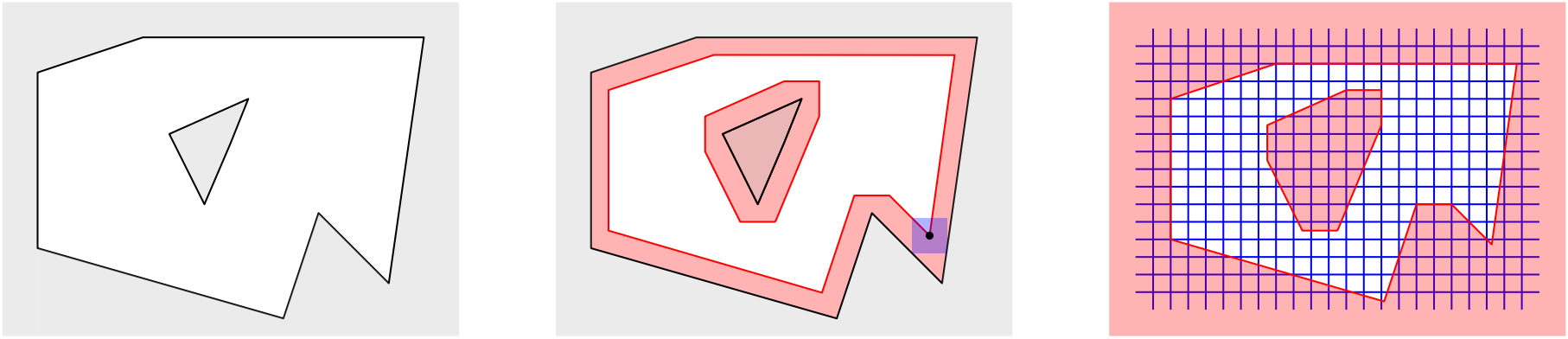

    \centering
    \includegraphics[width=0.25\linewidth,page=2]{packing_figures.pdf}
    \hspace{0.5cm}
    \includegraphics[width=0.25\linewidth,page=3]{packing_figures.pdf}
    \hspace{0.5cm}
    \includegraphics[width=0.25\linewidth,page=4]{packing_figures.pdf}
    \caption{Left: A polygonal domain $P$. Middle: The feasible packing region $F$ in white. A unit square (drawn blue) centered on $\partial F$ touches $\partial P$. Right: A half-unit-square grid overlaid on $F$.}
    \label{fig:minkowski_overview}
\end{figure}

\paragraph*{Perfect cells}
To show that \SquarePacking can be reduced to a set of instances of \DiscoMonTwoSAT, we first consider the ``configuration space'' associated with placing a single unit square within $P$: we construct the \emph{feasible packing region}, $F$, of $P$ (defined more formally in Section~\ref{sec:decomposition_into_perfect_cells}), which represents the set of all positions of the center of a unit square that lies within $P$; see Figure~\ref{fig:minkowski_overview}, \textit{Middle}. Our first type of constraint requires that every square of our solution resides inside the \emph{feasible packing region}.

\begin{figure}[ht]
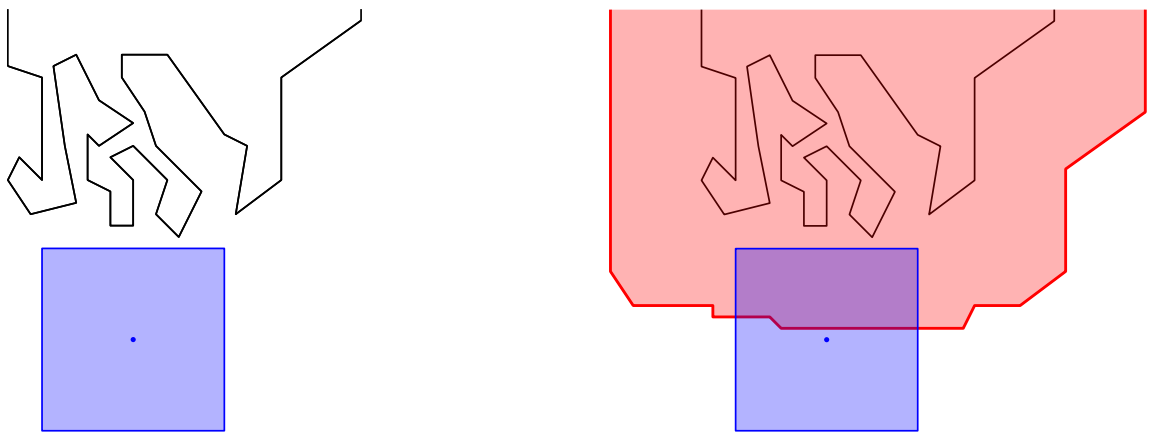

    \centering
    \includegraphics[height=0.2\linewidth,page=56]{reilly_figs.pdf}
    \hspace{.1\linewidth}
    \includegraphics[height=0.2\linewidth,page=57]{reilly_figs.pdf}
    \caption{Left: a square that lies below a jagged section of $\partial P$, Right: The feasible packing region $F$ is much less jagged}
    \label{fig:jagged_smooth}
\end{figure}

While at larger scales $F$ looks very similar to $P$, locally it can be significantly ``smoother'' than $P$, which might be ``jagged'' (as in Figure~\ref{fig:jagged_smooth}), since unit squares cannot fit within ``small cracks''. More formally, this local property gives us an important structural result: For any \textit{half-unit} square $S' \subset \mathbb{R}^2$ , the region $S' \cap F$ can be split into 9 subregions such that each subregion $C$ can be represented with two \emph{monotone, piecewise linear, and permissively discontinuous constraints} on the $x$- and $y$-coordinates. This allows us to overlay a half-integer grid (as in the right subfigure of Figure~\ref{fig:minkowski_overview}), and do na\"{i}ve guessing of which cells of the domain contain square centers. For a domain of diameter $L$, there are at most $2^{\O(L^2)}$ guesses. Each guess gives us an instance of \DiscoMonTwoSAT, whose variables will be the $x$ and $y$ coordinates of the guessed square centers.

\begin{figure}
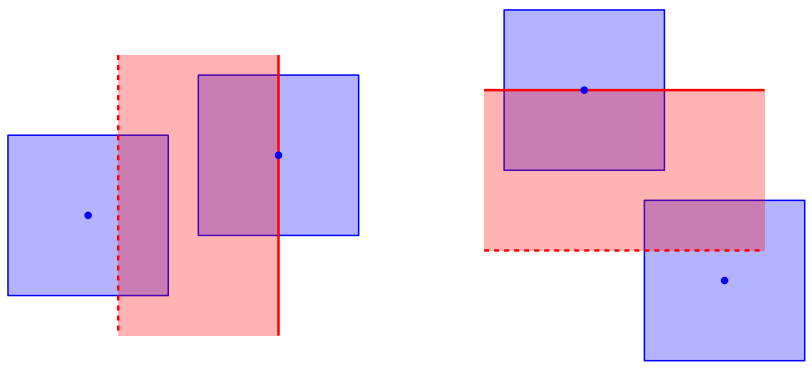

    \centering
    \includegraphics[width=0.2\linewidth,page=58]{reilly_figs.pdf}
    \includegraphics[width=0.2\linewidth,page=59]{reilly_figs.pdf}
    \caption{Left: Two squares separated in the $x$-direction. Right: Two squares separated in the $y$-direction}
    \label{fig:bumping_overview}
\end{figure}

\paragraph*{Bumping constraints and formalizing as Disconnected $\M$-2SAT} After establishing constraints to make sure that each square fits inside of $P$, it remains to ensure that the $k$ squares are interior-disjoint. This is equivalent to making sure that either their centers' $x$-coordinates differ by at least 1, or their centers' $y$-coordinates differ by at least 1, or both; see Figure~\ref{fig:bumping_overview}.

This constraint, via guessing, is also a \emph{monotone, piecewise linear, and permissively discontinuous constraint}, as it can be represented with $x \leq x' - 1$, $x \geq x'+1$, $y \leq y' -1$ or $y \geq y'+1$. We refer to these as \emph{bumping constraints}, and they complete the reduction to \DiscoMonTwoSAT with respect to $L$. 

\begin{restatable}{lemma}{equivalentToSquarePacking}\phantomsection\label{lma:equivalent_to_square_packing}
    Given an instance $(P,k)$ of \SquarePacking, there is a collection $\instances$ of instances of \DiscoMonTwoSAT,  each with $k$ constraints and complexity at most $n$, such that:
    \begin{enumerate}[(i)]
        \item $(P,k)$ is a \yes instance of \SquarePacking if, and only if, there exists an instance $I \in \instances$ that is a \yes instance of \DiscoMonTwoSAT,
        \item $|\instances| \in 2^{\order{L^2}}$, and
        \item $\instances$ can be constructed in $2^{\order{L^2}}\cdot n \log{n}$ time.
    \end{enumerate}
\end{restatable}

In the next section, we will show how to solve \DiscoMonTwoSAT, and if the instance is a \yes instance, also return a satisfying assignment to the variables, in $k^{\O(k)}n \log n$ time (Theorem~\ref{thm:monotwosatfpt}). The above lemma combined with the fact that $k \leq \opt =\O(L^2)$ yields Theorem~\ref{thm:fpt}.



\subsection{Solving the constraint satisfaction program in FPT time}\label{sec:overview_CSP}
Our goal is to show that \DiscoMonTwoSAT admits a fixed-parameter tractable algorithm with the following properties:
\begin{restatable}{theorem}{discfpttheorem}\phantomsection\label{thm:monotwosatfpt}
There is an algorithm which, given an instance $(Z,\K)$ of \DiscoMonTwoSAT, determines if it is a \yes instance or a \no instance in $k^{\order{k}} \cdot n \log{n}$ time.
\end{restatable}

We will first perform a preprocessing step where we modify a given instance $(Z,\K)$ of \DiscoMonTwoSAT to obtain an equivalent instance $(Z',\K')$ of \DiscoMonTwoSAT where:
\begin{enumerate}[(i)]
    \item $|Z'| \leq 2 \cdot |\K'| + 1$, and
    \item There is at most one constraint $f$ between two variables $z$ and $w$ of $Z'$ in $\K'$ of the form $w \leq f(z)$ and at most one constraint $f$ of the form $w \geq f(z)$.
\end{enumerate}

We will refer to instances with the above two properties as \EMPH{nice instances}.
This preprocessing is for notational ease\footnote{This preprocessing step is unnecessary for the \DiscoMonTwoSAT instances that we get through \SquarePacking; they will all have these properties already.}
as it allows to state runtimes in terms of $n$ and $k$ (like in Theorem~\ref{thm:fpt}) without referring to $|Z|$.
Moreover, if there is a constraint $f$ between $z$ and $w$ of the form $w \leq f(z)$; it is \textit{the only} constraint of this form.  
We use \EMPH{$\topfngen{z}{w}$} to denote this constraint.
The constraint of the form $w \geq f(z)$ is denoted by \EMPH{$\botfngen{z}{w}$}.
In Section~\ref{sec:fpt_preprocessing}, we describe an algorithm \EMPH{\algpreprocess} which, given an instance $(Z,\K)$ of \DiscoMonTwoSAT, produces an equivalent nice instance $(Z',\K')$ of \DiscoMonTwoSAT.
We also show that (i) the complexity of $(Z',\K')$ is within a constant factor of that of $(Z,\K)$ (Lemma~\ref{lma:preprocessing_fpt_comp}), and (ii)~\algpreprocess runs in $\order{n \log{n}}$ time (Lemma~\ref{lma:preprocessing_fpt_time}).
Henceforth, we assume that the given instance $(Z,\K)$ of \DiscoMonTwoSAT is \textit{nice}.

\begin{remark}\label{rmk:binary_search_overview}
    We will assume (after an $n \log n$ preprocessing) that the domains of variables and constraints are stored as sorted interval endpoints, determining if a given $c \in \reals$ is in their domains takes $\order{\log{n}}$ time using binary search\footnote{Since we are working in the real RAM model, the bit complexity of $c$ does not factor into the running time of the binary search.}.
    Given a $c \in \dom{f}$ where $f \in \K$, note that we can also compute $f(c)$ in $\order{\log{n}}$ time:
    Use binary search to determine the endpoints of the interval of $\dom{f}$ that $c$ lies in; $f(c)$ is obtained by linearly interpolating the values of $f$ at these endpoints.
    This also allows us to determine, given a $c' \in \reals$, if $c' \leq f(c)$ or if $c' \geq f(c)$ in $\order{\log{n}}$ time.
\end{remark}

For a variable $z \in Z$, recall that \EMPH{$\hat{z}$} denotes a \EMPH{realization of $z$}: $\hat{z}$ is simply a real number that we assign to $z$.
We let \EMPH{$\realization[z]$} denote a \EMPH{realization vector} (or simply a \EMPH{realization of $Z$} or \EMPH{realization of the instance}); $\realization[z]$ is an element of $\reals^{|Z|}$ which assigns a value $\hat{z}$ to each $z \in Z$.
A realization vector $\realization[z]$ is a \EMPH{feasible solution} of $(Z,\K)$ if:
\begin{enumerate}[(i)]
    \item $\realization[z]$ \EMPH{respects} the domains of every variable in $Z$ --- i.e., for every $z \in Z$, the value $\hat{z}$ assigned by $\realization[z]$ to $z$ is in $\dom{z}$.
    \item $\realization[z]$ \EMPH{respects} the domains of every constraint in $\K$ --- i.e., for every constraint $f \in \K(z,w)$\footnote{Recall that $\K(z,w) \subseteq \K$ denotes the set of constraints between variables $z$ and $w$.} of the form $w \leq f(z)$ or $w \geq f(z)$, the value $\hat{z}$ assigned by $\realization[z]$ to $z$ is in $\dom{f}$.
    \item $\realization[z]$ \EMPH{satisfies} every constraint in $\K$ --- i.e., for every constraint $f \in \K$ of the form $w \leq f(z)$ (resp. $w \geq f(z)$), the tuple $(\hat{z},\hat{w})$ assigned by $\realization[z]$ to $z$ and $w$ satisfies $\hat{w} \leq f(\hat{z})$ (resp. $\hat{w} \geq f(\hat{z})$).
\end{enumerate}
 
\begin{figure}[ht]
    \centering
    \includegraphics[width=0.5\linewidth,page=65]{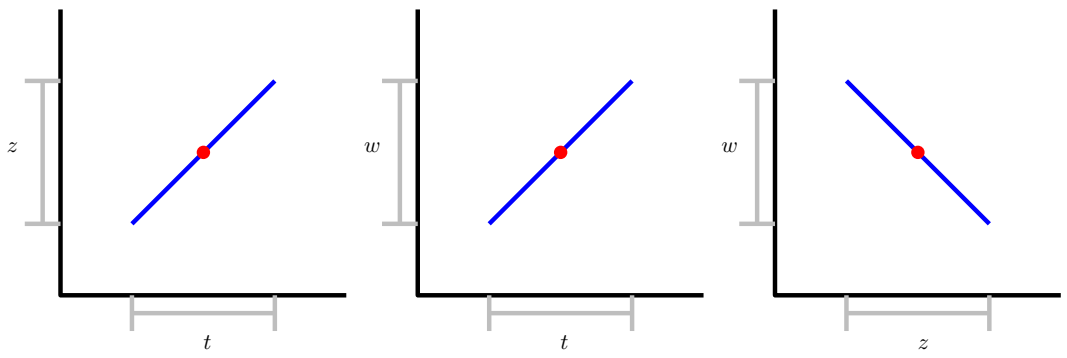}
    \caption{An instance where no singular variable can reach its maximum value in an optimal solution. Constraints: $z = t$, $w=t$, $w = -z$, only solution is 0.}
    \label{fig:noretire}
\end{figure}

\vspace{2mm}\noindent\textbf{Finding a feasible solution.} To determine if an instance $(Z,\K)$ of \DiscoMonTwoSAT is a \yes instance, we need to find a feasible solution $\realization[z]$ of $(Z,\K)$ or prove that no such realization exists. We consider a critical position argument. If we can move a variable $t \in Z$ to its maximum value in $\dom{t}$, we do so, and this reduces the number of variables in our instance. However, as Figure~\ref{fig:noretire} shows, there exist instances of \DiscoMonTwoSAT such that \emph{there is no feasible solution where any variable achieves its maximum value}! This requires us to look for feasible solutions where possibly all variables take values in the interior of their domains. We will move $t$ as much as possible, until we hit a constraint with another variable $z$: we will now form a \emph{bubble} comprising of $t$ and $z$, and the values of $z$ and $t$ will be determined by each other, i.e., there is only one degree of freedom in the bubble. We keep growing the bubble, either moving a variable to its maximum value (in the reduced instance), or absorbing a variable into the bubble.

\vspace{2mm}\noindent\textbf{Bubbles and Leaders.} It is useful to define \AnnDiscoMonTwoSAT.
Formally, an input to \EMPH{\AnnDiscoMonTwoSAT} is a four-tuple $(Z,\K,M,t)$ where:
\begin{enumerate}[(i)]
    \item $(Z,\K)$ is an instance of \DiscoMonTwoSAT,
    \item $M \subseteq Z$ and $M \neq \emptyset$. The set $M$ is referred to as the \EMPH{bubble},\label{prop:bubble_non_empty_overview}
    \item $t \in M$. The variable $t$ is called the \EMPH{leading variable} of the bubble, and\label{prop:leader_overview}
    \item For every $w \in M \setminus \{t\}$, there is a function $\proj{t}{w}$ (called the \EMPH{projection function}) such that both constraints $w \leq \proj[t]{t}{w}$ and $w \geq \proj[t]{t}{w}$ between $w$ and $t$ are in $\K$.\label{prop:proj_overview}
\end{enumerate} 

An algorithm for \AnnDiscoMonTwoSAT must return \yes iff there is a realization of the variables in $M$ and $Z \setminus M$ that together satisfy the instance $(Z,\K)$. Clearly, any such realization gives a \yes realization $\realization[z]$ of $(Z,\K)$, and vice-versa. 

\begin{figure}[ht]
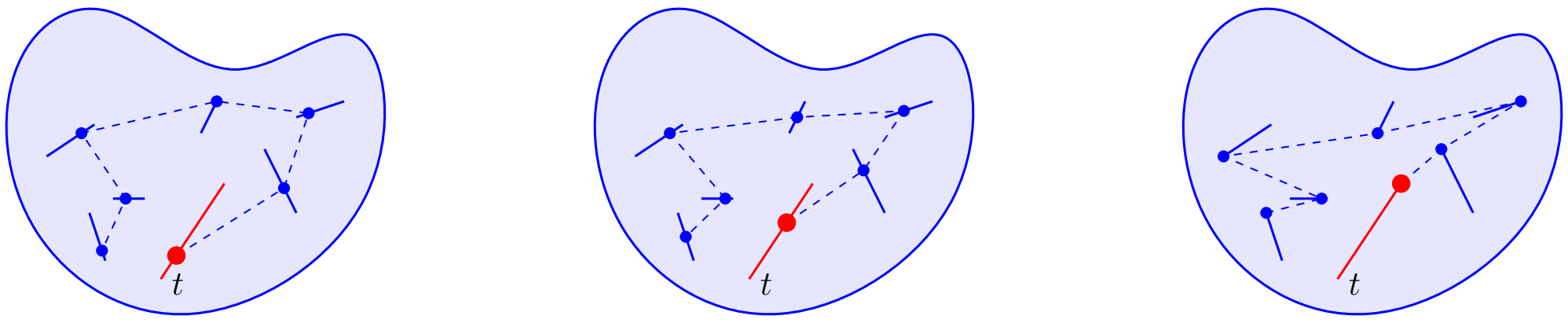

    \centering
    \includegraphics[width=0.23\linewidth,page=37]{packing_figures.pdf}
    \hspace{1.5cm}
    \includegraphics[width=0.23\linewidth,page=27]{packing_figures.pdf}
    \hspace{1.5cm}
    \includegraphics[width=0.23\linewidth,page=28]{packing_figures.pdf}
    
    \caption{A bubble $M$ with the \emph{leading variable} $t$ in red. Moving the \emph{leading variable} $t$ tells us the value of all variables in $M$.}
    \label{fig:bubble_repeat_overview}
\end{figure}

\begin{remark}\label{rmk:proj_equal_overview}
The non-empty requirement for the bubble in Property (\ref{prop:bubble_non_empty_overview}) ensures that Property (\ref{prop:leader_overview}) is well-defined.
Property (\ref{prop:proj_overview}) of the instance $(Z,\K,M,t)$ can be interpreted in the following sense: Given an assignment $\hat{t}$ to the leading variable $t$, a variable $w \in M \setminus \{t\}$ must be assigned $\hat{w} = \proj[\hat{t}]{t}{w}$.
In other words, the bubble $M$ has one \textit{degree of freedom}
See Figure~\ref{fig:bubble_repeat_overview} for an illustration.
For ease of notation moving forward, we define $\proj{t}{t}$ to be the identity function.  
\end{remark}

\vspace{2mm}\noindent\textbf{The Algorithm.} Our algorithm \algdisco solves \DiscoMonTwoSAT by constructing a finite (and ``small'') collection $\Pi$ of realizations of $Z$ using the subroutine \algcomputepi: \algcomputepi returns a set $\Pi$ of potentially satisfying realizations for \AnnDiscoMonTwoSAT. \algdisco then checks if any $\realization[z] \in \Pi$ is a feasible solution of $(Z,\K)$.

Thus, \algcomputepi is the technical backbone of our algorithm. We will show that \algcomputepi correctly provides, in time $k^{\O(k)}\cdot n \log n$, a set $\Pi$ of $k^{\O(k)}$ many realizations that contain all satisfying assignments of $(Z,\K)$. This would then establish Theorem~\ref{thm:monotwosatfpt}.

\begin{algorithm}[ht]
\caption{\algdisco}
\begin{algorithmic}[1]
\State \textbf{Input:} An instance $(Z,\K)$ of \DiscoMonTwoSAT.
\State \textbf{Output:} \yes if $(Z,\K)$ is a \yes instance of \DiscoMonTwoSAT and \no otherwise. 

\State $t \gets$ first element of $Z$.
\State $M \gets \{t\}$.
\State $\Pi \gets \algcomputepi(Z,\K,M,t)$.
\For{$\realization[z] \in \Pi$}
    \If{$\realization[z]$ is a feasible solution of $(Z,\K)$}
        \State \Return \yes.
    \EndIf
\EndFor
\State \Return \no.
\end{algorithmic}
\end{algorithm}

\paragraph*{Overview of ComputeRealizations}

\begin{figure}[ht]
    \centering
    \includegraphics[width=\linewidth,page=38]{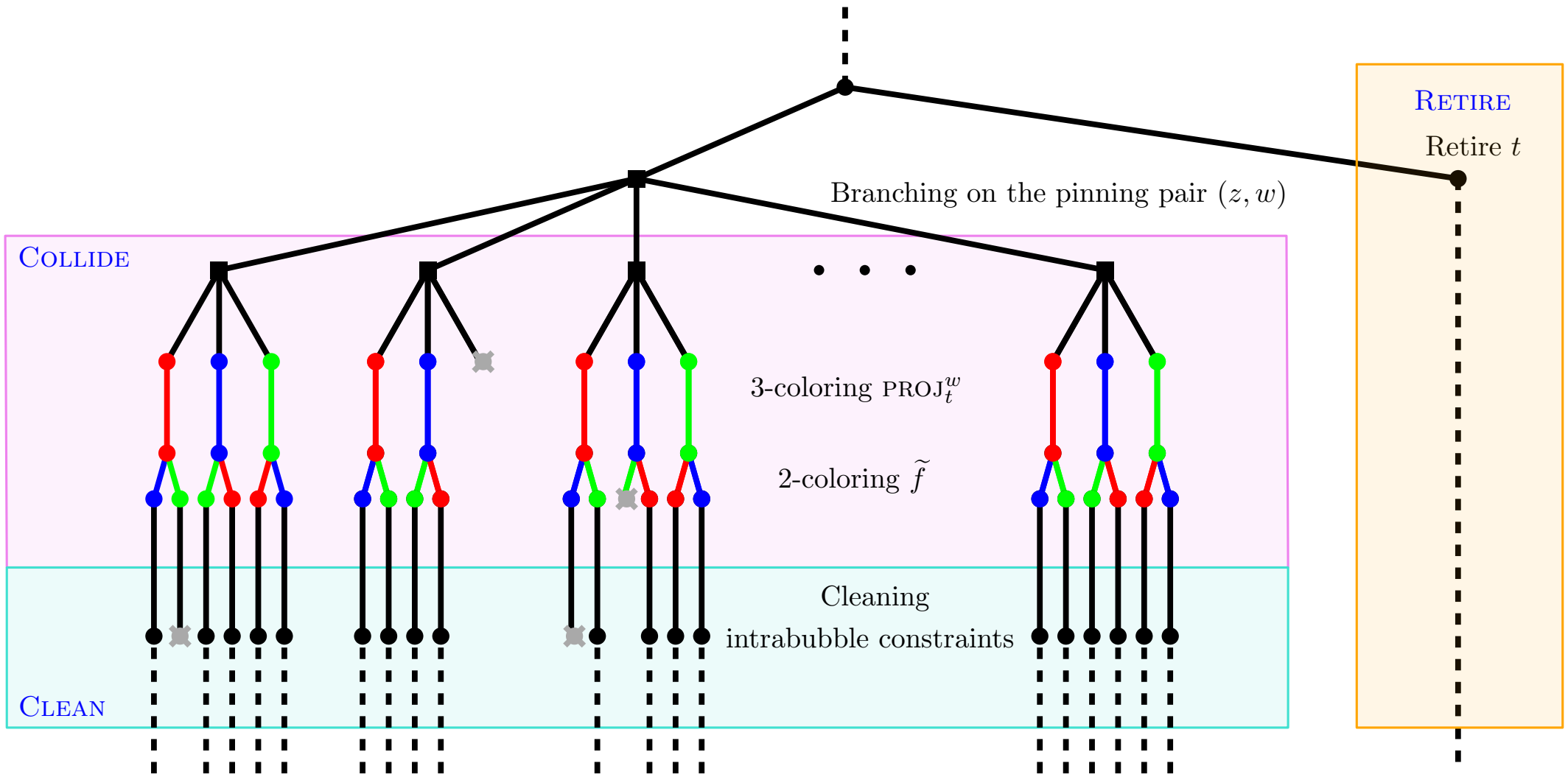}
    \caption{The branching structure of \algcomputepi. Branches where the domain of one of the variables becomes empty are not pursued further.}
    \label{fig:branching_structure_copy_overview}
\end{figure}

The algorithm is recursive (see also Figure~\ref{fig:branching_structure_copy_overview}); in each recursive call, we will ensure that either (i) the set of variables is updated to $Z \setminus M$ (and therefore its cardinality strictly reduces) using the subroutine \algretire or, (ii) the bubble $M$ is expanded to include one new variable $z \in Z \setminus M$ using subroutines \algcollision and \algcleaning.
We explain these subroutines in the forthcoming paragraphs.
No variable in the bubble ever leaves the bubble; therefore, the height of its \textit{recursion tree} is at most $\order{k}$.
Moreover, we will prove that \algcomputepi branches $\order{k^2}$ times at each node of the recursion tree; this implies that the total number of recursive calls is in $\order{(k^2)^k} \subseteq k^{\order{k}}$.
Finally, excluding the time spent in subsequent recursive calls, we show that each invocation of \algcomputepi runs in $\order{n \log{n}}$.
Unfortunately, the number of constraints, and the complexity of an instance could \textit{increase} through the course of the recursion.
Thankfully, we are able to bound this increase (see Lemma~\ref{lma:realization_time}) in complexity to achieve the promised runtime of $k^{\order{k}} \cdot n \log{n}$.

\begin{algorithm}[ht]
\caption{\algcomputepi}
\begin{algorithmic}[1]
\State \textbf{Input:} An instance $\I = (Z,\K,M,t)$ of \AnnDiscoMonTwoSAT or \emptypoint.
\State \textbf{Output:} A collection $\Pi$ of realizations of $Z$.

\If{the input is \emptypoint}
    \State \Return $\emptyset$.
\EndIf

\State $\Pi \gets \emptyset$ and $\widetilde{\instances} \gets \emptyset$.

\State $(\realization[m],\I') \gets \algretire(\I)$.
\State $\Pi' \gets \algcomputepi(\I')$.\label{line:skip_1_overview}
\State Append $\realization[m]$ to each $\realization[z]' \in \Pi'$ to get $\realization[z]$ and add $\realization[z]$ to $\Pi$.\label{line:skip_2_overview}
\For{each $z \in Z \setminus M$ and $w \in M$}
    \State $\instances' \gets \algcollision(\I,(z,w))$.
    \State For each $\I' \in \instances'$, add $\algcleaning(\I')$ to $\widetilde{\instances}$ .
\EndFor
\State For each $\widetilde{\I} \in \widetilde{\instances}$, add $\algcomputepi(\widetilde{\I})$ to $\Pi$ .
\State \Return $\Pi$.
\end{algorithmic}
\end{algorithm}

We begin \algcomputepi by doing some bookkeeping: If the input instance is \emptypoint, then it simply returns $\emptyset$.
We use \EMPH{\emptypoint} to mean that the input has no variables; so returning $\emptyset$ is justified.
Assume now that its input is an instance $\I = (Z,\K,M,t)$ of \AnnDiscoMonTwoSAT.
If $\I$ is a \yes instance, either there is a feasible solution $\realization^*$ of $\I$ where $\hat{t}$, the value assigned by $\realization[z]^*$ to the leading variable $t$, is equal to $\max{(\dom{t})}$ or there is not.
\algcomputepi produces a feasible solution through \algretire in the former case and through \algcollision and \algcleaning in the latter case.

The subroutine \algretire is formalized in Section~\ref{sec:retirement}, we only give highlights here.
Given an instance $\I = (Z,\K,M,t)$ of \AnnDiscoMonTwoSAT, we set $t$ to $\hat{t} = \max{(\dom{t})}$ in \algretire.
This sets the value for all $w \in M \setminus\{t\}$ too: recall from Remark~\ref{rmk:proj_equal_overview} that $w = \proj[t]{t}{w}$; therefore, we assign $\hat{w} = \proj[\hat{t}]{t}{w}$ to each such $w$.
We let $\realization[m]$ denote this realization of $M$.
\algretire attempts to return a tuple where the first component is $\realization[m]$, and the second is \emptypoint or an instance $\I' = (Z',\K',M',t')$ of \AnnDiscoMonTwoSAT.
If $Z \setminus M = \emptyset$, the second component is \emptypoint.
Otherwise, $\I'$ is constructed as follows: $Z' = Z \setminus M$, $\K'$ is the restriction of $\K$ to the variables in $Z'$, $t'$ is an arbitrary variable in $Z'$, and $M' = \{t'\}$.
\algretire updates the domains of the variables in $Z'$ to reflect our setting of the variables in $M$ to constants.
If the domain of any variable becomes empty, \algretire returns \nullpoint instead.
We use \EMPH{\nullpoint} to indicate that no output is produced by the algorithm.
It is important to note that this does not stop the execution of \algcomputepi; it simply skips the steps involving \algretire's output (here, Lines~\ref{line:skip_1_overview} and~\ref{line:skip_2_overview}).
\algretire also ensures that there are no variables which have no incident constraints\footnote{We can assign arbitrary values in their domains to these isolated variables, so the set of variables in the instance that \algretire returns is a subset of $Z \setminus M$; we assume equality for now.}.
We will show that \algretire runs in $\order{n \log{n}}$ time (see Lemma~\ref{lma:retirement_time}) and that the complexity of $\I'$ is ``small'' (see Lemma~\ref{lma:retirement_comp} for a precise statement).
On the correctness side, we prove that $\I'$ is a \yes instance of \AnnDiscoMonTwoSAT if there is a feasible solution $\realization^*$ of $\I$ which assigns $\hat{t}=\max{(\dom{t})}$ to its leading variable $t$ (see Lemma~\ref{lma:retirement_correct}).

Importantly, note that $|Z'| < |Z|$ (we have $Z' = Z \setminus M$; $M$ is non-empty by Remark~\ref{rmk:proj_equal_overview}).
Therefore, we can use \algcomputepi to recursively find a collection $\Pi'$ of realizations for $\I'$; appending $\realization[m]$ to each $\realization[z]' \in \Pi'$ gives us a realization $\realization[z]$ of $\I$ which we add to~$\Pi$.

The second half of \algcomputepi can be understood as recursively computing the collection $\Pi_{\widetilde{\I}}$ of realizations for $\widetilde{\I} \in \widetilde{\instances}$, where $\widetilde{\instances}$ is a collection of at most $6 \cdot k^2$ instances of \AnnDiscoMonTwoSAT.
Specifically, $\widetilde{\instances}$ contains at most 6 instances for each pair $(z,w)$ of variables, where $z \in Z \setminus M$ and $w \in M$. 
Each $\Pi_{\widetilde{\I}}$ is appended to $\Pi$.
We will show in Lemma~\ref{lma:collision_cleaning} that if $(Z,\K,M,t)$ is a \yes instance and there exists \EMPH{no} feasible solution $\realization^*$ of $(Z,\K,M,t)$ which assigns $\hat{t}=\max{(\dom{t})}$ to $t$, then there exists an instance $\widetilde{\I} \in \widetilde{\instances}$ which is a \yes instance of \AnnDiscoMonTwoSAT. 
$\widetilde{\instances}$ is constructed using \algcollision and \algcleaning; we give an overview of these algorithms below.

\begin{figure}[ht]
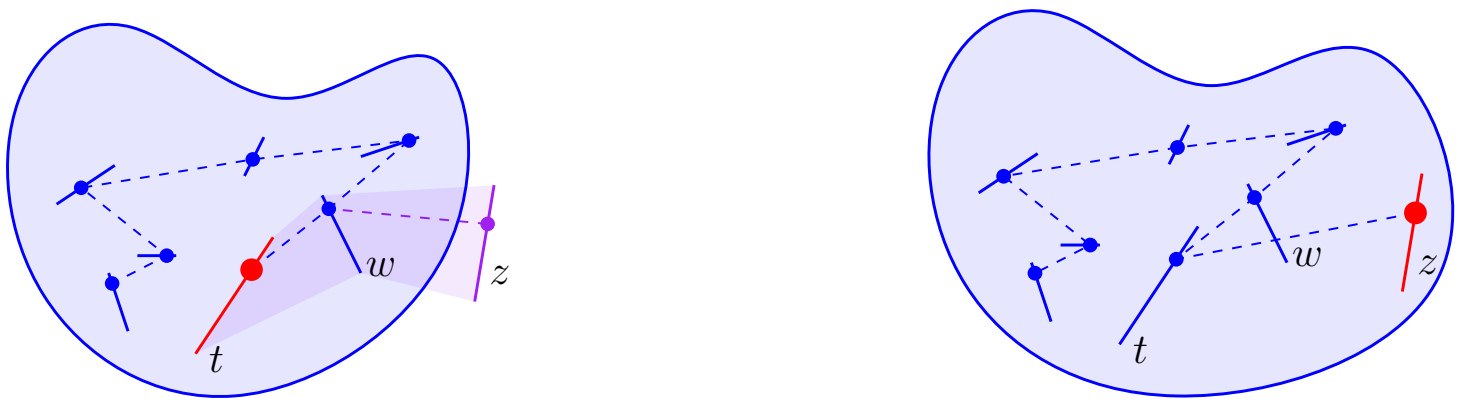

    \centering
    \includegraphics[width=0.24\linewidth,page=29]{packing_figures.pdf}
    \hspace{2.5cm}
    \includegraphics[width=0.25\linewidth,page=30]{packing_figures.pdf}
    \caption{Left: A constraint between a bubble variable $w$ and an outside variable $z$ establishes a relationship between $t$ and $z$. Right: After \algcollision, the new variable $z$ becomes the leading variable of the bubble.}
    \label{fig:bubble_collision_copy_overview}
\end{figure}

\paragraph*{The subroutines Collide and Clean}
Given $(Z,\K,M,t)$ and a tuple $(z,w) \in (Z \setminus M) \times M$, \algcollision returns a collection $\instances'$ of at most six instances of \AnnDiscoMonTwoSAT.
In each of these instances, $z$ gets added to the bubble and becomes the new leading variable.
That is, for an $(Z',\K',M',t') \in \instances'$, $M' = M \cup \{z\}$ and $t' = z$.
See Figure~\ref{fig:bubble_collision_copy_overview} for an illustration.
While the set of variables remains unchanged across all instances of $\instances'$, the domains of the variables in the bubble are updated differently in each of them, and the constraint set likewise varies across these instances.
This construction is technical, and we provide details in Section~\ref{sec:collision}.
Each instance of $\instances'$ is run through \algcleaning to obtain an updated collection of instances.
We show that \algcollision runs in $\order{n \log{n}}$ time (see Lemma~\ref{lma:collision_time}) and that the complexity of each $\I' \in \instances'$ is ``small'' (see Lemma~\ref{lma:collision_comp}).

The purpose of \algcleaning (Section~\ref{sec:cleaning}) is to ensure that we maintain a crucial invariant, the \invintrabubble, which the instances returned by \algcollision may not satisfy.

\begin{restatable}[\invintrabubble]{inv}{invIntrabubble}\phantomsection\label{inv:invintrabubble}
    For all values $\hat{t} \in \dom{t}$, and for all $w,w' \in M$,  $(\proj[\hat{t}]{t}{w}, \proj[\hat{t}]{t}{w'})$ satisfies all constraints in $\K(w,w')$.
\end{restatable}

The \invintrabubble is temporarily violated during \emph{collision}, but is restored after performing cleaning, as per Observation~\ref{obs:cleaning_bubble_proj}. Its primary purpose is to ensure that the \emph{collision} step can assume that the violated constraint is between a variable $w$ in the bubble $M$ and a variable $z \in Z \setminus M$. Otherwise, the degrees of freedom are not decreased by the constraint.

Informally, the \invintrabubble demands that no constraint between two variables in the bubble is violated for any value of the leading variable in its domain.
\algcleaning iteratively ``chops'' the domain of the leading variable to ensure that an intrabubble constraint is never violated; we show that its overall runtime is $\order{k^2 \cdot n}$ in Lemma~\ref{lma:cleaning_time}.
Given an instance of \AnnDiscoMonTwoSAT, \algcleaning only changes the domains of the variables in the bubble and the domains of the intrabubble constraints.
It returns \nullpoint if any of their domains become empty; otherwise, it returns the \AnnDiscoMonTwoSAT instance with their updated domains.
In Lemma~\ref{lma:cleaning_time}, we prove that \algcleaning runs in $\order{k^2 \cdot n}$ time; in Lemma~\ref{lma:cleaning_comp}, we prove that the instance it returns has ``small'' complexity.

\subsection{Converting to an EPTAS}\label{sec:overvieweptas}

A direct application of Theorem~\ref{thm:fpt} to an arbitrary polygonal domain $P$ of complexity $n$ would only give us an $\text{FPT(L)} n\log n$ time algorithm, where $L$ is the Euclidean diameter of $P$. We now show how to convert this to a near-linear EPTAS. The main idea will be to decompose the region $P$ (perhaps by losing an $\O(\eps$) factor) into two types of regions - dense and sparse (each of whose complexity will only depend on $n$, and the sparse regions potentially have large diameter but are simple-to-pack), packing squares into these regions optimally and taking the union. 

\paragraph{Reducing to trapezoids}
Our approach uses the classic grid-shifting technique of Hochbaum and Maass \cite{Hochbaum}, where splitting the problem into $1/\eps$ width strips loses only a factor $\O(\eps)$ when all integer offsets are considered for strip boundaries. Doing this horizontally, and separately vertically, gives us pieces of diameter $\O(1/\eps)$. Applying Theorem~\ref{thm:fpt} and observing that $k = O(1/\eps^2)$ for any piece, this already gives us an approximation scheme with runtime still depending (polynomially) on the diameter of $P$. As we show next, we can remove this dependency by smartly processing parts of $P$ that have no nearby vertices, breaking the dependence and instead offloading it to $n$.

We begin by bucketing the vertices of $P$ based on their Hochbaum-Maass subproblem. Fix an integer offset $\delta \in [0,1/\eps)$. Sorting the vertices by $x$-coordinate, we start with the leftmost vertex and place it into bucket 0. Until we hit the offset $\delta$, keep adding vertices to bucket 0. Once $\delta$ is reached, now allow the next $1/\eps$-width's worth of vertices into the next bucket, and keep bucketing by $1/\eps$ gaps until we either exhaust all vertices, or reach a gap of at least $3/\eps$ between two consecutive vertices $u$ and $v$. Start over at $v$ again, bucketing until $\delta$ units to the right of $v$, after which we resume using $1/\eps$-width buckets. For the purposes of later computation, we will consider the boundary of $v$'s bucket to extend backwards by $\frac{1}{\eps}-\delta$ (note that this strip has no vertices in it), so that it still has total width $\frac{1}{\eps}$.

\begin{figure}[h]
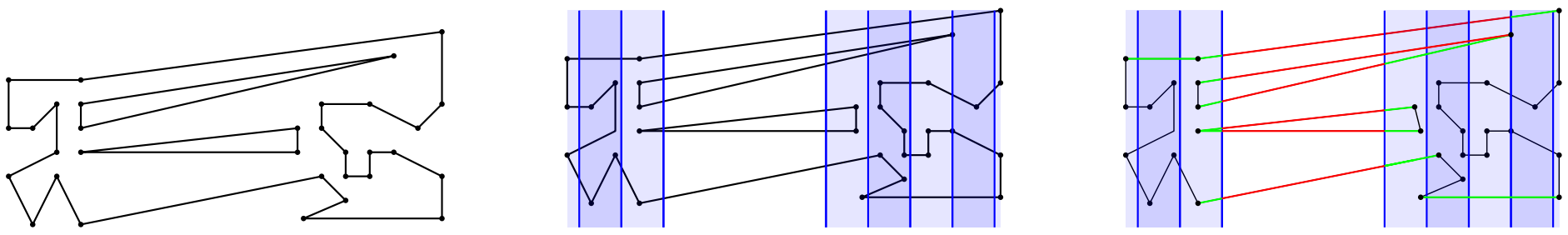

    \centering
    \includegraphics[width=0.25\linewidth,page=29]{reilly_figs.pdf}
      \hspace{.05\linewidth}
      \includegraphics[width=0.25\linewidth,page=30]{reilly_figs.pdf}
    \hspace{.05\linewidth}
    \includegraphics[width=0.25\linewidth,page=31]{reilly_figs.pdf}
    \caption{Left: a polygon $P$, Middle: Bucketing of the vertices of $P$ into Hochbaum-Maass strips. Right: Identifying spanning edges of $P$, with the safe regions in green and the unsafe regions in red.}
    \label{fig:buckets}
\end{figure}

The $x$-ordering on strips naturally induces an ordering on the buckets. We classify edges of $P$ in two types: \EMPH{spanning edges} and \EMPH{local edges}. \emph{Local edges} connect vertices that lie within adjacent buckets, whereas \emph{spanning edges} connect vertices with at least one full strip/bucket between them. In addition to identifying the strip that a vertex $v$ of $P$ lies in, we also care about where $v$ lies in relation to the \emph{spanning edges} that span its strip. For the (at most) two \emph{spanning edges} that $v$ lies between, we mark the current bucket as a ``safe bucket'' for that spanning edge, and say the spanning edge is safe in this bucket.

After identifying the buckets in which a spanning edge $e$ is safe, we can split $e$ into sections that can we can afford to do work in versus sections that are nowhere near vertices. Consider two vertically adjacent spanning edges that are not safe in some strip; this region between the two edges must be a long trapezoid of length at least $1/\eps$. We will separate all such trapezoids off to be packed in separately. After their removal, we are left with a region $P'$ split into columns of width at most $1/\eps$. 

Importantly, for a column containing $n_i$ vertices of $P$, we have $\O(n_i)$ vertices of $P'$. This allows us to repeat the process horizontally on each column, getting a final set of \emph{regions} $P''$. Each region of $P''$ has diameter $\O(1/\eps)$, and thus can contain at most $\O(1/\eps^2)$ squares.

\noindent\textbf{Packing Regions.} We will use the algorithm in Theorem~\ref{thm:fpt} on these regions: this takes time at most $\sum_{i} 2^{\O(1/\eps^2 \log (1/\eps^2))}n_i \log n_i = 2^{\O(1/\eps^2 \log (1/\eps^2))}n \log n$ time total by convexity. 
 
\noindent\textbf{Packing in large trapezoids.} To pack inside of the large trapezoids $T$ that were taken out during the reduction, we apply a result from \cite{socg26} on the \emph{feasible packing region} of $T$. While they use this argument for covering a trapezoid with ``small pieces'' (connected regions that each fit inside a unit square), the argument applies to the packing case as well. For completeness, we provide the full details in Section~\ref{sec:trapezoids_eptas}.

\begin{lemma}[\cite{socg26}]\label{lma:trapezoid_solver}
    Given a trapezoid $T$ and an algorithm $\A$ that can compute a $(1-\eps)$-approximation for \SquarePacking in $f(\frac{1}{\eps},n)$ time for polygonal domains of diameter at most $\frac{1}{\eps}$ and complexity $n$, an $(1-O(\eps))$-estimate for the number of squares that can be packed in $T$ can be found in $\eps^{-4} \cdot f(\frac{1}{\eps},4)$ time.
\end{lemma}

\noindent\textbf{Putting everything together.} For every pair of fixed horizontal and vertical offset $\delta$ in $[0, 1/\eps -1]$, packing the regions in $P''$ takes $2^{\O(1/\eps^2 \log (1/\eps^2))}n \log n$ time, for a total of $2^{\O(1/\eps^2 \log (1/\eps^2))} \eps^{-2} n \log n$ over all offsets. We absorb the $\eps^{-2}$ by increasing the constant in the big $O$ by two, and thus this step takes $2^{\O(1/\eps^2 \log (1/\eps^2))}n \log n$ time.

For packing trapezoids, using the same argument that diameter $\O(\frac{1}{\eps})$ regions can pack at most $\O(\frac{1}{\eps^2})$ squares, we apply our algorithm in Theorem~\ref{thm:fpt} to Lemma~\ref{lma:trapezoid_solver}. Then, with $f(\frac{1}{\eps},n) = 2^{\O(\frac{1}{\eps^2}\log\frac{1}{\eps^2})} n \log n$, Lemma~\ref{lma:trapezoid_solver} gives a total time of $\eps^{-4}2^{\O(\frac{1}{\eps^2}\log\frac{1}{\eps^2})}$ time for each long trapezoid. Again, the $\eps^{-4}$ can be absorbed in the big $O$, giving $2^{\O(\frac{1}{\eps^2}\log\frac{1}{\eps^2})}$ per long trapezoid. There can be $\O(n)$ such long trapezoids for every pair of fixed horizontal and vertical offset $\delta$ in $[0, 1/\eps -1]$, giving (after another $\eps^{-2}$ absorbed into the big $O$) a total time of $2^{\O(\frac{1}{\eps^2}\log\frac{1}{\eps^2})}n$, which is dominated by the time to pack the regions derived earlier by a $\log n$ factor. This completes the proof of Theorem~\ref{thm:eptastheoremestimate}.


If our interest is in explicitly constructing these square positions, then we need only run the algorithm in Lemma~\ref{lma:trapezoid_solver} explicitly on the long trapezoids to get Theorem~\ref{thm:eptastheoremexplicit} .


\subsection{Frequently asked questions}\phantomsection\label{sec:refutations}

\paragraph*{Why not use existing results on $\mathcal{M}$-2SAT?} It is easy to see that our constraints are piecewise linear, since they are either of the form $z \leq z' \pm 1$ (\emph{bumping constraint}) or are inherited from the boundary of a polygon (\emph{boundary constraint}). Since the  constraints are monotone, this appears to imply that our program is an instance of $\M$-2SAT, a 2CCSP and whose constraint functions are monotone. Stade \cite{stadeartgallery} gives two algorithms for addressing this, one which is non-deterministic polynomial and the other which is quasipolynomial. In both cases, the runtime depends heavily on the fact that the constraint functions are bijections of the form $f: \mathbb{R} \to \mathbb{R}$. 

Our problem fails to fit into their framework in two senses, the domains of our variables can be disconnected subsets of $\mathbb{R}$, and our constraint functions are able to be neither surjective nor injective, let alone always bijective. While we are able to address the disconnected domains problem\footnote{For the case of defining all constraint functions $f$ from $\mathbb{R} \to \mathbb{R}$, we are able to construct extensions of both the $\topfngen{z}{w}$ and $\botfngen{z}{w}$ functions so that they cross in regions of $\mathbb{R} \setminus \dom{z}$. These extensions are implemented by setting the functions to be constant, with the $\botfngen{z}{w}$'s constant being larger than that of $\topfngen{z}{w}$. Without using constants and/or discontinuity, its impossible to guarantee that those domain values are invalid over the $(z,w)$ constraint while maintaining the validity of the other $(\hat{z}, \hat{w})$ pairs.}, the bijective property cannot be overcome by doing standard perturbation techniques. Perturbing restrictively (removing valid points from constraints) can invalidate some (seemingly degenerate) solutions whereas perturbing permissively (adding new points to constraints) can cause the revelation of an invalid solution. Attempts to find a minimum $\eps$ perturbation which might bypass this, as is standard in $\eps$-geometry \cite{salesin1989epsilon}, would introduce $\eps$ as a new variable, increasing the arity of many constraints to 3. These discontinuities even appear when standard assumptions are made about the polygon $P$, since even if $P$ has neither horizontal nor vertical edges, the \emph{feasible packing region} $F$ may have axis-parallel edges.




\paragraph*{Why does constraint order matter?}
The dominant factor in the runtime is guessing the order in which the constraints of the \DiscoMonTwoSAT instance become tight. This requires $2^{m \log m}$ overhead due to our guessing the order in which the $m$ constraints become ``tight'', as opposed to the $2^m$ overhead simply guessing the right subset of tight constraints. The need for the order can be shown using an example using structures that we refer to as \EMPH{rings}.

\begin{figure}[ht]
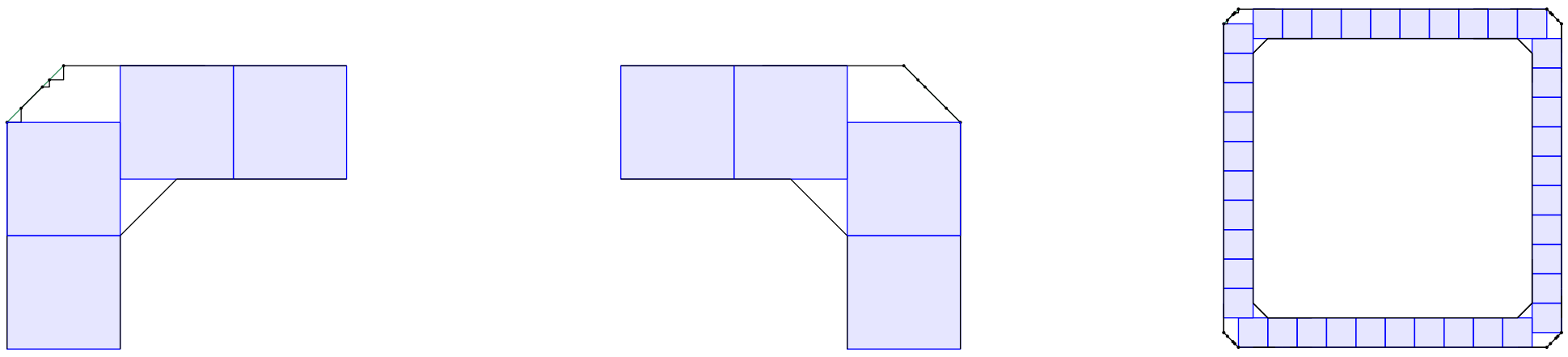

    \centering
    \includegraphics[width=0.2\linewidth,page=37]{reilly_figs.pdf}  
    \hspace{2cm}
    \includegraphics[width=0.2\linewidth,page=38]{reilly_figs.pdf}
    \hspace{2cm}\includegraphics[width=0.2\linewidth,page=39]{reilly_figs.pdf}

    \caption{Left: The carefully constructed gadget encoding $Q$, Middle: a turning gadget that can be used for any $Q$, Right: a completed ring.}
    \label{fig:single_ring}
\end{figure}

To start constructing a ring, we begin by selecting some subset of $Q \subset [0,1/2]$ consisting of a finite number of intervals. We will encode $Q$ with an increasing monotone chain that follows $y = x$ for values in $Q$, but cuts horizontally then vertically to exclude values not in $Q$, as in the left subfigure of Figure~\ref{fig:single_ring}. The intention for this is to force squares in a maximum packing to have their top left corner have $x$ and $y$ coordinate correspond to a common value in $Q$. This offset can then be forced by creating a long corridor that can fit a square vertically, until it hits into a downward turn. This downward turn need not be constructed carefully to include only $Q$, we can simply use $y=-x$ (turned), as in the middle subfigure of Figure~\ref{fig:single_ring}. We can then complete a cycle with 2 more turns of this type to get a single ring.

One ring is already difficult to see as a simple book-keeping of which constraints are tight. We can argue that the only tight constraints are the boundary constraints of the corners and the bumping constraints of consecutive squares in the ring, but the differences between the linear turns and the $Q$-encoding turn already starts to show cracks. 

\begin{figure}[ht]
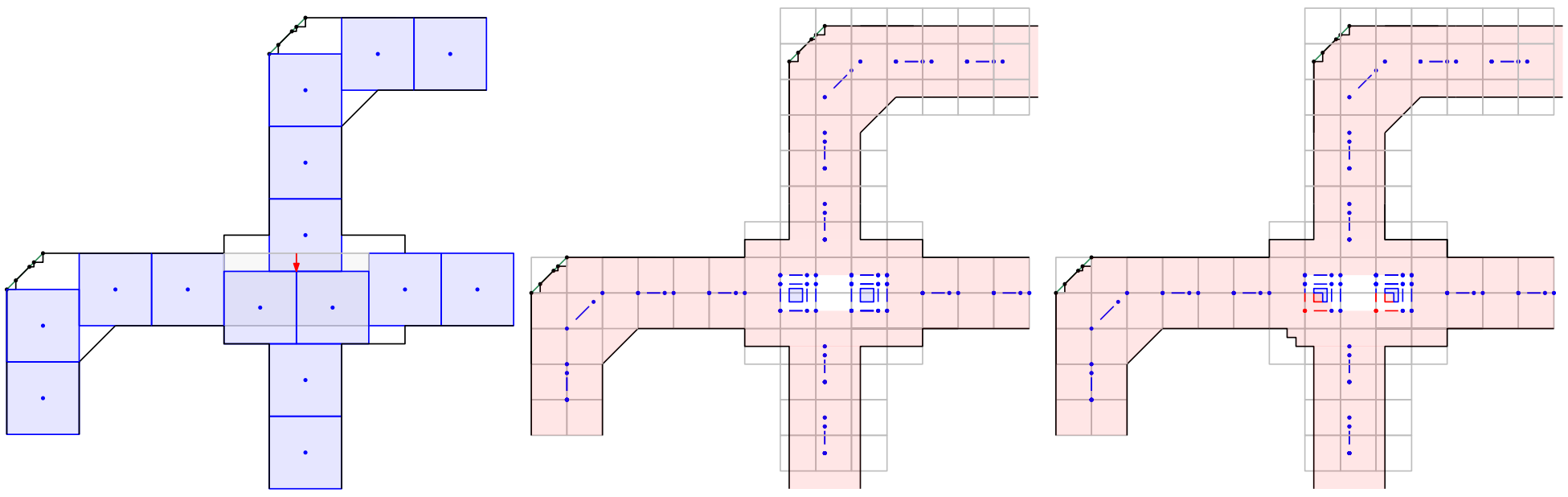

    \centering
    \includegraphics[width=0.3\linewidth,page=42]{reilly_figs.pdf}
    \includegraphics[width=0.3\linewidth,page=43]{reilly_figs.pdf}
    \includegraphics[width=0.3\linewidth,page=44]{reilly_figs.pdf}
    
    \caption{Left: Squares going through a junction between 2 rings, Middle: the same junction but with blue denoting possible square center positions in a feasible solution of size $k$, which is a subset of $F$, Right: Modifying the boundary in the junction can cause compounding implications. }
    \label{fig:double_ring_setup}
\end{figure}

If we instead use two intersecting ring structures, we can make more clear the importance of order. We can construct a junction as in Figure~\ref{fig:double_ring_setup}, where two squares of ring $R$ are pushed down by the other ring $R'$. The squares of $R$ are forced to take on the same $y$-offset as the squares of ring $R'$, but the $x$-offset of ring $R$. This can be seen in their feasible regions in the middle subfigure of Figure~\ref{fig:double_ring_setup}. We can further restrict their feasible regions by modifying the junction to disqualify some pairings of $y$-offset and $x$-offset as in the right subfigure of Figure~\ref{fig:double_ring_setup}.

Look at the positions that a junction square $S$ can take on. $S$ is influenced not only by the \emph{bumping constraints} on its $y$ or their $x$, but also the \emph{boundary constraint}. The \emph{bumping constraints} propagate the encoded $Q$ and $Q'$ for $R$ and $R'$ to $S$, and naturally these will be tight in any solution. However, only after considering the space constructed by $Q \times Q'$ can we see which positions are valid for $S$ with respect to its constraint. This means that $S$'s perfect cell constraint does become tight, but only after considering the bunping constraints tight, implying the necessity of order.

\begin{figure}[ht]
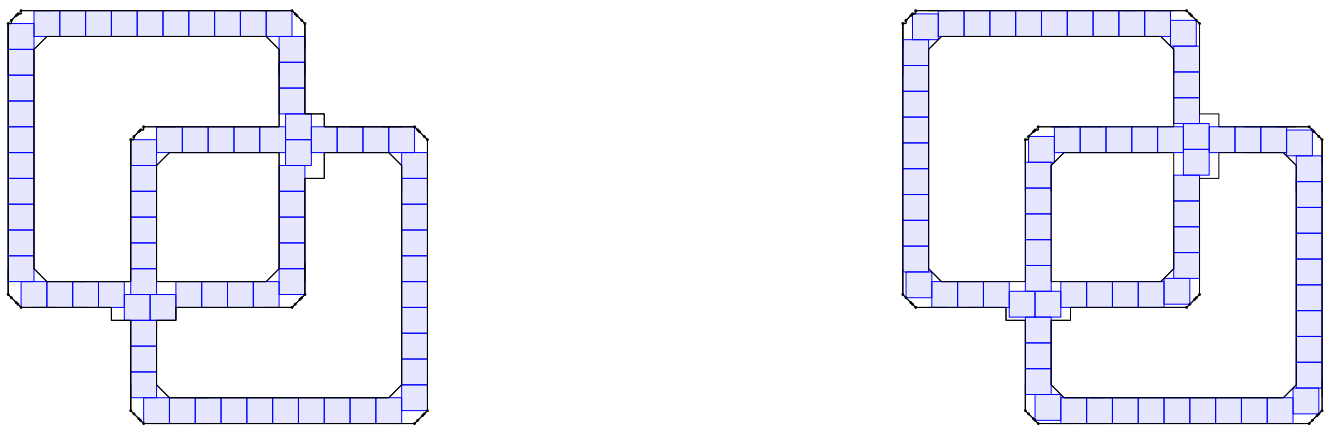

    \centering
    \includegraphics[width=0.2\linewidth,page=40]{reilly_figs.pdf}
    \hspace{3cm}\includegraphics[width=0.2\linewidth,page=41]{reilly_figs.pdf}
    
    \caption{Two valid solutions to an intersection of rings}
    \label{fig:double_ring_example}
\end{figure}

For a zoomed out example of the intersecting rings, see Figure~\ref{fig:double_ring_example}.

\begin{remark}{A nice side effect of the construction in Figure~\ref{fig:double_ring_setup} is that we can simulate any instance of \DiscoMonTwoSAT on $k'$ variables with a \SquarePacking instance. Consider constructing a set of $k'$ rings such that each pair of rings has at least 1 junction. Scale down the domains of each variable to the half-unit interval. We can then modify the junctions as in the right subfigure of Figure~\ref{fig:double_ring_setup} to match the constraint functions. However, we do not currently know of any (conditional) lowerbound results for \DiscoMonTwoSAT, so this reduction does not yet imply much for \SquarePacking.}
\end{remark}

\vspace{2mm}\noindent\textbf{Where does monotonicity help?} \cite{foschini_complexity_2014} shows (see Observation~\ref{obs:comp_easy} for details) that for two monotone functions $f$ and $g$, the complexity of $f \circ g$ is at most the sum of the complexities of $f$ and $g$. Therefore, monotonicity allows for the complexity of compositions to scale additively. Under non-monotonicity, the complexity of $f \circ g$ scales multiplicatively. Since we perform compositions iteratively, non-monotonicity would give us an $n^{\O(k)}$ bound instead for \DiscoMonTwoSAT.

\section{Reduction to Disconnected Monotone 2SAT}\label{sec:squares_to_disco}


\subsection{Decomposition into perfect cells}
\begin{figure}[ht]
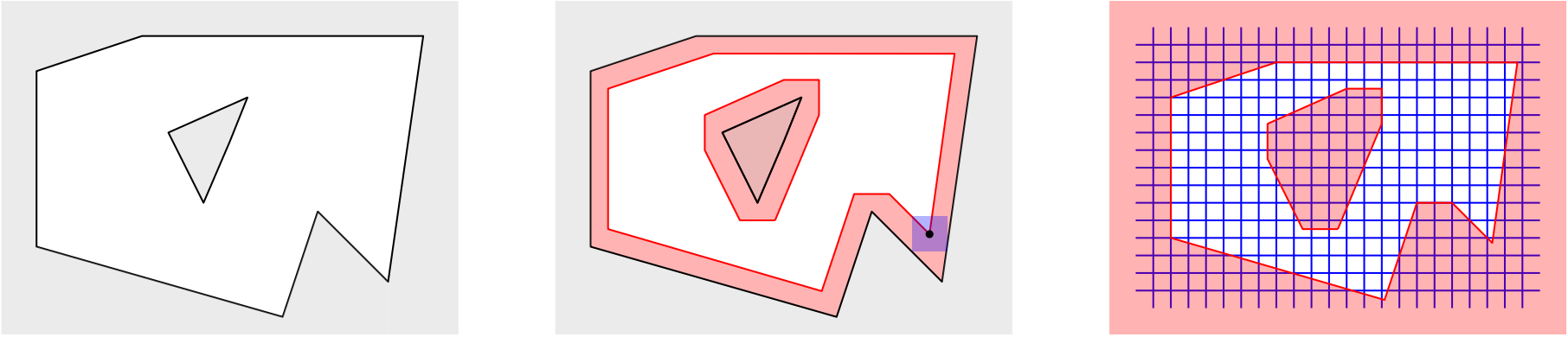

    \centering
    \includegraphics[width=0.25\linewidth,page=2]{packing_figures.pdf}
    \hspace{0.5cm}
    \includegraphics[width=0.25\linewidth,page=3]{packing_figures.pdf}
    \hspace{0.5cm}
    \includegraphics[width=0.25\linewidth,page=4]{packing_figures.pdf}
    \caption{Left: A polygonal domain $P$. Middle: The feasible packing region $F_P$ in white. A unit square (drawn blue) centered on $\partial F_P$ touches $\partial P$. Right: A half-unit-square grid on $P$. This is the same as Figure~\ref{fig:minkowski_overview}.}
    \label{fig:minkowski}
\end{figure}

\phantomsection\label{sec:decomposition_into_perfect_cells}
For a point $p \in P$, let \EMPH{$S_p$} denote the unit square centered at $p$.
We define the \EMPH{feasible packing region} of $P$ as the set of points in $P$ where a unit square can be centered and be contained in $P$:
Succinctly, $F_P := \{p \mid S_p \subseteq P\}$.
Note that this is also referred to as a \textit{configuration space} in robot motion planning: See, for example, \cite{lozano-perez_spatial_1983}, \cite{halperin_algorithmic_2017}, or \cite[Chapter 13]{de_berg_computational_2008}.
It is well known that $F_P$ can be constructed using a Minkowski sum between the unit square and the boundary of $P$ in $\order{n \log{n}}$ time~\cite{AgarwalSchwarzkopfSharir1996,AgarwalSharir2000,FogelHalperin2007}. See Figure~\ref{fig:minkowski} for an illustration. When it is clear which polygon we are referring to, we write $F$ instead of $F_P$. We begin by noting some properties of $F$.

Recall that a region $R \subseteq \reals^2$ is \EMPH{$x$--convex} (resp. \EMPH{$y$--convex}) if, for any horizontal (resp. vertical) line $\ell$, $\ell \cap R$ is either empty or a connected interval (the interval can be a single point). 

\begin{lemma}\label{lma:vertical_convexity}
    For any rectangle $R$ that fits within a unit square, $R \cap F$ is $x$--convex and $y$--convex, where $F$ is the feasible packing region of a polygon~$P$
\end{lemma}
\begin{proof}
    Consider a horizontal line $\ell$ with three points $p, q, p' \in \ell$ such that $x(p) < x(q) < x(p')$ and $p, p' \in \ell \cap (R \cap F)$. Note that $S_p$ and $S_{p'}$ are subsets of $P$. Since $R$ fits inside a unit square, $x(p') - x(p) \leq 1$. So, 
    \[
        \left[x(q) - \frac{1}{2}, x(q) + \frac{1}{2}\right] \subseteq \left[x(p) - \frac{1}{2}, x(p) + \frac{1}{2} \right] \cup \left[x(p') - \frac{1}{2}, x(p') + \frac{1}{2}\right]
    \]
     Since $y(q) = y(p)$, we also have $[y(q) - \frac{1}{2}, y(q) + \frac{1}{2}] = [y(p) - \frac{1}{2}, y(p) + \frac{1}{2}]$. It follows that $S_q \subseteq S_p \cup S_{p'} \subseteq P$; this implies that $q \in R \cap F$ as required. The proof for $y$--convexity is symmetric.
\end{proof}

\begin{figure}[t]
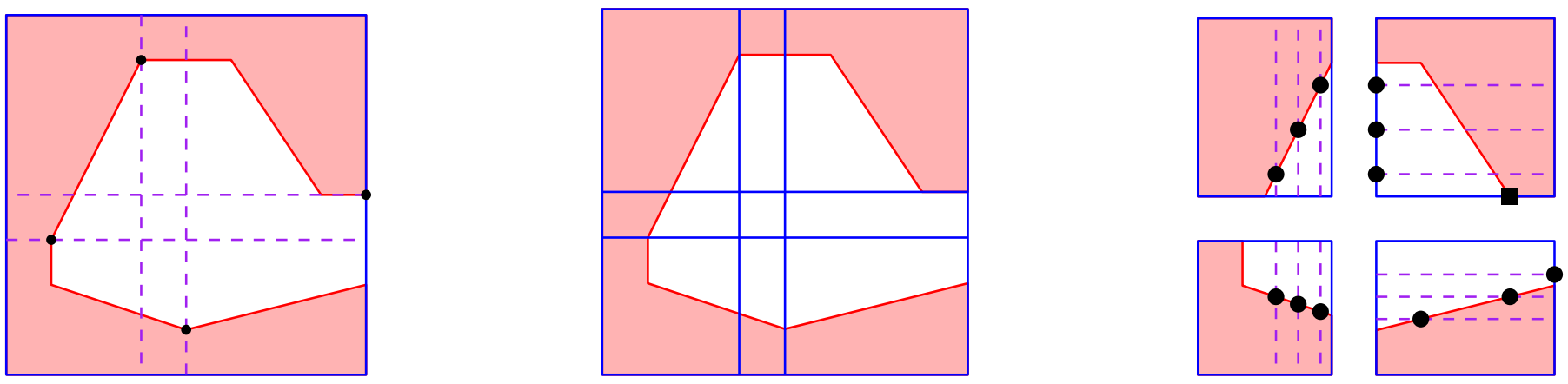

    \centering
    \includegraphics[width=0.2\linewidth,page=5]{packing_figures.pdf}
    \hspace{1.5cm}
    \includegraphics[width=0.2\linewidth,page=6]
    {packing_figures.pdf}
    \hspace{1.5cm}
    \includegraphics[width=0.2\linewidth,page=10]
    {packing_figures.pdf}
    \caption{Left: The lines (dashed purple) through $t_B$, $b_B$, $l_B$, and $r_B$ divide $B$ into a constant number of perfect cells (Middle) by Lemma~\ref{lma:vertical_convexity}. Right: Illustration of $\topfn{\cdot}$, $\botfn{\cdot}$, $\rightfn{\cdot}$, and $\leftfn{\cdot}$ in counter-clockwise order. The black square is a point on $\partial C$ which belongs to the graph of $\topfn{\cdot}$, $\botfn{\cdot}$, and $\rightfn{\cdot}$.}
    \label{fig:perfect cells}
\end{figure}

Consider the \textit{half-unit}-square grid with origin at the bottom-left corner of the bounding box of $F$. The subset of grid squares with a non-empty intersection with $F$ are referred to as \EMPH{active pixels}.
A \EMPH{cell} $B$ is the intersection of an active pixel with $F$; we use \EMPH{$S'_B$} to denote $B$'s active pixel\footnote{We use the prime in $S'_B$ to specify that this is a half-unit square and not a unit square.}.
Let the collection of cells be $\B$.
We will subdivide each cell in $\B$ to yield a set of \EMPH{perfect cells} $\C$.
For $B \in \B$, let $t_B$ and $b_B$ denote the topmost and bottommost point in $B$ (take leftmost in case of ties); similarly, $l_B$ and $r_B$ denote the leftmost and rightmost points (take topmost in case of ties).
Draw vertical lines through $t_B$ and $b_B$ and horizontal lines through $l_B$ and $r_B$.
Since these four lines intersect $B$ in an interval (by Lemma~\ref{lma:vertical_convexity}), they divide $B$ into at most 9 sections, called perfect cells. The collection of all sections over all cells is the set of perfect cells $\C$.
See Figure~\ref{fig:perfect cells}, \textit{Left} and \textit{Middle}.
Note that cells and perfect cells are subsets of $F$ by definition.  
\begin{remark}
    A (perfect) cell can be disconnected; see Figure~\ref{fig:disconnected F}, \textit{Right} for an example.
\end{remark}

We are now ready to describe our algorithm \EMPH{\algdecomposeintocells} to construct the set $\C$ of perfect cells.
Given the feasible packing region $F$ of $P$, we consider the set of grid squares which contain the bounding box of $F$.
We walk through them to determine those that are active and compute $\B$.
For each cell $B \in \B$, we compute $t_B$, $b_B$, $l_B$, and $r_B$ which we use to decompose $B$ into perfect cells.
Since $\order{L^2}$ grid squares intersect $P$, there are $\order{L^2}$ cells and therefore $\order{L^2}$ perfect cells. 
Using standard algorithms to compute the intersection between $F$ and grid squares \cite[Chapter 3]{de_berg_computational_2008}, we have:
\begin{lemma}\phantomsection\label{lma:decompose_into_cells_is_fast}
    Given the feasible packing region $F$ of $P$, \algdecomposeintocells computes the set $\C$ of perfects cells in $\order{L^2 \cdot n \log{n}}$ time with $\order{L^2 \cdot n}$ space.
\end{lemma}
Before establishing some important properties of perfect cells, we offer a brief remark regarding our guess of the perfect cells $\C' \subseteq \C$ within which the the centers of an optimal packing $\optpacking$ lie.
We refer to the perfect cells in $\C'$ as \EMPH{selected perfect cells}.
\begin{remark}\phantomsection\label{few_center_guesses}
    The center of a $S \in \optpacking$ lies in some perfect cell $C \in \C$.
    Importantly, since each perfect cell lies within a $\frac{1}{2} \times \frac{1}{2}$ pixel, no more than one square of $\optpacking$ has its center in a perfect cell\footnote{Indeed, this is why we overlay the \textit{half-unit}-square grid on $F$ instead of the (possibly more intuitive) \textit{unit}-square grid.}.
    We can therefore afford to try all possible subsets of $\C$ of size $k$ to determine $\C'$: Since $k \in \order{L^2}$ and there are at most $\order{L^2}$ perfect cells, there are $2^{\order{L^2}}$ possible selections to consider.
\end{remark}

Our algorithm attempts to place centers of squares in these selected perfect cells (exactly one per selected cell). 
Crucially, we will argue that if our algorithm is unable to place centers in them, then there does not exist a packing of squares in $P$ whose centers lie in these cells (see Section~\ref{sec:reduction_to_2_sat}). 
Hereon, we use the shorthand ``placing a square in a cell'' instead of ``placing the center of a square in a cell'' for brevity.  

\subsection{Properties of perfect cells}\phantomsection\label{sec:properties_of_perfect_cells}
By restricting our squares to lie inside of $P$, we incur some constraints on the placements of the (centers of the) squares in cells of $\C'$; we prove crucial properties of perfect cells in this section to better understand these constraints in the hopes of showing that they are monotone, piecewise linear, and permissively discontinuous.

\subsubsection{The monotonicity lemma}\phantomsection\label{sec:monotonicity}
We begin by establishing that the boundaries of perfect cells abide by a form of monotonicity.
We will later (in Section~\ref{sec:reduction_to_2_sat}) be able to leverage towards expressing the property of constraining a square center to a perfect cell is equivalent to constraining the square center to a set of monotone constraints.

\begin{figure}[ht]
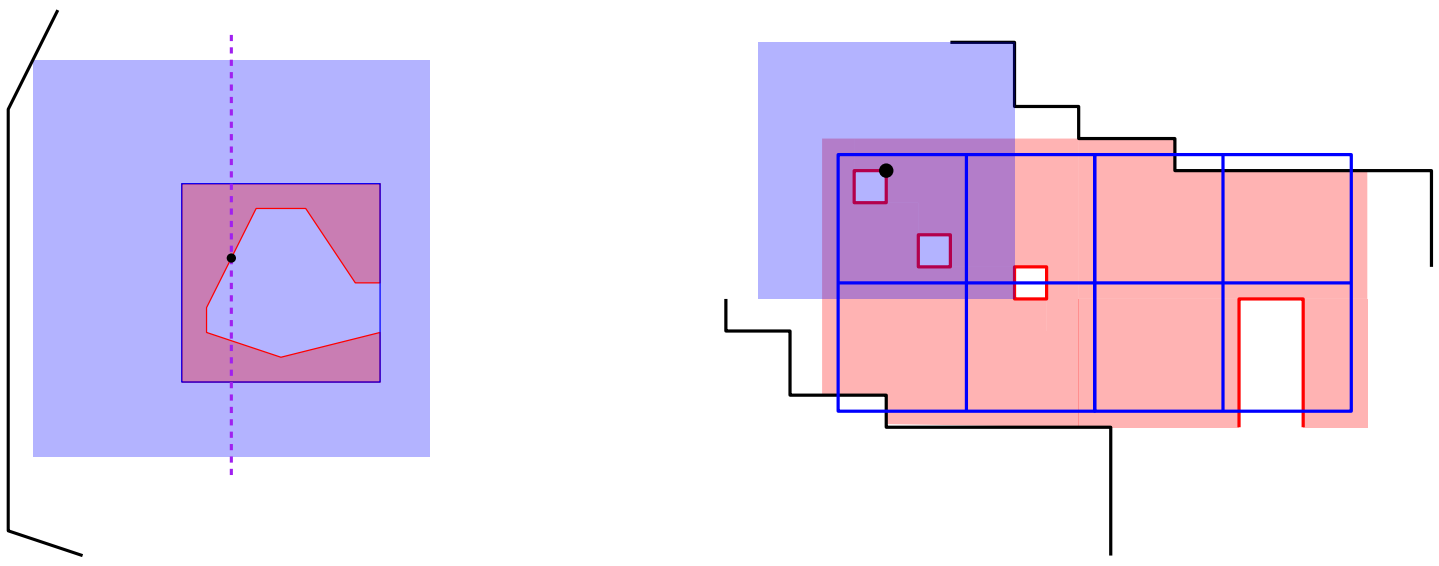

    \centering
    \includegraphics[width=0.2\linewidth,page=7]
    {packing_figures.pdf}
    \hspace{1.5cm}
    \includegraphics[width=0.35\linewidth, page = 8]{packing_figures.pdf}
    \caption{Left: Illustration for Observation~\ref{obs:top_points}. The top edge of a square (blue) centered at the topmost point in $\ell \cap F$ ($\ell$ is dashed purple) intersects $\partial P$. Right: The top-left cell $B$ is disconnected.}
    \label{fig:disconnected F}
\end{figure}

\begin{observation}\phantomsection\label{obs:top_points}
    Consider a cell $B \in \B$ and let $\ell$ be a vertical line that intersects $B$. Let $t$ denote the topmost point of $\ell \cap B$. Then, one of two occur:
    \begin{enumerate}[(i)]
        \item $t$ is a point on the top edge of $S'_B$.
        \item $t \in \partial F$ and the top edge of $S_t$ intersects $\partial P$.
    \end{enumerate}
\end{observation}
\begin{proof}
    Assume that $t$ is not on the top edge of $S'_B$. 
    Since $S'_B$ is a square, $t \in \partial F$. 
    If the top edge of $S_t$ does not intersect $\partial P$, there exists a small $\epsilon > 0$ such that there is a point $t' = (x(t),y(t) + \epsilon) \in \ell \cap S'_B$ with $S_{t'} \subseteq P$.
    Therefore, $t' \in \ell \cap (S'_B \cap F) = \ell \cap B$ and $y(t') > y(t)$, a contradiction. 
    See Figure~\ref{fig:disconnected F}, \textit{Left}.
\end{proof}
Consider a (possibly perfect) cell $B$.
We let \EMPH{$\dom[B]{x}$} denote the set of $x$--coordinates of points in $B$ and \EMPH{$\dom[B]{y}$} denote the set of $y$--coordinates of points in $B$. 
We define a function \EMPH{$\textup{\textsc{top}}_B\colon \dom[B]{x} \to \dom[B]{y}$} as follows:
For an $a \in \dom[B]{x}$, $\topfn[B]{a} := b$, where $b$ is the $y$--coordinate of the topmost point of $\ell \cap B$ with $\ell$ being the vertical line $x = a$.
When it is clear which cell we are referring to, we drop the subscript from $\dom[B]{\cdot}$ and $\topfn[B]{\cdot}$.
Functions \EMPH{$\botfn{\cdot}$}, \EMPH{$\leftfn{\cdot}$}, and \EMPH{$\rightfn{\cdot}$} are defined similarly. 
Given a vertical line $\ell$ defined by $x = a$ and a horizontal line $\ell'$ defined by $y = b$, we sometimes write $\topfn{\ell}$ and $\botfn{\ell}$, and $\leftfn{\ell'}$ and $\rightfn{\ell'}$ in place of $\topfn{a}$ and $\botfn{a}$, and $\leftfn{b}$ and $\rightfn{b}$ respectively.
In Lemma~\ref{lma:stronger_monotonicity}, we establish that the function $\topfn{\cdot}$ is monotone; \lmamonotonicity generalizes this property to the other functions.
To prove Lemma~\ref{lma:stronger_monotonicity}, we first prove in Lemma~\ref{lma:weak_monotonicity} that for $a_1$, $a_2$, and $a_3$ with $a_1 < a_2 < a_3$, $\topfn{a_2}$ is higher than at least one of $\topfn{a_1}$ or $\topfn{a_3}$. 
\begin{lemma}\phantomsection\label{lma:weak_monotonicity}
    Consider a cell $B \in \B$ and three vertical lines $\ell_1, \ell_2, \ell_3$ with $x(\ell_1) < x(\ell_2) < x(\ell_3)$ that intersect $B$. 
    Then, $\topfn{\ell_2} \geq \min\{\topfn{\ell_1}, \topfn{\ell_3}\}$.
\end{lemma}
\begin{proof}
    Let $p_i = (x(\ell_i),\topfn{\ell_i})$ for $1 \leq i \leq 3$. 
    Assume our supposition is false: i.e., that $y(p_2) < \min\{y(p_1), y(p_3)\}$. 
    Then, $p_2$ cannot lie on the top edge of $S'_B$ --- this would imply that $p_1$ and $p_3$ lie outside $B$. 
    So, $p_2 \in \partial F$ and the top edge of $S_{p_2}$ intersects $\partial P$ (by Observation~\ref{obs:top_points}); let $q$ be a point in this intersection. 
    Note that $x(q) \in [x(p_2) - \frac{1}{2}, x(p_2) + \frac{1}{2}]$ and $y(q) = y(p_2) + \frac{1}{2}$. 
    Suppose $x(q) \leq x(p_2)$.
    \begin{figure}[ht]
        \centering
        \includegraphics[width=0.25\linewidth,page = 11]{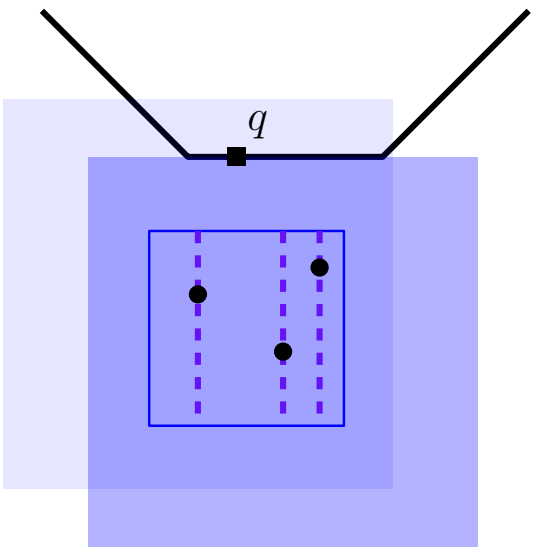}
        \caption{Illustration of Lemma~\ref{lma:weak_monotonicity}.
        Vertical lines $\ell_1$, $\ell_2$, and $\ell_3$ are drawn in dashed purple and the $p_i: = \topfn{\ell_i}$ are marked with black disks.
        The point $q \in \partial P$ (marked with a black square) is a point on the top edge of $S_{p_2}$ to the left of $p_2$.
        If $y(p_1) > y(p_2)$, $S_{p_1}$ contains $q$ in its interior, a contradiction.} 
        \label{fig:weak_monotonicity}
    \end{figure}    
        
    Since $x(\ell_1) < x(\ell_2)$ and $\ell_1$ and $\ell_2$ both intersect $B$, a subset of a half-unit square, $x(p_1) \in [x(p_2) - \frac{1}{2}, x(p_2)]$. 
    As $q$ is to the left of $p_2$, $x(q) \in [x(p_1) - \frac{1}{2}, x(p_1) + \frac{1}{2}]$. 
    Similarly, we have $y(p_1) \in (y(p_2) ,y(p_2) + \frac{1}{2}]$; so $y(q) \in [y(p_1), y(p_1) + \frac{1}{2})$ (note the half open interval). 
    This implies that $S_{p_1}$ contains a point strictly above $q$ and is therefore not a subset of $P$. 
    Hence $p_1 \notin F$, a contradiction. 
    See Figure~\ref{fig:weak_monotonicity}.

    If $x(q) > x(p_2)$, on applying a symmetric argument as above to $q$ and $p_3$ instead, we arrive at the contradiction that $p_3 \notin F$. 
\end{proof}

\begin{lemma}\phantomsection\label{lma:stronger_monotonicity}
    Consider a perfect cell $C \in \C$ and three vertical lines $\ell_1, \ell_2, \ell_3$ with $x(\ell_1) < x(\ell_2) < x(\ell_3)$ that intersect $C$. 
    Then, either $\topfn{\ell_1} \leq \topfn{\ell_2} \leq \topfn{\ell_3}$ or $\topfn{\ell_1} \geq \topfn{\ell_2} \geq \topfn{\ell_3}$.
\end{lemma}
\begin{proof}
    Let $B$ be the cell that contains the perfect cell $C$. 
    By definition of a perfect cell, all points in $C$ are either to the left of $t_B$ or all to the right. 
    Suppose, without loss in generality, that they lie to the left. 
    Assume our claim is incorrect, then $\topfn{\ell_1}$, $\topfn{\ell_2}$, and $\topfn{\ell_3}$ are distinct.
    
    We have two cases: Either the middle one, $\topfn{\ell_2}$, is lower than the other two, or it is higher. 
    By Lemma~\ref{lma:weak_monotonicity}, we infer that the former case is impossible. In the latter case, the lines $\ell_2$, $\ell_3$, and the line through $t_B$ form a triple of the same type, so this is also an impossibility.
\end{proof}
Equivalently, Lemma~\ref{lma:stronger_monotonicity} states that $\topfn[C]{\cdot}$ is a \textit{monotone function} for every $C \in \C$.
Using similar arguments, we can show that $\botfn[C]{\cdot}$, $\rightfn[C]{\cdot}$, and $\leftfn[C]{\cdot}$ are also monotone functions.
\begin{lemma}[\lmamonotonicity]\label{lma:weaker_monotonicity}
    For any perfect cell $C \in \C$, 
    $\topfn[C]{\cdot}$, $\botfn[C]{\cdot}$, $\rightfn[C]{\cdot}$, and
    $\leftfn[C]{\cdot}$ are monotone functions.
\end{lemma}

We show a generalization of \lmamonotonicity, which we call the \lmagroupmonotonicity, in Section~\ref{sec:group_monotonicity}:
Specifically, we show that the four functions are all increasing\footnote{A function $f \colon{} A \to B$, where $A, B \subseteq \reals$, is \textit{increasing} (sometimes also called \textit{non-decreasing}) if $f(x_1) \leq f(x_2)$ when $x_1 \leq x_2$.} or all decreasing.
We actually do not need \lmagroupmonotonicity in our analysis (Section~\ref{sec:group_monotonicity} can therefore be safely skipped); however, another strengthening of \lmamonotonicity, called the \lmastrongmonotonicity, is crucial to our algorithm. 
Before proving this result in Section~\ref{sec:variables_constraints}, we show that $\topfn[C]{\cdot}$, $\botfn[C]{\cdot}$, $\rightfn[C]{\cdot}$, and
$\leftfn[C]{\cdot}$ can be computed efficiently in the following section.

\subsubsection{Computing monotone functions}\phantomsection\label{sec:computing_tops}
Since we will need to compute $\topfn[C]{\cdot}$, $\botfn[C]{\cdot}$, $\rightfn[C]{\cdot}$, and $\leftfn[C]{\cdot}$ of various values during our reduction, we need to describe (and store) them efficiently.
While (a generalization of) Observation~\ref{obs:top_points} immediately implies that the four functions are piecewise linear, we need to show that the number of such ``pieces'' is ``small''.
We do so by showing that either all points in the interior of an edge of $C$ are in the graph of $\topfn[C]{\cdot}$ (resp. the other three functions) or none of them are (see Corollary~\ref{coro:decomposing_boundary_into_edges})
Towards this end, we first prove two observations.

Given an edge $e = (v_1, v_2)$ of a polygon $P$, we use the typical convention (see \cite[Chapter 2]{de_berg_computational_2008}) that $P$ locally lies to the left of the vector $\overrightarrow{v_1v_2}$.
\begin{observation}\phantomsection\label{obs:top_edge}
    Consider a perfect cell $C \in \C$ and an edge $e = (v_1, v_2)$ of $C$.
    Let $p$ be a point in the interior of $e$ and let $\ell$ be the vertical line through $p$.
    Then, there exists a small $\epsilon > 0$ such that all points above $p$ on $\ell$ within distance $\epsilon$ lie outside $C$ if, and only if, $x(v_1) > x(v_2)$.
\end{observation}
\begin{proof}
    Consider the normal vector $\overrightarrow{n}$ to $e$ that points to the interior of $C$:
    \[
        \overrightarrow{n} = (-(y(v_2)-y(v_1)),\ x(v_2)-x(v_1))
    \]
    The points above $p$ on $\ell$ lie outside $C$ if, and only if, the upward vertical vector $\overrightarrow{u} = (0,1)$ has a negative inner product with $\overrightarrow{n}$: We have $\overrightarrow{u} \cdot \overrightarrow{n} = x(v_2) - x(v_1) < 0$.
    This proves the claim.
\end{proof}
\begin{observation}\phantomsection\label{obs:decomposing_T_C_into_edges}
    Consider a perfect cell $C \in \C$.
    Let $e = (v_1,v_2)$ be an edge of $C$ and let $p$ and $q$ be two points in the interior of $e$. 
    Then, $\topfn{x(p)} = y(p)$ if, and only if, $\topfn{x(q)} = y(q)$. 
\end{observation}
\begin{proof}
    We show the forward direction, we simply swap $p$ and $q$ to get the reverse direction.
    Consider the vertical lines $\ell_p$ and $\ell_q$ through $p$ and $q$.
    Since $\topfn{\ell_p} = y(p)$, no point above $p$ on $\ell_p$ is in $C$.
    From Observation~\ref{obs:top_edge}, we infer that $x(v_1) > x(v_2)$.
    Again, from Observation~\ref{obs:top_edge}, there exists a small $\delta > 0$ such that all points above $q$ on $\ell_q$ within distance $\delta$ lie outside $C$.
    By Lemma~\ref{lma:vertical_convexity}, this implies that there is no point above $q$ on $\ell_q$ is in $C$, showing that $\topfn{x(q)} = y(q)$ as required.
\end{proof}
Observation~\ref{obs:decomposing_T_C_into_edges} can be readily generalized as follows:
\begin{corollary}\phantomsection\label{coro:decomposing_boundary_into_edges}
    Consider a perfect cell $C \in \C$.
    Let $e = (v_1,v_2)$ be an edge of $C$ and let $p$ and $q$ be two points in the interior of $e$. 
    Then:
    \begin{enumerate}[(i)]
        \item $\topfn{x(p)} = y(p)$ if, and only if, $\topfn{x(q)} = y(q)$.
        \item $\botfn{x(p)} = y(p)$ if, and only if, $\botfn{x(q)} = y(q)$.
        \item $\rightfn{y(p)} = x(p)$ if, and only if, $\rightfn{y(q)} = x(q)$.
        \item $\leftfn{y(p)} = x(p)$ if, and only if, $\leftfn{y(q)} = x(q)$.
    \end{enumerate}
\end{corollary}
We devise a procedure \EMPH{\algcomputechains} to efficiently store the four functions $f \in \{\topfn{\cdot}, \botfn{\cdot}, \leftfn{\cdot}, \rightfn{\cdot}\}$ as their graphs $\{(z,f(z) \mid z \in \dom{f}\}$. In particular, we store them as collections of polylines. 

\algcomputechains is informed by Corollary~\ref{coro:decomposing_boundary_into_edges}: For each vertex $v$ of $C$, we determine --- and add to --- the graphs that $v$ is in\footnote{Note that a point $p \in \partial C$ can be in more than one graph; see Figure~\ref{fig:perfect cells}, \textit{Right} for an example.} by checking if $C$ is below (resp. above, to the left of, or to the right of) $v$. 
For an edge $e$ of $C$, compute the midpoint $e_{\text{mid}}$ of $e$ and add $e^\circ$ (the interior of $e$) to the graphs that contain $e_{\text{mid}}$. 
Computing which graphs a point $p \in \partial C$ belongs to can be done using standard orientation tests in constant time.
Before proving the main result of this section (Lemma~\ref{lma:computing_chains}), we make two important remarks:
\begin{remark}\phantomsection\label{remark:not_all_points_are_top}
    Note that reflex vertices of $C$ which have a horizontal and vertical edge incident on them do not belong any of the four graphs. 
\end{remark}

\begin{remark}
    We require a technical subtlety in \algcomputechains: along with the polylines themselves, we also keep track of if their endpoints are in the in the set or not. 
\end{remark}

\begin{lemma}\phantomsection\label{lma:computing_chains}
    Given a perfect cell $C \in \C$ which has $n_C$ vertices, \algcomputechains computes $\topfn[C]{\cdot}$, $\botfn[C]{\cdot}$, $\rightfn[C]{\cdot}$, and $\leftfn[C]{\cdot}$ in $\order{n_C}$ time.
    Moreover, if $f$ is any one of these four functions and $a \in \reals$, we can determine if $a \in \dom{f}$ and, if so, compute $f(a)$ in $\order{\log{n_C}}$ time. 
\end{lemma}
\begin{proof}
    The runtime is obvious and the correctness follows from Corollary~\ref{coro:decomposing_boundary_into_edges}.
    Given a point $a \in \reals$, we can compute if $a \in \dom{f}$, where $f$ is one of these function, using a binary search on the vertices of the polylines defining $f$.
    If $a \in \dom{f}$, computing $f(a)$ is straightforward: Given the edge $(u,v)$ of a polyline that the point $(a,f(a))$ lies on, we can use the equation of the line passing through $(u,v)$ to compute $f(a)$ from $a$.
\end{proof}

\subsection{Reduction to Disconnected Monotone 2SAT}\phantomsection\label{sec:variables_constraints}
Our goal in this section is to prove Lemma~\ref{lma:equivalent_to_square_packing}:

\equivalentToSquarePacking*

We quickly recall \EMPH{\DiscoMonTwoSAT{}}, which we defined in Section~\ref{sec:overview_cells}. 
An instance $(Z,\K)$ of \DiscoMonTwoSAT contains a set of variables $Z$ and a collection $\K$ of arity 2 constraints between them.
The domain $\dom{z}$ of each $z \in Z$ is the disjoint union of closed intervals of $\reals$.
A constraint $f$ between two variables $z$ and $z'$ is of the form $z \leq f(z')$ or $z \geq f(z')$.
Each constraint is piecewise linear, monotone, and \EMPH{permissively discontinuous}.
That is, for a constraint of the form $z \leq f(z')$, for every $a \in \dom{x}$ with $\lim_{\hat{x} \to a^+} f(\hat{x}) \neq \lim_{\hat{x} \to a^-} f(\hat{x})$, we have that $f(a)$ must be equal to the \emph{larger} of the two limits (i.e., $f$ is \textit{upper semicontinuous}).
In contrast, for constraints of the form $z \geq f(z')$, $f(a)$ must be equal to the \emph{smaller} of the two limits (i.e., $f$ is \textit{lower semicontinuous}).

Recall, from Remark~\ref{few_center_guesses}, that we guess (i.e., try all possibilities) the subset $\C' \subseteq \C$ of selected perfect cells of size $k$ that contains the centers of the squares.
To prove Lemma~\ref{lma:equivalent_to_square_packing}, we construct $\order{L^2}$ instances of \DiscoMonTwoSAT for each such guess of $\C'$.

Consider a set $\C' \subseteq \C$ of $k$ selected perfect cells within which the centers of potential squares in a packing of $P$ lie. 
We order the perfect cells in $\C'$ arbitrarily as $C_1, C_2, \ldots, C_k$.
For each $1 \leq i \leq k$, let $(x_i,y_i)$ be the variables representing the center of a potential square $S_i$ in $C_i$. 
We define the set of variables $Z = \{x_i,y_i \mid 1 \leq i \leq k\}$.
There are two types of constraints between variables in $Z$: 
\begin{enumerate}[(i)]
    \item \EMPH{Boundary constraints} between $x_i$ and $y_i$ of a potential square $S_i$ and its perfect cell $C_i$ which ensure that the square is placed within its perfect cell.
    \item \EMPH{Bumping constraints} between pairs of squares $S_i$ and $S_j$ which ensure that the squares do not overlap. 
\end{enumerate}
\begin{remark}\phantomsection\label{remark:boundary_and_bumping_constraints}
    Boundary constraints are between variables $x_i$ and $y_i$ for $1 \leq i \leq k$.
    On the other hand, bumping constraints are between variables $x_i$ and $x_j$ or between $y_i$ and $y_j$ when $i \neq j$.
    Note that there are no constraints between $x_i$ and $y_j$ when $i\neq j$.
\end{remark}
In the previous section, we defined the monotone functions $\topfn[C]{\cdot}$, $\botfn[C]{\cdot}$, $\rightfn[C]{\cdot}$, and $\leftfn[C]{\cdot}$ for a perfect cell $C \in \C$: their graphs precisely define the boundary constraints between variables $x_i$ and $y_i$.
Specifically, we have four constraints for the cell $C_i \in \C'$: (i) $y_i \leq \topfn[C_i]{x_i}$, (ii) $y_i \geq \botfn[C_i]{x_i}$, (iii) $x_i \leq \rightfn[C_i]{y_i}$, and (iv) $x_i \geq \leftfn[C_i]{y_i}$.

Bumping constraints between variables $x_i$ and $x_j$ or $y_i$ and $y_j$ are considerably easier to define. 
For two potential squares $S_i$ and $S_j$ to remain interior-disjoint, (at least) one of the following must hold:
\begin{enumerate}[(i)]
    \item $x_i \leq x_j - 1$ (i.e., $S_i$ is to the left of $S_j$),
    \item $x_i \geq x_j + 1$ (i.e., $S_i$ is to the right of $S_j$),
    \item $y_i \leq y_j - 1$ (i.e., $S_i$ is below $S_j$),
    \item $y_i \geq y_j + 1$ (i.e., $S_i$ is above $S_j$).
\end{enumerate}
\begin{remark}\phantomsection\label{remark:few_bumping_constraints}
    For each pair of potential squares $S_i$ and $S_j$, we can afford to guess which one of the four bumping constraints above applies between them.

    Since, for every guessed cell $c$, there is only $\O(1)$ squares within constant radius of $c$, it suffice to check $\O(1)$ many bumping constraints for each of the $\O(L^2)$ potential squares, and hence the total number of bumping constraints is $\O(L^2)$.
    
\end{remark}
The guesses in Remark~\ref{remark:few_bumping_constraints} for bumping constraints, along with the boundary constraints, defines the set of constraints $\K$ between the variables in $Z$. 
In Section~\ref{sec:general_tops} we show that these constraints (and the domains of the variables) can be described efficiently.
We use these results to prove Lemma~\ref{lma:equivalent_to_square_packing} in Section~\ref{sec:reduction_to_2_sat}.

\subsubsection{Constraints}\phantomsection\label{sec:general_tops}
Recall that $\dom{z}$, for a $z \in \{x_i, y_i\}$, was defined in Section~\ref{sec:monotonicity} to be the set of all $z$-coordinates of points in $C_i \in \C'$.
We seek to determine whether there exists a \EMPH{realization vector} 
$\hat{\mathbf{z}}$ for $Z$ that satisfies all constraints in $\K$ such that 
$\hat{z} \in \dom{z}$ for every variable $z \in Z$.
To this end, we first show (in Observations~\ref{obs:domains_small} and \ref{obs:computing_domains}) that the domains of these variables can be computed efficiently.
\begin{observation}\phantomsection\label{obs:domains_small}
 Consider a variable $z \in Z$.
 Then, $z \in \{x_i,y_i\}$ for some $1 \leq i \leq k$.
 If $n_i$ denotes the number of vertices of $C_i$, then $\dom{z}$ is the union of $\order{n_i}$ disjoint closed intervals of $\reals$. 
 Therefore, storing the set $\{\dom{z} \mid z \in Z\}$ requires $\order{L^2n}$ space.
\end{observation}

As corollaries of Observation~\ref{obs:domains_small}, we have:
\begin{observation}\phantomsection\label{obs:domains_are_compact}
    For all $z \in Z$, $\dom{z}$ is a compact set.
\end{observation}
\begin{observation}\phantomsection\label{obs:computing_domains}
    The set $\{\dom{z} \mid z \in Z\}$ can be computed in $\order{L^2n}$ time.
\end{observation}
\begin{proof}
Consider a variable $z \in Z$ and let $C_i$ denote the perfect cell it is associated with.
Note that $C_i$ is the disjoint union of polygons. 
We walk through each polygon of $C_i$ to determine the range of $z$--values in it.
Since $C_i$ is $z$--convex (by Lemma~\ref{lma:vertical_convexity}), $\dom{z}$ is the (disjoint) union of these intervals.
The promised runtime is now obvious.
\end{proof}

Let \EMPH{$\K(z,w)$} denote the set of constraints between variables $z$ and $w$ of $Z$.
It is convenient to drop the geometric notions of ``left'', ``right'', ``above'', and ``below'' between variables $z$ and $w$ in $Z$ and instead define the constraints between them using just two functions:\footnote{It is useful to read these functions as ``$\topfn{\cdot}$ from $z$ to $w$'' and ``$\botfn{\cdot}$ from $z$ to $w$'' respectively.} $\topfngen{z}{w}$ and $\botfngen{z}{w}$.
Given a realization $\hat{z}$, $\topfngen[\hat{z}]{z}{w}$ and $\botfngen[\hat{z}]{z}{w}$ return the largest and smallest value of $w$ subject to the constraints $\K(z,w)$ and that $z = \hat{z}$.
We therefore have:
\begin{observation}\phantomsection\label{obs:explaining_tops_boundary_constraints}
    If $z = x_i$ and $w = y_i$ for some $1 \leq i \leq k$, $\topfngen{z}{w} = \topfn[C_i]{\cdot}$ and $\botfngen{z}{w} = \botfn[C_i]{\cdot}$.
    Moreover, $\topfngen{w}{z} = \rightfn[C_i]{\cdot}$ and $\botfngen{w}{z} = \leftfn[C_i]{\cdot}$. 
\end{observation}
Bumping constraints can also be efficiently represented using $\topfngen{z}{w}$ and $\botfngen{z}{w}$:
\begin{observation}\phantomsection\label{obs:explaining_tops_bumping_constraints}
    Let $z = x_i$ and $w = x_j$ or $z = y_i$ and $w = y_j$ for some $1 \leq i, j \leq k$ such that $|\K(z,w)| \geq 1$.
    Then, one of two cases occur:
    \begin{enumerate}[(i)]
        \item $\topfngen[\hat{z}]{z}{w} \in \ell$ where $\ell$ is the line $z = w + 1$ and $\botfngen[\hat{z}]{z}{w}$ is unbounded for all realizations $\hat{z}$, or
        \item $\topfngen[\hat{z}]{z}{w}$ is unbounded for all realizations $\hat{z}$ and $\botfngen[\hat{z}]{z}{w} \in \ell$ where $\ell$ is the line $z = w - 1$.
    \end{enumerate}
\end{observation}
The following observation is now immediate:
\begin{observation}\phantomsection\label{obs:tops_are_permissive}
    For any two variables $z,w \in Z$ with $|\K(z,w)| \geq 1$, the constraints $w \leq \topfngen[z]{z}{w}$ and $w \geq \botfngen[z]{z}{w}$ have permissive discontinuity.
\end{observation}

Note that we have been (deliberately) vague in defining the domains and ranges of $\topfngen{z}{w}$ and $\botfngen{z}{w}$ above.
For boundary constraints, they are maps from $\dom{z}$ to $\dom{w}$; however, for bumping constraints, they are maps from $\reals$ to the set \EMPH{$\extreals$} of extended reals (i.e., $\extreals := \reals \cup \{-\infty, \infty\}$).
In order to prove that $(Z,\K)$ is an instance of \DiscoMonTwoSAT in Lemma~\ref{lma:one_instance_of_2sat}, we must first prove the \lmastrongmonotonicity which states that every constraint in $\K$ is monotone.
We first make this following simple observation.
\begin{observation}\phantomsection\label{obs:top_bot_are_nice_for_bumping}
    Let $z = x_i$ and $w = x_j$ or $z = y_i$ and $w = y_j$ for some $1 \leq i, j \leq k$ such that $|\K(z,w)| \geq 1$.
    Then, both $\topfngen{z}{w}$ and $\botfngen{z}{w}$ are monotone functions.
\end{observation}
\begin{lemma}[\lmastrongmonotonicity]\label{lma:strong_monotonicity}
    For any two variables $z,w \in Z$ with $|\K(z,w)| \geq 1$, $\topfngen{z}{w}$ and $\botfngen{z}{w}$ are monotone functions.
\end{lemma}
\begin{proof}
    From Remark~\ref{remark:boundary_and_bumping_constraints}, we have three cases: (i) $z = x_i$ and $w = y_i$ for some $1 \leq i \leq k$, (ii) $z = y_i$ and $w = x_i$ for some $1 \leq i \leq k$, or (iii) $z = x_i$ and $w = x_j$ or $z = y_i$ and $w = y_j$ for some $1 \leq i, j \leq k$.
    In the first case, the claim follows from Observation~\ref{obs:explaining_tops_boundary_constraints} and \lmamonotonicity.
    The second case is symmetric to the first and the claim follows similarly.
    The proof for the third case is a direct consequence of Observation~\ref{obs:top_bot_are_nice_for_bumping}.
\end{proof}
We can now show our last result in this section.
\begin{lemma}\label{lma:one_instance_of_2sat}
    $(Z,\K)$ is an instance of \DiscoMonTwoSAT.
\end{lemma}
\begin{proof}
    The domains of each $z \in Z$ is a union of closed intervals (from Observation~\ref{obs:domains_small}), the constraints in $\K$ are piecewise linear (by combining Corollary~\ref{coro:decomposing_boundary_into_edges} and Observation~\ref{obs:explaining_tops_boundary_constraints} for boundary constraints and by Observation~\ref{obs:explaining_tops_bumping_constraints} for bumping constraints), monotone (by the \lmastrongmonotonicity), and have permissive discontinuity (from Observation~\ref{obs:tops_are_permissive}).
\end{proof}


\subsubsection{Reduction step}\phantomsection\label{sec:reduction_to_2_sat}
We are finally ready to show a reduction from \SquarePacking to \DiscoMonTwoSAT by proving Lemma~\ref{lma:equivalent_to_square_packing}.
Consider a packing $\S = \{S_1, S_2 \dots S_k\}$ of $k$ unit squares into $P$.
We say that $(Z,\K)$ constructed in Section~\ref{sec:general_tops} \EMPH{conforms} to $\S$ if: 
\begin{enumerate}[(i)]
    \item The set $\C'$ of selected perfect cells defining $(Z,\K)$ contains the centers of $\S$ \textbf{and}
    \item The centers of $\S$ satisfy the bumping constraints in $\K$.
\end{enumerate}

The following lemma is a direct consequence of Observations~\ref{obs:explaining_tops_boundary_constraints} and \ref{obs:explaining_tops_bumping_constraints}.
\begin{lemma}\phantomsection\label{lma:weak_equivalent_to_square_packing}
    There exists a realization $\hat{\mathbf{z}}$ of $Z$ such that:
    \begin{enumerate}[(i)]
        \item $\hat{z} \in \dom{z}$ for all $z \in Z$, \textbf{and}
        \item $(\hat{z},\hat{w})$ satisfies $\topfngen{z}{w}$ and $\botfngen{z}{w}$ for every distinct ordered pair in $Z \times Z$ with $|\K(z,w)| \geq 1$, 
    \end{enumerate}
    if, and only if, there is a packing $\S$ of $k$ unit squares that $(Z,\K)$ conforms to.
\end{lemma}

We now prove the main result of this section: To solve \SquarePacking, it suffices to solve $2^{\order{L^2}}$ instances of \DiscoMonTwoSAT.

\equivalentToSquarePacking*

\begin{proof}
    Given a polygon $P$, we first compute its feasible packing region $F$ in $\order{n \log{n}}$ time~\cite{AgarwalSchwarzkopfSharir1996,AgarwalSharir2000,FogelHalperin2007}.
    Next, we construct its perfect cells using \algdecomposeintocells in $\order{L^2 \cdot n \log{n}}$ time (from Lemma~\ref{lma:decompose_into_cells_is_fast}).
    For each guess of the collection of selected perfect cells (see Remark~\ref{few_center_guesses}) and the bumping constraints between potential squares (see Remark~\ref{remark:few_bumping_constraints}), 
    consider the set of variables $Z$ and the constraints $\K$.
    This constraint program $(Z,\K)$ is an instance of \DiscoMonTwoSAT{} by Lemma~\ref{lma:one_instance_of_2sat}.
    Note that (i) now follows from Remark~\ref{few_center_guesses} and Lemma~\ref{lma:weak_equivalent_to_square_packing} and (ii) is a consequence of Remarks~\ref{few_center_guesses} and \ref{remark:few_bumping_constraints}.
    Given the perfect cell decomposition of $P$, each instance of $\instances$ can be constructed in $\order{n}$ time --- The domains of each variable is computed as in Observation~\ref{obs:computing_domains} and the constraints as in \algcomputechains (see also Lemma~\ref{lma:computing_chains}).
    $\instances$ can therefore be constructed in $2^{\order{L^2}} \cdot n \log{n}$ time as required by (iii).
\end{proof}



\subsection{Group monotonicity}\label{sec:group_monotonicity}
In this section, we show that Lemma~\ref{lma:weaker_monotonicity} can be strengthened in the following sense:
\begin{restatable}[\lmagroupmonotonicity]{lemma}{groupmono}\label{lma:group_monotonicity}
    For any perfect cell $C \in \C$, 
    $\topfn[C]{\cdot}$, $\botfn[C]{\cdot}$, $\rightfn[C]{\cdot}$, and
    $\leftfn[C]{\cdot}$ are monotone functions.
    Moreover, either all four functions are increasing or all four functions are decreasing.
\end{restatable}

Note that this result is \textbf{\textit{not}} used to prove our main results on \SquarePacking: Theorems~\ref{thm:fpt} and \ref{thm:eptastheoremexplicit}; so this section can be safely skipped by a reader only interested in understanding these results.
We include it here in the hopes that this stronger claim can be used to improve the runtimes stated in Theorems~\ref{thm:fpt} and \ref{thm:eptastheoremexplicit} in future work.
To this end, we first prove the following three claims.
\begin{observation}\label{obs:no_left_above_top}
    Consider a perfect cell $C \in \C$ and vertical line $\ell$ which intersects $C$.
    Assume that there exists a horizontal line $\ell'$ strictly above $\topfn{\ell}$ which also intersects $C$.
    Then, $\rightfn{\ell'} > x(\ell)$ if, and only if, $\leftfn{\ell'} > x(\ell)$.
    Similarly, if there exists a horizontal line $\ell'$ strictly below $\botfn{\ell}$ which intersects $C$, then $\rightfn{\ell'} > x(\ell)$ if, and only if, $\leftfn{\ell'} > x(\ell)$.
\end{observation}
\begin{proof}
    We prove the first claim, the second follows symmetrically.
    Clearly, if $\leftfn{\ell'} > x(\ell)$, then $\rightfn{\ell'} \geq \leftfn{\ell'} > x(\ell)$.
    For the forward direction, assume, on the contrary, that $\leftfn{\ell'} \leq x(\ell) < \rightfn{\ell'}$. 
    Since $C$ is $x$--convex (by Lemma~\ref{lma:vertical_convexity}), the point $(x(\ell), y(\ell')) \in C$.
    As $\topfn{\ell} < y(\ell')$, this contradicts the definition of $\topfn{\ell}$.
\end{proof}
We say that a monotone function $f$ is \textit{\weaklyincreasing} (resp. \textit{\weaklydecreasing}) if it is non-constant and increasing (resp. decreasing)\footnote{Note that \weaklyincreasing and \weaklydecreasing functions are not necessarily \textit{strictly} monotone --- i.e., they might have sections of their domain where they are constant.}. 
Note that an increasing (resp. decreasing) monotone function is either \weaklyincreasing (resp. \weaklydecreasing) or constant; therefore a monotone function is either \weaklyincreasing, constant, or \weaklydecreasing.  
We first show that $\topfn{\cdot}$ and $\botfn{\cdot}$ are (roughly) both increasing or both decreasing.   
\begin{lemma}\label{lma:top_bottom_same_direction_cells}
    Consider a perfect cell $C \in \C$.
    Then:
    \begin{enumerate}[(i)]
        \item If $\topfn{\cdot}$ is \weaklyincreasing, then $\botfn{\cdot}$ is increasing. \label{item:top_bot}
        \item If $\botfn{\cdot}$ is \weaklyincreasing, then $\topfn{\cdot}$ is increasing. 
        \item If $\topfn{\cdot}$ is \weaklydecreasing, then $\botfn{\cdot}$ is decreasing. 
        \item If $\botfn{\cdot}$ is \weaklydecreasing, then $\topfn{\cdot}$ is decreasing. 
    \end{enumerate}
\end{lemma}
\begin{proof}
    We show the first claim, the others follows symmetrically.
    If $\botfn{\cdot}$ is constant, the claim is tautological.
    Assume, for the sake of contradiction, that $\botfn{\cdot}$ is \weaklydecreasing.
    Since $\topfn{\cdot}$ is not constant, there exists $a,b \in \reals$ with $a < b$ such that $\topfn{a} < \topfn{b}$.
    Since $\botfn{\cdot}$ is decreasing, we have two cases: either $\botfn{a} > \botfn{b}$ or $\botfn{a} = \botfn{b}$.
        
    \begin{figure}[ht]
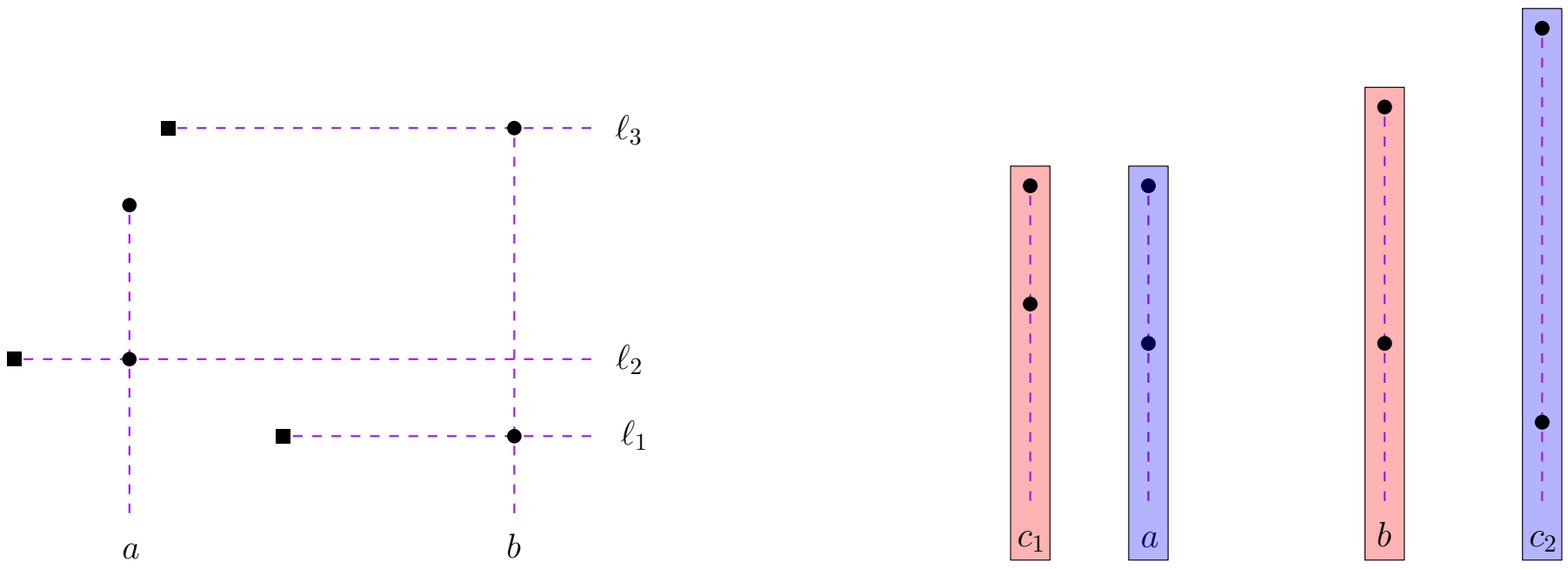

        \centering
        \includegraphics[width=0.35\linewidth,page=15]
        {packing_figures.pdf}
        \hspace{2.5cm}
        \includegraphics[width=0.3\linewidth, page = 16]{packing_figures.pdf}
        \caption{Illustration of Cases~\ref{case:bot_a_more_than_bot_b} and \ref{case:bot_a_is_bot_b} of Lemma~\ref{lma:top_bottom_same_direction_cells}. 
        $\topfn{\cdot}$ is increasing and $\botfn{\cdot}$ is decreasing.
        Points corresponding to $\topfn{\cdot}$ and $\botfn{\cdot}$ of relevant $x$--values are marked with disks while points corresponding to $\leftfn{\cdot}$ are marked with squares. 
        Relevant lines are marked dashed-purple. 
        Left: When $\botfn{a} > \botfn{b}$, the horizontal lines $\ell_1$, $\ell_2$, and $\ell_3$ are a witness to $\leftfn{\cdot}$ being non-monotonic.
        Right: If $\botfn{a} = \botfn{b}$, there is a $c$ such that $\botfn{c} \neq \botfn{b}$ and $\botfn{c} \neq \botfn{a}$: 
        The position of $c$ relative to $a$ and $b$ determines the contradiction.}
        \label{fig:top_bottom_same_direction_cells}
    \end{figure}

    \begin{case}\label{case:bot_a_more_than_bot_b}
        Assume that $\botfn{a} > \botfn{b}$.
        Note that we have $\botfn{b} < \botfn{a} \leq \topfn{a} < \topfn{b}$.
        Consider the three horizontal lines $\ell_1$, $\ell_2$, and $\ell_3$ defined by $y = \botfn{b}$, $y = \botfn{a}$, and $y = \topfn{b}$ respectively.
        Clearly, $\rightfn{\ell_1} \geq b > a$ and $\rightfn{\ell_3} \geq b > a$.
        By Observation~\ref{obs:no_left_above_top}, we have that $\leftfn{\ell_1} > a$ and $\leftfn{\ell_3} > a$.
        However, $\leftfn{\ell_2} \leq a$, so we have a triple of horizontal lines $\ell_1$, $\ell_2$, and $\ell_3$ with $y(\ell_1) < y(\ell_2) < y(\ell_3)$ such that $\leftfn{\ell_1} > a$, $\leftfn{\ell_2} \leq a$, and $\leftfn{\ell_3} > a$: a contradiction since $\leftfn{\cdot}$ is monotonic (by Lemma~\ref{lma:weaker_monotonicity}).
        See Figure~\ref{fig:top_bottom_same_direction_cells}, \textit{Left}.
    \end{case}
    \begin{case}\label{case:bot_a_is_bot_b}
        Assume that $\botfn{a} = \botfn{b}$.
        Since $\botfn{\cdot}$ is not constant, there exists a $c \in \dom{x}$ such that $\botfn{c} \neq \botfn{a}$: Since $\botfn{a} = \botfn{b}$, we also have $\botfn{c} \neq \botfn{b}$.
        As $\botfn{\cdot}$ is monotonic (by Lemma~\ref{lma:weaker_monotonicity}), we have two cases: either $c < a$ or $c > b$.
        In the former case, we have $\botfn{c} > \botfn{a} = \botfn{b}$.
        Since $\topfn{\cdot}$ is increasing, we have $\topfn{c} \leq \topfn{a} < \topfn{b}$.
        We can therefore apply the argument from Case~\ref{case:bot_a_more_than_bot_b} to the pair $(c,b)$ instead to arrive at a contradiction.
        In the latter case, we have $\botfn{c} < \botfn{b} = \botfn{a}$ and $\topfn{c} \geq \topfn{b} > \topfn{a}$.
        Applying the argument from Case~\ref{case:bot_a_more_than_bot_b} to the pair $(a,c)$ instead, we arrive at a contradiction.
        See Figure~\ref{fig:top_bottom_same_direction_cells}, \textit{Right}.
    \end{case}
    This shows that if $\topfn{\cdot}$ is \weaklyincreasing, then $\botfn{\cdot}$ is increasing.
    The others follow symmetrically by appropriately swapping the roles of $\topfn{\cdot}$ and $\botfn{\cdot}$ and the roles of $\leftfn{\cdot}$ and $\rightfn{\cdot}$ in the above argument.
\end{proof}
The following corollary is symmetric to Lemma~\ref{lma:top_bottom_same_direction_cells}. 
\begin{corollary}\label{coro:top_bottom_same_direction_cells}
    Consider a perfect cell $C \in \C$.
    Then:
    \begin{enumerate}[(i)]
        \item If $\rightfn{\cdot}$ is \weaklyincreasing, then $\leftfn{\cdot}$ is increasing. 
        \item If $\leftfn{\cdot}$ is \weaklyincreasing, then $\rightfn{\cdot}$ is increasing. \label{item:left_right} 
        \item If $\rightfn{\cdot}$ is \weaklydecreasing, then $\leftfn{\cdot}$ is decreasing. 
        \item If $\leftfn{\cdot}$ is \weaklydecreasing, then $\rightfn{\cdot}$ is decreasing. 
    \end{enumerate}
\end{corollary}

We now establish a relationship between $\topfn{\cdot}$ and $\leftfn{\cdot}$ and between $\botfn{\cdot}$ and $\rightfn{\cdot}$.

\begin{lemma}\label{lma:top_left_same_direction_cells}
    Consider a perfect cell $C \in \C$. 
    Then:
    \begin{enumerate}[(i)]
        \item $\topfn{\cdot}$ is \weaklyincreasing, if, and only if, $\leftfn{\cdot}$ is \weaklyincreasing.
        \item $\botfn{\cdot}$ is \weaklyincreasing, if, and only if, $\rightfn{\cdot}$ is \weaklyincreasing.
        \item $\topfn{\cdot}$ is \weaklydecreasing, if, and only if, $\leftfn{\cdot}$ is \weaklydecreasing.
        \item $\botfn{\cdot}$ is \weaklydecreasing, if, and only if, $\rightfn{\cdot}$ is \weaklydecreasing.
    \end{enumerate}
\end{lemma}
\begin{proof}
    We again just prove the first claim, the others follows symmetrically.
    We first show the forward direction: if $\topfn{\cdot}$ is \weaklyincreasing, then $\leftfn{\cdot}$ is \weaklyincreasing.
\begin{figure}[ht]
    \centering
    \includegraphics[width=0.35\linewidth,page=17]
    {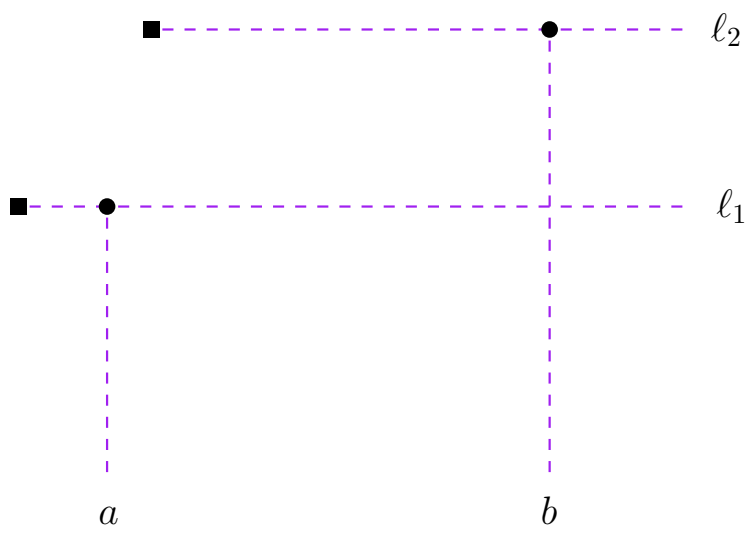}
    \caption{Illustration of Lemma~\ref{lma:top_left_same_direction_cells}. 
    Points corresponding to $\topfn{\cdot}$ of relevant $a$ and $b$ are marked with disks while points corresponding to $\leftfn{\cdot}$ of $\ell_1$ and $\ell_2$ are marked with squares. 
        Relevant lines are marked dashed-purple. }
    \label{fig:top_left_same_direction_cells}
\end{figure}

    Since $\topfn{\cdot}$ is not constant, there exists $a,b \in \reals$ with $a < b$ such that $\topfn{a} < \topfn{b}$.
    Consider the two horizontal lines $\ell_1$ and $\ell_2$ defined by $y = \topfn{a}$ and $y = \topfn{b}$ respectively.
    Clearly, $\leftfn{\ell_1} \leq a$.
    By Observation~\ref{obs:no_left_above_top}, we have that $\leftfn{\ell_2} > a$.
    Since $\leftfn{\cdot}$ is monotonic (by Lemma~\ref{lma:weaker_monotonicity}), it follows that $\leftfn{\cdot}$ is \weaklyincreasing.
    The reverse direction is symmetric.
    See Figure~\ref{fig:top_left_same_direction_cells}.
\end{proof}
We can now prove the \lmagroupmonotonicity. 
\groupmono*
\begin{proof}
    The first claim is simply Lemma~\ref{lma:weaker_monotonicity}. If all four functions are constant, we are done.
    We therefore assume that one of the four functions is not constant --- Say $\topfn[C]{\cdot}$ is \weaklyincreasing, the other cases are symmetric. By Lemma~\ref{lma:top_bottom_same_direction_cells} (\ref{item:top_bot}), $\botfn{\cdot}$ is increasing. Moreover, by Lemma~\ref{lma:top_left_same_direction_cells}, $\leftfn{\cdot}$ is \weaklyincreasing. This implies, by Corollary~\ref{coro:top_bottom_same_direction_cells} (\ref{item:left_right}), that $\rightfn{\cdot}$ is increasing. This proves our claim.  
\end{proof}

\section{FPT Algorithm for Disconnected Monotone 2SAT}\label{sec:disco_fpt}

The goal of this section is to prove that \DiscoMonTwoSAT is fixed-parameter tractable with respect to the number of constraints (Theorem~\ref{thm:monotwosatfpt}).
Recall that the domains of the variables in $Z$ and the domains of the functions in $\K$ are given as a disjoint union of closed intervals of $\reals$ in sorted order while the constraints themselves are given as collections of polylines.
For each $z \in Z$, we use $\sizeof{\dom{z}}$ (the \EMPH{complexity of $\dom{z}$}) to denote the number of interval endpoints in $\dom{z}$; the \EMPH{complexity of $Z$}, $\sizeof{Z}$, is $\sum_{z \in Z} \sizeof{\dom{z}}$.  
Similarly, we use $\sizeof{f}$, for a constraint $f \in \K$, to denote the \EMPH{complexity of the constraint}; i.e., $\sizeof{f}$ is the number of vertices in the collection of polylines representing $f$.
The \EMPH{complexity of $\K$}, $\sizeof{\K}$, is defined to be $\sum_{f \in \K} \sizeof{f}$.  
Finally, the \EMPH{complexity of the instance $(Z,\K)$} (or succinctly the \EMPH{total complexity}) is denoted by $\sizeof{Z,\K}$; $\sizeof{Z,\K} := \sizeof{Z} + \sizeof{\K}$.

For an instance $(Z,\K)$ of \DiscoMonTwoSAT, we use $k$ to denote the number of constraints and $n$ to denote its total complexity; i.e., \EMPH{$k = |\K|$} and \EMPH{$n = \sizeof{Z,\K}$}.\footnote{Up to constant factors, this notation matches that of \SquarePacking in Section~\ref{sec:squares_to_disco}; an instance $(P,k)$ of \SquarePacking reduces to a collection of instances of \DiscoMonTwoSAT, each with $\order{k}$ constraints and total complexity $\order{n}$, where $n$ is the number of vertices of $P$ (see Lemma~\ref{lma:equivalent_to_square_packing}).}
\begin{remark}\label{rmk:binary_search}
    Since the domains of variables and constraints are stored as sorted interval endpoints, determining if a given $c \in \reals$ is in their domains takes $\order{\log{n}}$ time using binary search\footnote{Since we are working in the real RAM model, the bit complexity of $c$ does not factor into the running time of the binary search.}.
    Given a $c \in \dom{f}$ where $f \in \K$, note that we can also compute $f(c)$ in $\order{\log{n}}$ time:
    Use binary search to determine the endpoints of the interval of $\dom{f}$ that $c$ lies in; $f(c)$ is obtained by linearly interpolating the values of $f$ at these endpoints.
    This also allows us to determine, given a $c' \in \reals$, if $c' \leq f(c)$ or if $c' \geq f(c)$ in $\order{\log{n}}$ time.
\end{remark}

We now formally state the theorem we seek to prove:
\discfpttheorem*

We will first perform a preprocessing step where we modify a given instance $(Z,\K)$ of \DiscoMonTwoSAT to obtain an equivalent instance $(Z',\K')$ of \DiscoMonTwoSAT where:
\begin{enumerate}[(i)]
    \item $|Z'| \leq 2 \cdot |\K'| + 1$, and\label{item:nice}
    \item There is at most one constraint $f$ between two variables $z$ and $w$ of $Z'$ in $\K'$ of the form $w \leq f(z)$ and at most one constraint $f$ of the form $w \geq f(z)$.
\end{enumerate}

We will refer to instances with the above two properties as \EMPH{nice instances}.
This preprocessing is for notational ease\footnote{This preprocessing step is unnecessary for the \DiscoMonTwoSAT instances that we get through \SquarePacking; they will all have these properties already.}
as it allows to state runtimes in terms of $n$ and $k$ (like in Theorem~\ref{thm:fpt}) without referring to $|Z|$.
Moreover, if there is a constraint $f$ between $z$ and $w$ of the form $w \leq f(z)$; it is \textit{the only} constraint of this form.  
We use \EMPH{$\topfngen{z}{w}$} to denote this constraint.
The constraint of the form $w \geq f(z)$ is denoted by \EMPH{$\botfngen{z}{w}$}.
In Section~\ref{sec:fpt_preprocessing}, we describe an algorithm \EMPH{\algpreprocess} which, given an instance $(Z,\K)$ of \DiscoMonTwoSAT, produces an equivalent nice instance $(Z',\K')$ of \DiscoMonTwoSAT\footnote{\algpreprocess actually returns a tuple whose second component is an instance of \DiscoMonTwoSAT (or \emptypoint) --- we defer these details to Section~\ref{sec:fpt_preprocessing}.}.
We also show that (i) the complexity of $(Z',\K')$ is within a constant factor of that of $(Z,\K)$ (Lemma~\ref{lma:preprocessing_fpt_comp}), and (ii)~\algpreprocess runs in $\order{n}$ time (Lemma~\ref{lma:preprocessing_fpt_time}).
Henceforth, we assume that the given instance $(Z,\K)$ of \DiscoMonTwoSAT is \textit{nice}.

For a variable $z \in Z$, recall that \EMPH{$\hat{z}$} denotes a \EMPH{realization of $z$}: $\hat{z}$ is simply a real number that we assign to $z$.
We let \EMPH{$\realization[z]$} denote a \EMPH{realization vector} (or simply a \EMPH{realization of $Z$} or \EMPH{realization of the instance}); $\realization[z]$ is an element of $\reals^{|Z|}$ which assigns a value $\hat{z}$ to each $z \in Z$.
A realization vector $\realization[z]$ is a \EMPH{feasible solution} of $(Z,\K)$ if:
\begin{enumerate}[(i)]
    \item $\realization[z]$ \EMPH{respects} the domains of every variable in $Z$ --- i.e., for every $z \in Z$, the value $\hat{z}$ assigned by $\realization[z]$ to $z$ is in $\dom{z}$.
    \item $\realization[z]$ \EMPH{respects} the domains of every constraint in $\K$ --- i.e., for every constraint $f \in \K(z,w)$\footnote{Recall that $\K(z,w) \subseteq \K$ denotes the set of constraints between variables $z$ and $w$.} of the form $w \leq f(z)$ or $w \geq f(z)$, the value $\hat{z}$ assigned by $\realization[z]$ to $z$ is in $\dom{f}$.
    \item $\realization[z]$ \EMPH{satisfies} every constraint in $\K$ --- i.e., for every constraint $f \in \K$ of the form $w \leq f(z)$ (resp. $w \geq f(z)$), the tuple $(\hat{z},\hat{w})$ assigned by $\realization[z]$ to $z$ and $w$ satisfies $\hat{w} \leq f(\hat{z})$ (resp. $\hat{w} \geq f(\hat{z})$).
\end{enumerate}
 
To determine if an instance $(Z,\K)$ of \DiscoMonTwoSAT is a \yes instance, we need to find a feasible solution $\realization[z]$ of $(Z,\K)$ or prove that no such realization exists.
Our algorithm \algdisco solves \DiscoMonTwoSAT by constructing a finite (and ``small'') collection $\Pi$ of realizations of $Z$ using the subroutine \algcomputepi and checking if any $\realization[z] \in \Pi$ is a feasible solution of $(Z,\K)$.
\algcomputepi is a recursive algorithm which requires two parameters, a subset $M$ of $Z$ and a variable $t \in M$, in addition to an instance $(Z,\K)$ of \DiscoMonTwoSAT.
\algcomputepi is the technical backbone of our algorithm.
Before detailing its inner workings in the second half of this section, we treat it as a black box and prove Theorem~\ref{thm:monotwosatfpt}.

\begin{figure}[ht]
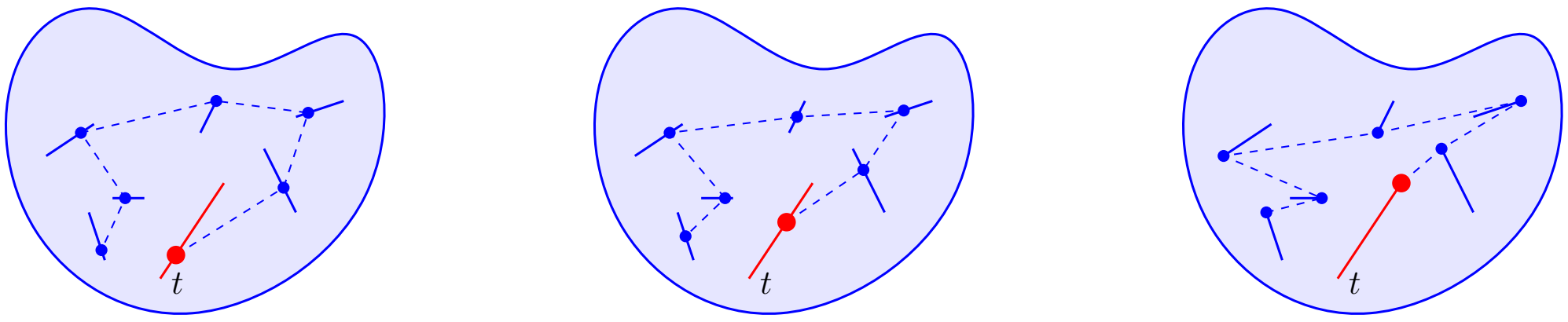

    \centering
    \includegraphics[width=0.23\linewidth,page=37]{packing_figures.pdf}
    \hspace{1.5cm}
    \includegraphics[width=0.23\linewidth,page=27]{packing_figures.pdf}
    \hspace{1.5cm}
    \includegraphics[width=0.23\linewidth,page=28]{packing_figures.pdf}
    
    \caption{A bubble $M$ with the \emph{leading variable} $t$ in red. Moving the \emph{leading variable} $t$ tells us the value of all variables in $M$. This is a copy of Figure~\ref{fig:bubble_repeat_overview}.}
    \label{fig:bubble_repeat}
\end{figure}

\begin{algorithm}[ht]
\caption{\algdisco}\label{alg:fpt_two_sat}
\begin{algorithmic}[1]
\State \textbf{Input:} An instance $(Z,\K)$ of \DiscoMonTwoSAT.
\State \textbf{Output:} \yes if $(Z,\K)$ is a \yes instance of \DiscoMonTwoSAT and \no otherwise. 

\State $t \gets$ first element of $Z$.
\State $M \gets \{t\}$.
\State $\Pi \gets \algcomputepi(Z,\K,M,t)$.
\For{$\realization[z] \in \Pi$}
    \If{$\realization[z]$ is a feasible solution of $(Z,\K)$}
        \State \Return \yes.
    \EndIf
\EndFor
\State \Return \no.
\end{algorithmic}
\end{algorithm}
\paragraph*{Treating ComputeRealizations as a black box}
It is useful to define \AnnDiscoMonTwoSAT, a variant of \DiscoMonTwoSAT, which incorporates the two extra parameters required for \algcomputepi.
Formally, an instance of \EMPH{\AnnDiscoMonTwoSAT} is a four-tuple $(Z,\K,M,t)$ where:
\begin{enumerate}[(i)]
    \item $(Z,\K)$ is an instance of \DiscoMonTwoSAT,
    \item $M \subseteq Z$ and $M \neq \emptyset$. The set $M$ is referred to as the \EMPH{bubble},\label{prop:bubble_non_empty}
    \item $t \in M$. The variable $t$ is called the \EMPH{leading variable} of the bubble, and\label{prop:leader}
    \item For every $w \in M \setminus \{t\}$, there is a function $\proj{t}{w}$ (called the \EMPH{projection function}) such that both constraints $w \leq \proj[t]{t}{w}$ and $w \geq \proj[t]{t}{w}$ between $w$ and $t$ are in $\K$.\label{prop:proj}
\end{enumerate} 
$(Z,\K,M,t)$ is a \yes instance of \AnnDiscoMonTwoSAT if, and only if, $(Z,\K)$ is a \yes instance of \DiscoMonTwoSAT.
Moreover, a realization $\realization[z]$ of $Z$ is a \EMPH{feasible solution} of $(Z,\K,M,t)$ if, and only if, it is a feasible solution of $(Z,\K)$.
\begin{remark}\label{rmk:proj_equal}
The non-empty requirement for the bubble in Property (\ref{prop:bubble_non_empty}) ensures that Property (\ref{prop:leader}) is well-defined.
Property (\ref{prop:proj}) of the instance $(Z,\K,M,t)$ can be interpreted in the following sense: Given an assignment $\hat{t}$ to the leading variable $t$, a variable $w \in M \setminus \{t\}$ must be assigned $\hat{w} = \proj[\hat{t}]{t}{w}$.
In other words, the bubble $M$ has one \textit{degree of freedom}.
See Figure~\ref{fig:bubble_repeat} for an illustration.
For ease of notation moving forward, we define $\proj{t}{t}$ to be the identity function.  
\end{remark}

To show that \algdisco is correct, we need to prove that it suffices to check if there is a feasible solution in $\Pi$, the collection of realizations \algcomputepi returns.
Formally, we establish, in Section~\ref{sec:fpt_final_analysis}:

\begin{restatable}[Correctness of \algcomputepi]{lemma}{realizationcorrect}\phantomsection\label{lma:realization_correct}
    Let $\Pi$ denote the collection of realizations returned by \algcomputepi given an \yes instance $I = (Z,\K,M,t)$ of \AnnDiscoMonTwoSAT.
    Then, there exists a realization $\realization[z] \in \Pi$ which is a feasible solution of $(Z,\K,M,t)$.
\end{restatable}

It is easy to see that Lemma~\ref{lma:realization_correct} suffices to prove that \algdisco returns \yes if, and only if, $(Z,\K)$ is a \yes instance: The forward direction is obvious since we return \yes only if we find a feasible solution of $(Z,\K)$; the reverse direction is a consequence of the above lemma.
To prove Theorem~\ref{thm:monotwosatfpt}, we need to show that \algdisco runs in time $k^{\order{k}} \cdot n \log{n}$.
To do so, we prove the following two properties of \algcomputepi in Section~\ref{sec:fpt_final_analysis}:
\begin{restatable}[Complexity of \algcomputepi]{lemma}{realizationcomp}\phantomsection\label{lma:realization_comp}
    Let $\Pi$ denote the collection of realizations returned by \algcomputepi given an instance $(Z,\K,M,t)$ of \AnnDiscoMonTwoSAT.
    Then, $|\Pi| \in k^{\order{k}}$.
\end{restatable}
\begin{restatable}[Running time of \algcomputepi]{lemma}{realizationtime}\phantomsection\label{lma:realization_time}
    Given an instance $(Z,\K,M,t)$ of \AnnDiscoMonTwoSAT, \algcomputepi returns a collection of realizations of $Z$ in $k^{\order{k}} \cdot n \log{n}$ time.
\end{restatable}
Given Lemmas~\ref{lma:realization_correct},~\ref{lma:realization_comp}, and~\ref{lma:realization_time}, the proof of Theorem~\ref{thm:monotwosatfpt} is immediate:
\discfpttheorem*
\begin{proof}
    We first preprocess our instance $(Z,\K)$ to obtain an equivalent nice instance $(Z',\K')$ (Lemma~\ref{lma:preprocessing_fpt_correct}) in $\order{n \log{n}}$ time (Lemma~\ref{lma:preprocessing_fpt_time}) using our algorithm \algpreprocess.
    Since its complexity is within a constant of that of $(Z,\K)$ (Lemma~\ref{lma:preprocessing_fpt_comp}), our runtimes can be stated in terms of $k$ and $n$.
    For notational convenience, we use $(Z,\K)$ to refer to the preprocessed instance $(Z',\K')$. 
    
    Consider the algorithm \algdisco.
    Clearly, if it returns \yes, then $(Z,\K)$ is a \yes instance of \DiscoMonTwoSAT.
    Moreover, if it returns \no, then there does not exist a $\realization[z] \in \Pi$ which is a feasible solution of $(Z,\K)$.
    Lemma~\ref{lma:realization_correct} proves that $(Z,\K)$ is a \no instance of \DiscoMonTwoSAT as required.

    Given a realization $\hat{z}$ of $z$ and a constraint $f \in \K(z,z')$, we can determine if $\hat{z} \in \dom{z}$ and $\hat{z} \in \dom{f}$ in $\order{\log{n}}$ time (see Remark~\ref{rmk:binary_search}).
    Moreover, we can check if a tuple $(\hat{z},\hat{z}')$ satisfies $f$ in $\order{\log{n}}$ time (Remark~\ref{rmk:binary_search}).
    It follows that determining if a particular $\realization[z] \in \Pi$ is a feasible solution of $(Z,\K)$ takes $\order{k \log{n}}$ time.
    Since $|\Pi| \in k^{\order{k}}$ (by Lemma~\ref{lma:realization_comp}), we can check if there exists a $\realization[z] \in \Pi$ which is a feasible solution of $(Z,\K)$ in $k^{\order{k}} \cdot k \log{n}$ time; the overall runtime now follows since $\Pi$ is also constructed in $k^{\order{k}} \cdot n \log{n}$ time (by Lemma~\ref{lma:realization_time}).
\end{proof}

\begin{figure}[ht]
    \centering
    \includegraphics[width=\linewidth,page=38]{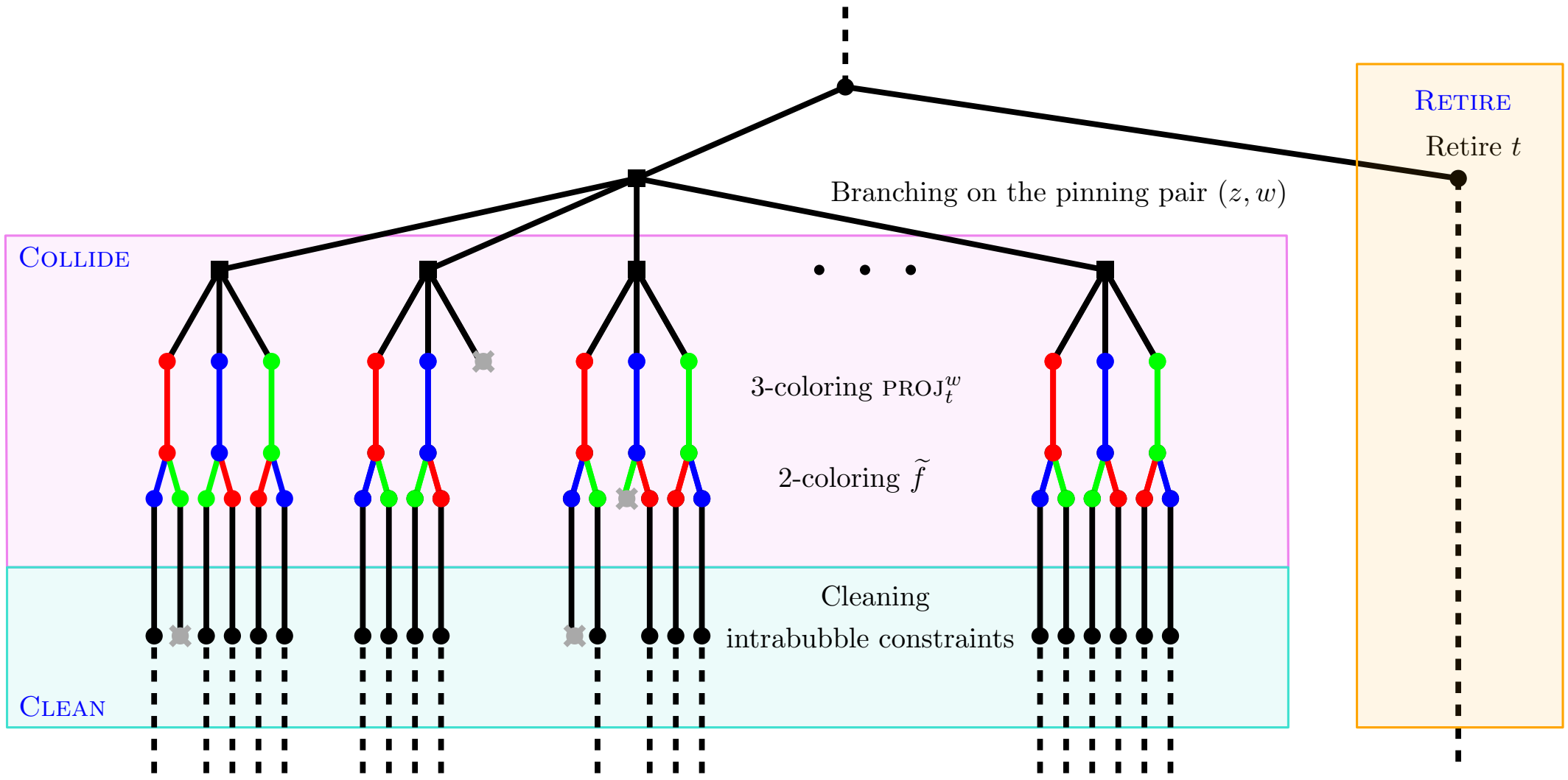}
    \caption{The branching structure of \algcomputepi. Branches where the domain of one of the variables becomes empty are not pursued further. This is a copy of Figure~\ref{fig:branching_structure_copy_overview}.}
    \label{fig:branching_structure_copy}
\end{figure}

\paragraph*{Overview of ComputeRealizations}
The rest of the section is dedicated to designing \algcomputepi; we give an overview here.
Given an instance $(Z,\K,M,t)$ of \AnnDiscoMonTwoSAT, \algcomputepi returns a collection $\Pi$ of realizations of $Z$.
The algorithm is recursive (see also Figure~\ref{fig:branching_structure_copy}); in each recursive call, we will ensure that either (i) the set of variables is updated to $Z \setminus M$ (and therefore its cardinality strictly reduces) using the subroutine \algretire or, (ii) the bubble $M$ is expanded to include one new variable $z \in Z \setminus M$ using subroutines \algcollision and \algcleaning.
We explain these subroutines in the forthcoming paragraphs.
No variable in the bubble ever leaves the bubble; therefore, the height of its \textit{recursion tree} is at most $\order{k}$.
Moreover, we will prove that \algcomputepi branches $\order{k^2}$ times at each node of the recursion tree; this implies that the total number of recursive calls is in $\order{(k^2)^k} \subseteq k^{\order{k}}$.
Finally, excluding the time spent in subsequent recursive calls, we show that each invocation of \algcomputepi runs in $\order{n \log{n}}$.
Unfortunately, the number of constraints, and the complexity of an instance could \textit{increase} through the course of the recursion.
Thankfully, we are able to bound this increase (see Lemma~\ref{lma:realization_time}) in complexity to achieve the promised runtime of $k^{\order{k}} \cdot n \log{n}$.

\begin{algorithm}[ht]
\caption{\algcomputepi}\label{alg:construct_pi}
\begin{algorithmic}[1]
\State \textbf{Input:} An instance $\I = (Z,\K,M,t)$ of \AnnDiscoMonTwoSAT or \emptypoint.
\State \textbf{Output:} A collection $\Pi$ of realizations of $Z$.

\If{the input is \emptypoint}
    \State \Return $\emptyset$.
\EndIf

\State $\Pi \gets \emptyset$ and $\widetilde{\instances} \gets \emptyset$.

\State $(\realization[m],\I') \gets \algretire(\I)$.
\State $\Pi' \gets \algcomputepi(\I')$.\label{line:skip_1}
\State Append $\realization[m]$ to each $\realization[z]' \in \Pi'$ to get $\realization[z]$ and add $\realization[z]$ to $\Pi$.\label{line:skip_2}
\For{each $z \in Z \setminus M$ and $w \in M$}
    \State $\instances' \gets \algcollision(\I,(z,w))$.
    \State For each $\I' \in \instances'$, add $\algcleaning(\I')$ to $\widetilde{\instances}$ .
\EndFor
\State For each $\widetilde{\I} \in \widetilde{\instances}$, add $\algcomputepi(\widetilde{\I})$ to $\Pi$ .
\State \Return $\Pi$.
\end{algorithmic}
\end{algorithm}

We begin \algcomputepi by doing some bookkeeping: If the input instance is \emptypoint, then it simply returns $\emptyset$.
We use \EMPH{\emptypoint} to mean that the input has no variables; so returning $\emptyset$ is justified.
Assume now that its input is an instance $\I = (Z,\K,M,t)$ of \AnnDiscoMonTwoSAT.
If $\I$ is a \yes instance, either there is a feasible solution $\realization^*$ of $\I$ where $\hat{t}$, the value assigned by $\realization[z]^*$ to the leading variable $t$, is equal to $\max{(\dom{t})}$ or there is not.
\algcomputepi produces a feasible solution through \algretire in the former case and through \algcollision and \algcleaning in the latter case.

The subroutine \algretire is formalized in Section~\ref{sec:retirement}, we only give highlights here.
Given an instance $\I = (Z,\K,M,t)$ of \AnnDiscoMonTwoSAT, we set $t$ to $\hat{t} = \max{(\dom{t})}$ in \algretire.
This sets the value for all $w \in M \setminus\{t\}$ too: Recall from Remark~\ref{rmk:proj_equal} that $w = \proj[t]{t}{w}$; therefore, we assign $\hat{w} = \proj[\hat{t}]{t}{w}$ to each such $w$.
We let $\realization[m]$ denote this realization of $M$.
\algretire attempts to return a tuple where the first component is $\realization[m]$, and the second is \emptypoint or an instance $\I' = (Z',\K',M',t')$ of \AnnDiscoMonTwoSAT.
If $Z \setminus M = \emptyset$, the second component is \emptypoint.
Otherwise, $\I'$ is constructed as follows: $Z' = Z \setminus M$, $\K'$ is the restriction of $\K$ to the variables in $Z'$, $t'$ is an arbitrary variable in $Z'$, and $M' = \{t'\}$.
\algretire updates the domains of the variables in $Z'$ to reflect our setting of the variables in $M$ to constants.
If the domain of any variable becomes empty, \algretire returns \nullpoint instead.
We use \EMPH{\nullpoint} to indicate that no output is produced by the algorithm.
It is important to note that this does not stop the execution of \algcomputepi; it simply skips the steps involving \algretire's output (here, Lines~\ref{line:skip_1} and~\ref{line:skip_2}).
\algretire also ensures that there are no variables which have no incident constraints\footnote{We can assign arbitrary values in their domains to these isolated variables, so the set of variables in the instance that \algretire returns is a subset of $Z \setminus M$; we assume equality for now.}.
We will show that \algretire runs in $\order{n \log{n}}$ time (see Lemma~\ref{lma:retirement_time}) and that the complexity of $\I'$ is ``small'' (see Lemma~\ref{lma:retirement_comp} for a precise statement).
On the correctness side, we prove that $\I'$ is a \yes instance of \AnnDiscoMonTwoSAT if there is a feasible solution $\realization^*$ of $\I$ which assigns $\hat{t}=\max{(\dom{t})}$ to its leading variable $t$ (see Lemma~\ref{lma:retirement_correct}).

Importantly, note that $|Z'| < |Z|$ (we have $Z' = Z \setminus M$; $M$ is non-empty by Remark~\ref{rmk:proj_equal}).
Therefore, we can use \algcomputepi to recursively find a collection $\Pi'$ of realizations for $\I'$; appending $\realization[m]$ to each $\realization[z]' \in \Pi'$ gives us a realization $\realization[z]$ of $\I$ which we add to $\Pi$.

The second half of \algcomputepi can be understood as recursively computing the collection $\Pi_{\widetilde{\I}}$ of realizations for $\widetilde{\I} \in \widetilde{\instances}$, where $\widetilde{\instances}$ is a collection of at most $6 \cdot k^2$ instances of \AnnDiscoMonTwoSAT.
Specifically, $\widetilde{\instances}$ contains at most 6 instances for each pair $(z,w)$ of variables, where $z \in Z \setminus M$ and $w \in M$. 
Each $\Pi_{\widetilde{\I}}$ is appended to $\Pi$.
We will show in Lemma~\ref{lma:collision_cleaning} that if $(Z,\K,M,t)$ is a \yes instance and there exists \EMPH{no} feasible solution $\realization^*$ of $(Z,\K,M,t)$ which assigns $\hat{t}=\max{(\dom{t})}$ to $t$, then there exists an instance $\widetilde{\I} \in \widetilde{\instances}$ which is a \yes instance of \AnnDiscoMonTwoSAT.
$\widetilde{\instances}$ is constructed using \algcollision and \algcleaning; we give an overview of these algorithms below.

\begin{figure}[ht]
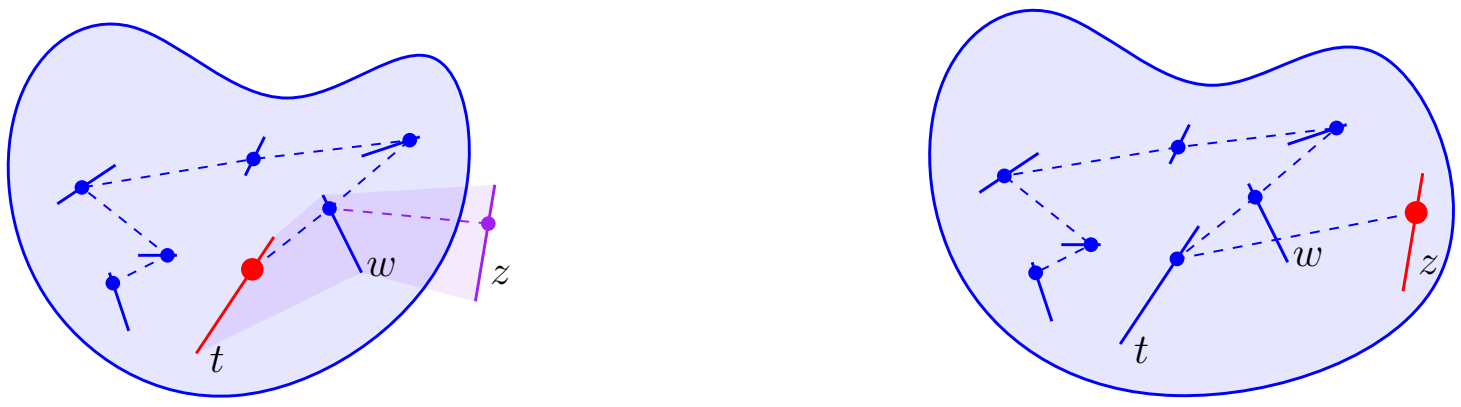

    \centering
    \includegraphics[width=0.24\linewidth,page=29]{packing_figures.pdf}
    \hspace{2.5cm}
    \includegraphics[width=0.25\linewidth,page=30]{packing_figures.pdf}
    \caption{Left: A constraint between a bubble variable $w$ and an outside variable $z$ establishes a relationship between $t$ and $z$. Right: After \algcollision, the new variable $z$ becomes the leading variable of the bubble. This is a copy of Figure~\ref{fig:bubble_collision_copy_overview}.}
    \label{fig:bubble_collision_copy}
\end{figure}

\paragraph*{The subroutines Collide and Clean}
Given $(Z,\K,M,t)$ and a tuple $(z,w) \in (Z \setminus M) \times M$, \algcollision returns a collection $\instances'$ of at most six instances of \AnnDiscoMonTwoSAT.
In each of these instances, $z$ gets added to the bubble and becomes the new leading variable.
That is, for an $(Z',\K',M',t') \in \instances'$, $M' = M \cup \{z\}$ and $t' = z$.
See Figure~\ref{fig:bubble_collision_copy} for an illustration.
While the set of variables remains unchanged across all instances of $\instances'$, the domains of the variables in the bubble are updated differently in each of them, and the constraint set likewise varies across these instances.
This construction is technical, and we provide details in Section~\ref{sec:collision}.
Each instance of $\instances'$ is run through \algcleaning to obtain an updated collection of instances.
We show that \algcollision runs in $\order{k \cdot n}$ time (see Lemma~\ref{lma:collision_time}) and that the complexity of each $\I' \in \instances'$ is ``small'' (see Lemma~\ref{lma:collision_comp}).

The purpose of \algcleaning is to ensure that we maintain a crucial invariant, the \invintrabubble 
which the instances returned by \algcollision may not satisfy.
Informally, the \invintrabubble demands that no constraint between two variables in the bubble is violated for any value of the leading variable in its domain.
\algcleaning iteratively ``chops'' the domain of the leading variable to ensure that an intrabubble constraint is never violated; we show that its overall runtime is $\order{k^2 \cdot n}$ in Lemma~\ref{lma:cleaning_time}.
Given an instance of \AnnDiscoMonTwoSAT, \algcleaning only changes the domains of the variables in the bubble and the domains of the intrabubble constraints.
It returns \nullpoint if any of their domains become empty; otherwise, it returns the \AnnDiscoMonTwoSAT instance with their updated domains.
In Lemma~\ref{lma:cleaning_time}, we prove that \algcleaning runs in $\order{k^2 \cdot n}$ time; in Lemma~\ref{lma:cleaning_comp}, we prove that the instance it returns has ``small'' complexity.


\subsection{Preliminaries}\phantomsection\label{sec:fpt_prelims}
We will require three properties of an instance $\I = (Z,\K,M,t)$ of \AnnDiscoMonTwoSAT that we provide as input to \algcomputepi.
Since \algcomputepi calls itself recursively, it is useful to think of these as \textit{invariants} that we maintain throughout its execution.
The first of these invariants is the \invintrabubble; this requires that no constraint within the bubble is violated for any value of the leading variable in its domain. 
Formally:
\invIntrabubble*

Let $D$ be a disjoint union of finitely-many closed intervals of $\reals$ and consider a function $f \colon D \mapsto \reals$.
The function $f$ is called \EMPH{interval-wise continuous} if, for each interval $[a,b]$ defining $D$, the restriction $f \vert_{[a,b]}$ of $f$ to $[a,b]$ is a continuous function.
Note that this is equivalent to simply saying that $f$ is continuous on $D$ \cite{rudin1987real}; we use ``interval-wise continuous'' instead since it is more descriptive and possibly more intuitive.
We maintain, as a second invariant, that the projection functions are maps from $\dom{t}$ to $\dom{w}$ and are interval-wise continuous.

\begin{restatable}[\invprojectionimage]{inv}{invProjectionImage}\phantomsection\label{inv:invprojectionimage}
    For all variables $w \in M$, $\proj{t}{w}$ maps from $\dom{t}$ to $\dom{w}$ and is interval-wise continuous.
\end{restatable}

Note that \invintrabubble and \invprojectionimage are vacuously true when we initially call \algcomputepi from \algdisco: Our bubble has size 1; i.e., $M = \{t\}$.

Finally, we will maintain that these input instances are \textit{nice instances} of \AnnDiscoMonTwoSAT:
\begin{restatable}[\invnice]{inv}{invNice}\phantomsection\label{inv:invnice}
    $\I$ is a nice instance of \AnnDiscoMonTwoSAT.
\end{restatable}

We will define \textit{nice} instances formally in Section~\ref{sec:fpt_preprocessing} and show that we can preprocess our input \AnnDiscoMonTwoSAT instance to obtain a \textit{nice} instance of the problem.
Prior to that, we prove some basic properties of monotone functions in Section~\ref{sec:basic_comp_monotone} that will be useful through the section.
\subsubsection{Properties of monotone functions}\label{sec:basic_comp_monotone}
\begin{figure}[ht]
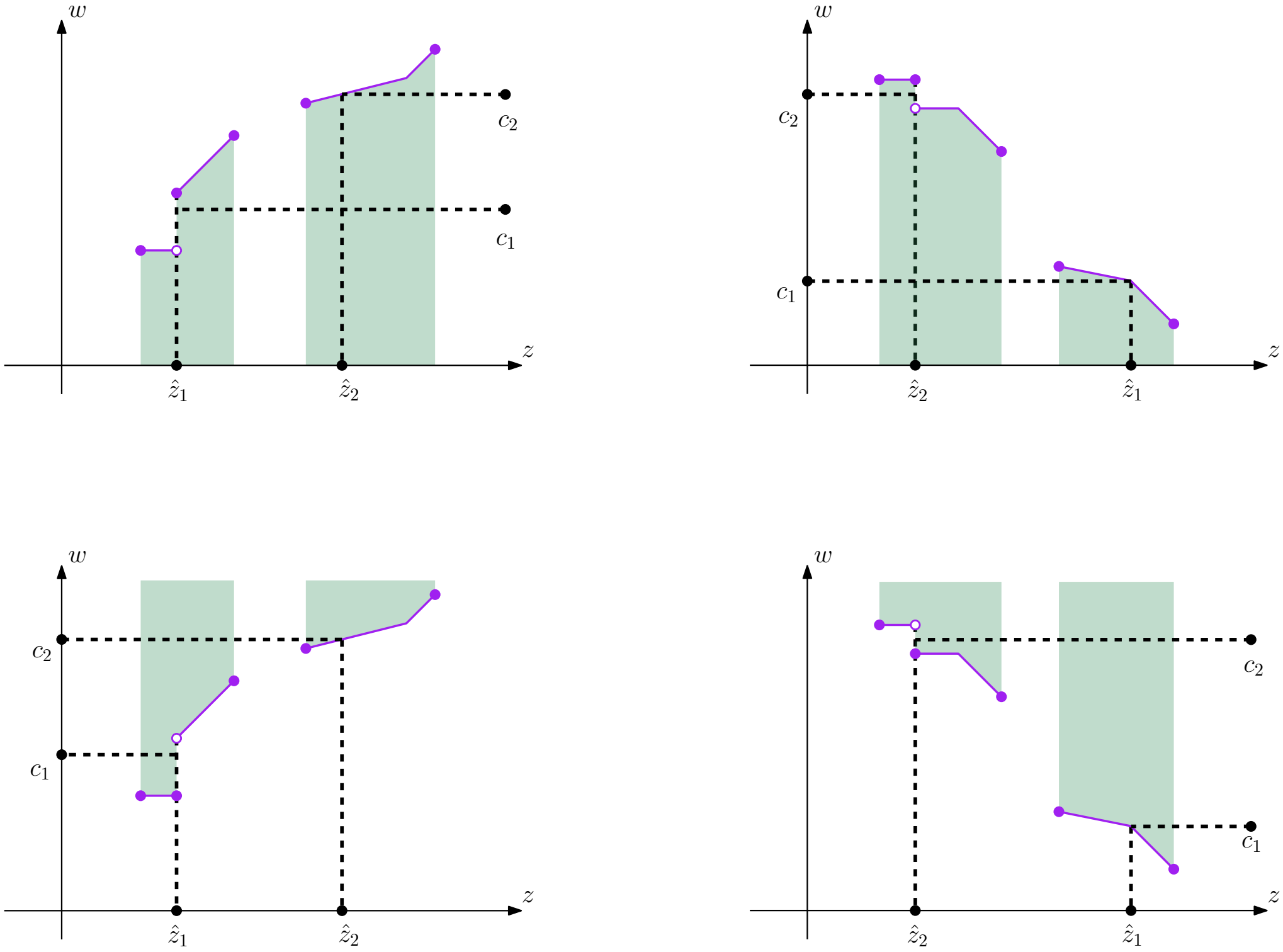

    \centering
    \includegraphics[width = 0.4\textwidth, page = 60]{packing_figures.pdf}
    \hspace{2cm}
    \includegraphics[width = 0.4\textwidth, page = 63]{packing_figures.pdf}
    \\[1.5cm]
    \includegraphics[width = 0.4\textwidth, page = 61]{packing_figures.pdf}
    \hspace{2cm}
    \includegraphics[width = 0.4\textwidth, page = 62]{packing_figures.pdf}
    \caption{Illustration of Observation~\ref{obs:can_be_done_in_log_time}.
    The graph of the constraint $f$ between variables $z$ and $w$ is drawn in purple and the region of tuples $(\hat{z},\hat{w})$ which satisfy $f$ is shaded green.
    Top: The constraint is of the form $w \leq f(z)$.
    When it is monotonically increasing (Top-Left), the smallest $\hat{z} \in \dom{f}$ whose value is at least a given constant $c$ can be computed efficiently.
    Similarly, when $f$ is monotonically decreasing (Top-Right), the largest $\hat{z} \in \dom{f}$ whose value is at least a given constant $c$ can be computed efficiently.
    The case where the constraint is of the form $w \geq f(z)$ is illustrated in Bottom-Left and Bottom-Right.}
    \label{fig:largest_z_less_than_c}
\end{figure}

In this short section, we discuss the basic data structures we use to store an instance of \DiscoMonTwoSAT and \AnnDiscoMonTwoSAT. 
As mentioned previously, the domains of variables and constraints are stored as a disjoint union of intervals in sorted order.
A constraint is stored as a collection of polylines; the endpoints of the polylines are marked ``open'' or ``closed''.
Since constraints are functions on their domains, these polylines are stored in sorted $x$--order.
We ensure that we can, in constant time, determine which two variables the constraint acts on, whether it is monotonically increasing or monotonically decreasing or constant, and whether it is of the form $w \leq f(z)$ or of the form $w \geq f(z)$. 
The following observations are immediate:
\begin{observation}\label{obs:intersecting_domains}
    Let $D \subseteq \reals$ and $D' \subseteq \reals$ be two sets which are disjoint union of closed intervals of $\reals$ whose interval endpoints are given in sorted order.
    \begin{enumerate}[(i)]
        \item Then, $\sizeof{D \cap D'} \leq \sizeof{D} + \sizeof{D'}$. Moreover, $D \cap D'$ can be computed in $\order{\sizeof{D \cap D'}}$ time.
        \item Consider an instance $(Z,\K,M,t)$ of \AnnDiscoMonTwoSAT and for a $f \in \K$, let $f \vert_{D}$ denote the restriction of $f$ on $D$. Then, $\sizeof{f \vert_D} \leq \sizeof{f} + \sizeof{D}$. Moreover, $f \vert_D$ can be represented as a collection of polylines and this representation can be computed in $\order{\sizeof{f \vert_D}}$ time.
    \end{enumerate}
\end{observation}
\begin{proof}
    A simple linear march suffices to compute $D \cap D'$ and $f\vert_D$; the complexity claims are obvious.
\end{proof}
\begin{observation}\label{obs:evaluate_constraint}
    Given a constraint $f$ of an instance $\I$ of \AnnDiscoMonTwoSAT and a $\hat{z} \in \dom{f}$, the value $f(\hat{z})$ can be determined in $\order{\log{(\sizeof{f})}}$ time.
\end{observation}
\begin{proof}
    Let $\Gamma$ be the collection of polylines defining $f$.
    We find, in $\order{\log{(\sizeof{f})}}$ time by a binary search on $\hat{z}$, the endpoints of the edge of $\Gamma$ that the point $(\hat{z},f(\hat{z}))$ lies in; $f(\hat{z})$ is a linear interpolation of these endpoints evaluated at $\hat{z}$ and can therefore now be determined in constant time.
\end{proof}
To round out this section, we describe three critical properties of monotonicity and permissive discontinuity of constraints that we exploit in \algcomputepi.
For the first property that we give as Observation~\ref{obs:can_be_done_in_log_time}, consider a constraint $f$ of the form $w \leq f(z)$ or $w \geq f(z)$.
We show below that given a constant $c$, there exists a $\hat{z} \in \dom{z}$ which is largest (or smallest, depending on some properties of $f$) such that $f(\hat{z})$ is at least (or at most) $c$ (see Figure~\ref{fig:largest_z_less_than_c}).
We will use this property in Section~\ref{sec:retirement} and generalize it in Section~\ref{sec:collision_final}.
\begin{observation}\label{obs:can_be_done_in_log_time}
    Consider an instance $(Z,\K,M,t)$ of \AnnDiscoMonTwoSAT and a constraint $f \in \K(z,w)$.
    Let $c$ be a constant in $\reals$ such that $\min{(\im{f})} \leq c \leq \max{(\im{f})}$.
    Then,
    \begin{enumerate}[(i)]
        \item If $f$ is of the form $w \leq f(z)$ and is monotonically increasing (resp. monotonically decreasing), there exists a value $\hat{z} \in \dom{f}$ with $f(\hat{z}) \geq c$ and, for all $\hat{z}' \in \dom{f}$ with $f(\hat{z}') \geq c$, we have $\hat{z}' \geq \hat{z}$ (resp. $\hat{z}' \leq \hat{z}$).
        \item If $f$ is of the form $w \geq f(z)$ and is monotonically increasing (resp. monotonically decreasing), there exists a value $\hat{z} \in \dom{f}$ with $f(\hat{z}) \leq c$ and, for all $\hat{z}' \in \dom{f}$ with $f(\hat{z}') \leq c$, we have $\hat{z}' \leq \hat{z}$ (resp. $\hat{z}' \geq \hat{z}$).
    \end{enumerate}
    Moreover, in all four cases, $\hat{z}$ can be computed in $\order{\log{(\sizeof{f})}}$ time.
\end{observation}
\begin{proof}
    Since $f$ is permissively discontinuous and monotone, $\hat{z}$ exists in all four cases \cite{Embrechts2013}.
    A simple binary search on the vertices of the graph of $f$ can be used to compute $\hat{z}$.
\end{proof}

In the subroutine \algcollision (see Section~\ref{sec:collision} for details), we will compute the composition of two constraints to add a variable outside the bubble to the bubble (recall Figure~\ref{fig:bubble_collision_copy}).
More specifically, given an instance $(Z,\K,M,t)$ of \AnnDiscoMonTwoSAT and a variable $z \in Z \setminus M$, \algcollision attempts to add $z$ to $M$ and make it the new leading variable by introducing projection functions $\proj{z}{w}$ for all $w \in M$.
Each function $\proj{z}{w}$ is obtained by composing $\proj{t}{w}$ with a constraint in $\K$.
In general, composing two piecewise linear functions yields a function whose complexity is \textit{multiplicative} in their individual complexities.
Because \algcollision is invoked $\order{k}$ times, a multiplicative bound would immediately lead to an $n^k$-type running time, whereas we require an FPT algorithm parameterized by $k$.
Fortunately, our constraints are monotone: Foschini, Hershberger, and Suri~\cite{foschini_complexity_2014} show that the complexity of composing two monotone functions is \textit{additive} in their individual complexities and that the composition can be computed efficiently.
\begin{observation}[Lemma 2.1 of \cite{foschini_complexity_2014}]\phantomsection\label{obs:comp_easy}
    Let $f$ and $g$ be two piecewise linear monotone functions such that $\im{f_2} \subseteq \dom{f_1}$.
    Then, their composition $f(g(\cdot))$, is a piecewise linear monotone function.
    Moreover, $f(g(\cdot))$ can be computed in time $\order{\sizeof{f} + \sizeof{g}}$ and $\sizeof{f(g(\cdot))} \leq \sizeof{f} + \sizeof{g}$. 
\end{observation}

Finally, we note that the set of all feasible solutions of an instance $\I = (Z,\K,M,t)$ of \AnnDiscoMonTwoSAT is a compact subset of $\reals^{|Z|}$.
First, we have that the domain of every variable and every constraint in the instance is a closed and bounded subset of $\reals$.
Moreover, since a constraint $f \in \K$ is permissively discontinuous, the set of all tuples $(z,w) \in \dom{f} \times \reals$ which satisfy $f$ is a closed subset of $\reals^2$~\cite{rudin1987real}.
The following observation is now obvious:
\begin{observation}\label{obs:feasible_solutions_compact}
    Let $\I = (Z,\K,M,t)$ be an instance of \AnnDiscoMonTwoSAT.
    Then, the set of all feasible solutions of $\I$ is a compact subset of $\reals^{|Z|}$.  
\end{observation}
We will use Observation~\ref{obs:feasible_solutions_compact} extensively to prove the correctness of \algcomputepi.
For example, since this algorithm relies on a critical placement argument, it is crucial that if $\I$ is a \yes instance of the problem, then there exists a feasible solution of $\I$ which maximizes the value assigned to a particular variable (see Section~\ref{sec:context_retire}).
\subsubsection{Preprocesing a Disconnected Monotone 2SAT instance}\label{sec:fpt_preprocessing}
We define an instance $(Z,\K)$ of \DiscoMonTwoSAT to be \EMPH{nice} if:
\begin{enumerate}[(i)]
        \item $|Z| \leq 2k + 1$, and
        \item For all pairs of variables $z$ and $w$ in $Z$, there is at most one constraint $f \in \K$ of the form $w \leq f(z)$ and at most one constraint $f$ of the form $w \geq f(z)$.
\end{enumerate}
Similarly, an instance $(Z,\K,M,t)$ of \AnnDiscoMonTwoSAT is \EMPH{nice} if $(Z,\K)$ is \textit{nice}.

Our goal in this section is to define a simple preprocessing algorithm, which we call \EMPH{\algpreprocess}, to modify a given instance of \DiscoMonTwoSAT and return an equivalent instance of the problem.
\algpreprocess has two subroutines: \EMPH{\algdoublevariables} and \EMPH{\algremoveisolated} --- the former ensures that there is at most one constraint $f \in \K$ of the form $w \leq f(z)$ or $w \geq f(z)$.
The latter ensures that the resulting instance contains no variables which are \EMPH{isolated} --- i.e., those which do not participate in any constraint in $\K$.
We begin by describing \algdoublevariables.

\algdoublevariables has two steps: Given an instance $(Z,\K)$ of \DiscoMonTwoSAT, we begin by constructing an equivalent instance $(Z,\K')$ of \DiscoMonTwoSAT by modifying the constraints in $\K$ so that there are at most \textit{two} constraints of the type $w \leq f(z)$ or at most \textit{two} constraints of the type $w \leq f(z)$.
We will modify $(Z,\K')$ in the second step to obtain an equivalent instance $(Z',\K')$ of the problem by ``doubling'' variables which have two constraints of the same type incident on it.

\begin{figure}[ht]
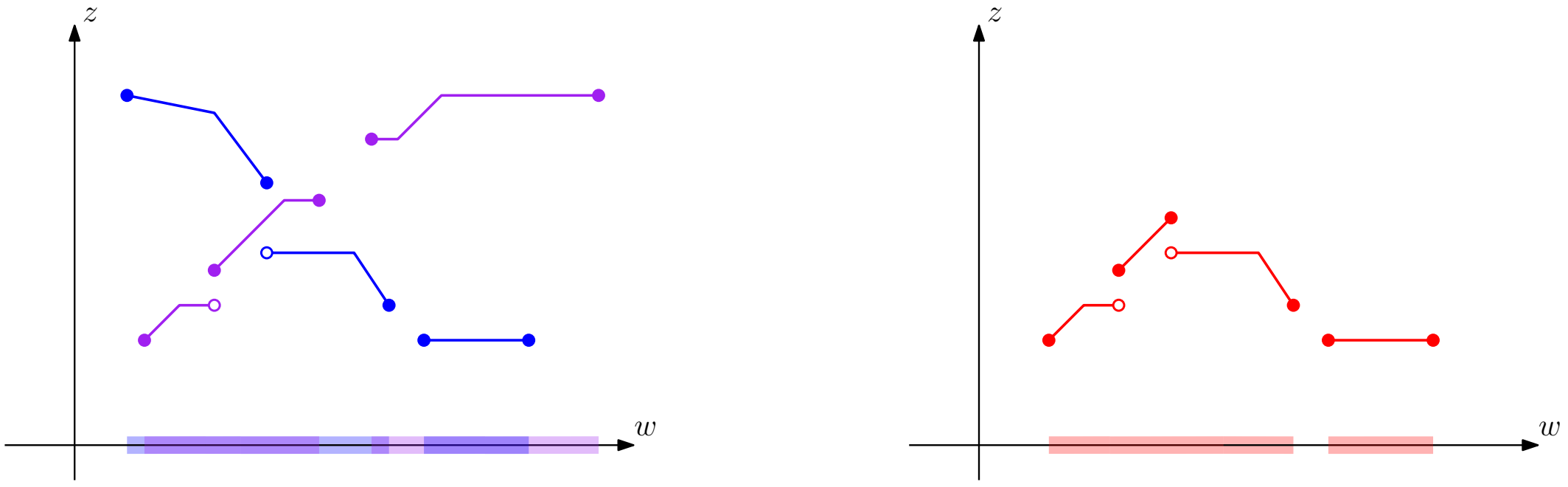

    \centering
    \includegraphics[width = 0.42\textwidth,page = 56]{packing_figures.pdf}
    \hspace{2cm}
    \includegraphics[width = 0.42\textwidth,page = 57]{packing_figures.pdf}
    \caption{The lower envelope of two monotonically increasing permissively discontinuous functions (Left) is a monotonically increasing permissively discontinuous function (Right).}
    \label{fig:lower_envelope_nice}
\end{figure}

\paragraph*{Step 1: Equivalent instance with at most two constraints of each type}
Consider a finite collection $\F$ of real-valued functions.
Let $D$ denote the intersection of the domains of the functions in $\F$.
The \EMPH{lower envelope} of $\F$ is the function $h \colon D \to \mathbb{R}$ defined by $h(x) = \min\{f(x) \mid f \in \F\}$ for all $x \in D$.
The \EMPH{upper envelope} of $\F$ is defined symmetrically as $h(x) = \max\{f(x) \mid f \in \F\}$ for all $x \in D$.
The following property of lower and upper envelopes is easy to observe (see also Figure~\ref{fig:lower_envelope_nice}):
\begin{observation}[Chapter 2 in \cite{rudin1987real}]\label{obs:envelopes_are_permissive}
    If $f$ and $g$ are upper semicontinuous functions, then their lower envelope is upper semicontinuous.
    Symmetrically, if $f$ and $g$ are lower semicontinuous functions, then their upper envelope is lower semicontinuous.
\end{observation}
Consider two constraints $f$ and $g$ in $\K$ between a pair $(z,w)$ of variables in $Z$ of the form $w \leq f(z)$ and $w \leq g(z)$.
While the lower envelope $h$ of $f$ and $g$ is upper semicontinuous, $h$ might not be monotone; see Figure~\ref{fig:lower_envelope_nice}.
To this end, we note that the lower and upper envelopes of two monotone functions are monotone: 
\begin{observation}\label{obs:increasing_gives_increasing}
    If $f$ and $g$ are two monotonically increasing (resp. decreasing) functions, then their lower and upper envelopes are monotonically increasing (resp. decreasing). 
\end{observation}
Inspired by the remarks above, the first step of \algdoublevariables is to iteratively modify $\K$ as follows.
For each variable pair $(z,w)$ of $Z$:
\begin{enumerate}[(i)]
    \item Consider the collection $\F$ of constraints between $w$ and $z$ of the form $w \leq f(z)$ in $\K$ where $f$ is monotonically increasing (resp. decreasing).
        Compute the \textit{lower} envelope $h$ of $\F$ and let\footnote{To avoid introducing a fresh symbol at each step, we use $\gets$, as in $\K \gets (\K \setminus \F) \cup \{h\}$, to overwrite $\K$ with $(\K \setminus \F) \cup \{h\}$.} $\K \gets (\K \setminus \F) \cup \{h\}$.
    \item For constraints of the form $w \geq f(z)$, we replace $\F$ with their upper envelope in $\K$ instead.
\end{enumerate}
Let $\K'$ denote the set of constraints obtained at the end of this iterative procedure.
Then, from Observations~\ref{obs:envelopes_are_permissive} and~\ref{obs:increasing_gives_increasing}, we have that $(Z,\K')$ is a valid instance of \DiscoMonTwoSAT.
Indeed, it is clear that $(Z,\K')$ and $(Z,\K)$ are equivalent instances of \DiscoMonTwoSAT; formally:
\begin{lemma}\label{lma:equivalent_first_step}
    $(Z,\K')$ and $(Z,\K)$ are equivalent instances of \DiscoMonTwoSAT.
    Moreover, if a realization $\realization[z]$ of $Z$ is a feasible solution of $(Z,\K')$, then it is a feasible solution of $(Z,\K)$.
\end{lemma}

It is easy to see that $(Z,\K')$ can be computed in linear time by noting:
\begin{remark}\label{rmk:small_complexity_envelope}
    If the functions in $\F$ are piecewise linear, the lower and upper envelopes have complexity at most $\sum_{f \in \F}\sizeof{f}$ and can be computed in $\order{\sum_{f \in \F}\sizeof{f}}$ time.
    Therefore, $(Z,\K')$ has complexity at most $n$ and can be computed in $\order{n}$ time.
\end{remark}
After this procedure, note that there are at most \textit{two} constraints of the type $w \leq f(z)$ or $w \geq f(z)$ --- one which is increasing, the other decreasing.
In the second step, we modify this instance further to ensure that there is at most \textit{one} constraint of each type.

\paragraph*{Step 2: Equivalent instance with at most one constraint of each type}
For each variable $z \in Z$, consider a new variable $\bar{z}$ with $\dom{\bar{z}} = \dom{z}$ and define two new constraints between $z$ and $\bar{z}$: $\bar{z} \leq -z$ and $\bar{z} \geq -z$.
In other words, $\bar{z}= -z$.
Consider a constraint $f \in \K$ between variables $z$ and $w$ of the form $w \leq f(z)$.
Clearly, this is equivalent to the constraint $\bar{w} \geq \bar{f}(z)$, where $\bar{f}$ is defined to be $- f$.

Consider the instance $(Z,\K')$ of \DiscoMonTwoSAT that the first step of \algdoublevariables produces.
Our strategy is now clear: For each variable in $Z$, we construct the variable $\bar{z}$ and, for all constraints of the form $w \leq f(z)$ where $f$ is monotonically decreasing, we replace $f$ in $\K'$ with the new constraint $\bar{w} \geq \bar{f}(z)$.
It is obvious that this results in a valid instance of \DiscoMonTwoSAT; denote this instance by $\I'$.
\algdoublevariables returns $\I'$.
The following remark is clear.
\begin{remark}\label{rmk:double_variants_equivalent}
    $(Z,\K')$ and $\I'$ are equivalent instances of \DiscoMonTwoSAT.
    Moreover, if $\realization[z]'$ is a feasible solution of $\I'$ and $\realization[z]$ is the realization of $Z$ which agrees with $\realization[z]'$ on $Z$, then $\realization[z]$ is a feasible solution of $(Z,\K')$.
    Similarly, note that we can obtain a feasible solution of $\I'$ from one of $(Z,\K')$: if $\realization[z]$ is a feasible solution of $(Z,\K')$, construct $\realization[z]'$ which agrees with $\realization[z]$ on $Z$ and assigns $-\hat{z}$ to $\bar{z}$ for all $z \in Z$.
\end{remark}
Given an instance $\I = (Z,\K)$ of \DiscoMonTwoSAT as input to \algdoublevariables, it follows from Lemma~\ref{lma:equivalent_first_step} and Remark~\ref{rmk:double_variants_equivalent} that the instance $\I'$ that it returns is equivalent to $\I$.
We also note below that the complexity of $\I'$ is ``small'' and that \algdoublevariables runs in linear time.
\begin{remark}\label{rmk:double_variables_good}
    Clearly, $\I'$ has twice the number of variables as in $Z$ and the number of the extra constraints is $2 \cdot |Z|$.
    It follows that $\sizeof{\I'} \leq 4n$.
    Moreover, note that the second step can be executed in $\order{n}$ time; it now follows from Remark~\ref{rmk:small_complexity_envelope} that \algdoublevariables runs in $\order{n}$ time.
\end{remark}
\paragraph*{Removing isolated variables}
For ease of notation, we refer to the output of \algdoublevariables as $\I = (Z,\K)$.
While \algdoublevariables ensures that there is at most one constraint $f \in \K$ of the form $w \leq f(z)$ and at most one constraint $f$ of the form $w \geq f(z)$ between $w$ and $z$, note that the number of variables in $Z$ might not be bounded by $2 \cdot |\K| + 1$; indeed, if $Z$ has many \EMPH{isolated variables} (variables which have no incident constraints), then it might not be bounded by any polynomial function of $|\K|$.
\begin{remark}\label{rmk:isolated_bad}
    If $\I$ has no isolated variables, note that this bound is immediate: Every variable is incident on at least one constraint and every constraint is between exactly two variables.
\end{remark}
Safely removing isolated variables is easy; we let \EMPH{\algremoveisolated} denote our subroutine for this purpose.
\algremoveisolated returns a tuple $(\realization[z]',\I')$; the first component is either \emptypoint or a realization vector of the isolated variables while the second component is either \emptypoint or an equivalent instance of \DiscoMonTwoSAT.
Note that when $\I$ has exactly one variable (and therefore no constraints), the constraint on the number of variables is satisfied; so in this case, \algremoveisolated simply returns $(\emptypoint,\I)$.
Assume, hereafter, that $\I$ has at least two variables.
Consider the set $Z' \subseteq Z$ of isolated variables.
Let $\realization[z]'$ denote the realization vector of $Z'$ which assigns to each $z \in Z'$ the value $\max{(\dom{z})}$.
If $Z \setminus Z' = \emptyset$, \algremoveisolated returns $(\realization[z]',\emptypoint)$.
Otherwise, let $\I'$ denote the instance $(Z \setminus Z', \K)$; \algremoveisolated returns $(\realization[z]', \I')$.

\begin{remark}\label{rmk:need_annotated_remove_isolated}
As defined, note that the input of \algremoveisolated is an instance of \DiscoMonTwoSAT --- Indeed, this is what we require for \algpreprocess.
It will be useful, in Section~\ref{sec:retirement}, for \algremoveisolated to take as input and return as output an instance of \AnnDiscoMonTwoSAT instead.
The only additional step required in this case is to define a new leading variable for the input instance if the leading variable of the input is removed --- This is straightforward, we arbitrarily pick a variable to be the new leading variable. 
We will use \algremoveisolated to refer to both versions of the algorithm; we will state the correctness, complexity, and running time lemmas of \algremoveisolated in terms of \AnnDiscoMonTwoSAT instances.
\end{remark}

The following lemmas are obvious:
\begin{restatable}[Correctness of \algremoveisolated]{lemma}{removeisolatedcorrect}\phantomsection\label{lma:isolated_correct}
    Let $(\realization[z]',\I')$ denote the tuple that \algremoveisolated returns given an instance $\I$ of \AnnDiscoMonTwoSAT.
    Then, 
    \begin{enumerate}[(i)]
        \item If $\I'$ is \emptypoint, then $\I$ is a \yes instance of \AnnDiscoMonTwoSAT and $\realization[z]'$ is a feasible solution of $\I$.
        \item Otherwise, $\I'$ an instance of \AnnDiscoMonTwoSAT and $\I'$ is a \yes instance if, and only if, $\I$ is a \yes instance.
    Moreover, for all feasible solutions $\realization[z]''$ of $\I'$, the realization $\realization[z]$ obtained by appending $\realization[z]'$ to $\realization[z]''$ is a feasible solution of $\I$.
    \end{enumerate}
\end{restatable}

\begin{restatable}[Complexity of \algremoveisolated]{lemma}{removeisolatedcomp}\phantomsection\label{lma:isolated_comp}
    Let $\I$ be an instance of \AnnDiscoMonTwoSAT.
    Given $\I$ as input, \algremoveisolated returns a tuple $(\realization[z]',\I')$.
    The second component $\I'$ is either \emptypoint or an instance $(Z',\K',M',t')$ of \AnnDiscoMonTwoSAT.
    Moreover, in the latter case,
    \begin{enumerate}[(i)]
        \item $|Z'| \leq |Z|$, $|\K'| \leq k$, and $|M'| \leq |M|$, and 
        \item $\sizeof{\I'} \leq n$.
    \end{enumerate}
\end{restatable}

\begin{restatable}[Running time of \algremoveisolated]{lemma}{removeisolatedtime}\phantomsection\label{lma:isolated_time}
    Given an instance $\I$ of \AnnDiscoMonTwoSAT with complexity $n$, \algremoveisolated runs in $\order{n}$ time.
\end{restatable}

\paragraph*{Obtaining nice instances}
\algpreprocess first runs \algdoublevariables and then \algremoveisolated (the version which takes as input, and returns as output, instances of \DiscoMonTwoSAT).
Its correctness, complexity, and running time are direct consequences of the results we have established above.
\begin{restatable}[Correctness of \algpreprocess]{lemma}{preprocessingfptcorrect}\phantomsection\label{lma:preprocessing_fpt_correct}
    Let $(\realization[z]',\I')$ denote the tuple that \algpreprocess returns given an instance $\I$ of \DiscoMonTwoSAT.
    If $\I'$ is \emptypoint, then $\I$ is a \yes instance of the problem and $\realization[z]'$ is a feasible solution of $\I$.
    Otherwise, $\I'$ is a nice instance of \DiscoMonTwoSAT which is equivalent to $\I$.
    Moreover, for a feasible solution $\realization[z]''$ of $\I'$, consider the realization $\realization[z]$ obtained by appending $\realization[z]'$ to $\realization[z]''$.
    Then, $\realization[z]$ restricted to the variables of $\I$ is a feasible solution of $\I$. 
\end{restatable}
\begin{proof}
    Follows from the discussion following Remark~\ref{rmk:double_variants_equivalent} and Lemma~\ref{lma:isolated_correct}.
\end{proof}

\begin{restatable}[Complexity of \algpreprocess]{lemma}{preprocessingfptcomp}\phantomsection\label{lma:preprocessing_fpt_comp}
    Let $(Z',\K')$ denote the instance of \DiscoMonTwoSAT that \algpreprocess returns given an instance $(Z,\K)$ of \DiscoMonTwoSAT.
    Then,
    \begin{enumerate}[(i)]
        \item $|Z'| \leq 2 \cdot |Z|$,
        \item $|\K'| \leq k + 2 \cdot |Z|$, and
        \item $\sizeof{Z',\K'} \leq 4 \cdot n$.
    \end{enumerate}
\end{restatable}
\begin{proof}
    Follows from Remark~\ref{rmk:double_variables_good} and Lemma~\ref{lma:isolated_comp}.
\end{proof}

\begin{restatable}[Running time of \algpreprocess]{lemma}{preprocessingfpttime}\phantomsection\label{lma:preprocessing_fpt_time}
    Given an instance $(Z,\K)$ of \DiscoMonTwoSAT, \algpreprocess returns an instance of \DiscoMonTwoSAT in $\order{n}$ time.
\end{restatable}
\begin{proof}
    Follows from Remark~\ref{rmk:double_variables_good} and Lemma~\ref{lma:isolated_time}.
\end{proof}

\subsection{Retirement}\phantomsection\label{sec:retirement}

\begin{figure}[ht]
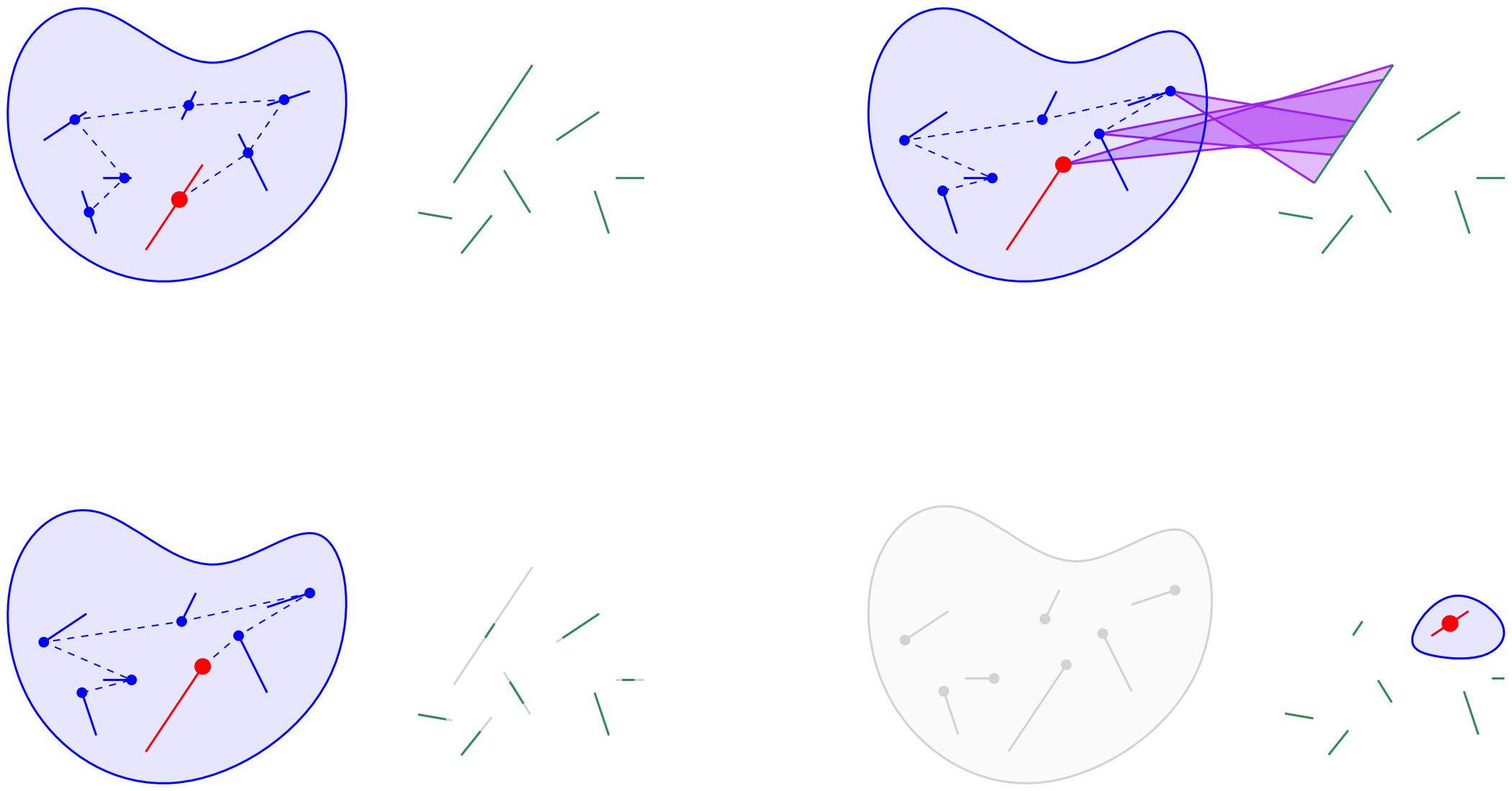

    \centering
    \includegraphics[width=0.42\linewidth,page=40]{packing_figures.pdf}
    \hspace{1.8cm}
    \includegraphics[width=0.42\linewidth,page=41]{packing_figures.pdf}
    \\\vspace*{2cm}
    \includegraphics[width=0.42\linewidth,page=42]{packing_figures.pdf}
    \hspace{1.8cm}
    \includegraphics[width=0.42\linewidth,page=43]{packing_figures.pdf}
    
    \caption{The four steps of \algretire. The bubble $M$ is marked blue and the leading variable in red.
    Variables outside $M$ are marked green. 
    Given the input instance (Top-Left), we assign the leading variable the maximum value in its domain, this informs the values of all variables in $M$; we return this realization of $M$ as our first component $\realization[m]$ (Top-Right).
    Assigning variables in $M$ to $\realization[m]$ truncates the domains of variables outside $M$ (marked purple).
    We iteratively update the domains of all variables outside $M$ (Bottom-Left) and return an updated instance whose variables are only those outside $M$ with an arbitrary variable now chosen as the new leading variable (Bottom-Right).}
    \label{fig:bubble_retire}
\end{figure}

\algretire takes as input an instance $\I = (Z,\K,M,t)$ of \AnnDiscoMonTwoSAT and attempts to return a tuple $(\realization[m],\I')$, where $\realization[m]$ is a realization of a superset of $M$ and $\I'$ is either \emptypoint or an instance of \AnnDiscoMonTwoSAT.
Our goal is to assign $\max{(\dom{t})}$ to $t$ (this in turn uniquely determines the values of all variables in $M$ (recall Remark~\ref{rmk:proj_equal})) so as to obtain an equivalent instance over the remaining variables outside $M$.
This instance could have variables with no incident constraints (so called \EMPH{isolated variables}); so it might not be a nice instance (recall Remark~\ref{rmk:isolated_bad}).
We use the subroutine \algremoveisolated to produce an equivalent nice instance of \AnnDiscoMonTwoSAT.
See Figure~\ref{fig:bubble_retire} for an illustration of \algretire.
We first describe our construction of $\realization[m]$.

To construct $\realization[m]$, we first assign $\hat{t} = \max{(\dom{t})}$ to $t$.
Next, for all $w \in M$, we let $\hat{w} = \proj[\hat{t}]{t}{w}$; $\realization[m]'$ denotes the realization of $M$ which assigns $\hat{w}$ to the variable $w \in M$.
Note that $\hat{w} \in \dom{w}$ for all $w \in M$ due to the \invprojectionimage.
If $Z \setminus M = \emptyset$, we let $\realization[m] = \realization[m]'$ and $\I' = \emptypoint$ and return the tuple $(\realization[m], \I')$.

Otherwise, we update the domain of each variable in $Z \setminus M$ through the constraints between them and variables in $M$.
This is done so as to reflect our setting of variables in $M$ to constants.
For each variable $z \in Z \setminus M$, we iteratively update its domain by walking through all constraints between $z$ and a variable in $M$.
Given such a constraint $f$, we truncate $\dom{z}$ from above or from below depending on whether $f$ is applied to $z$ or $w$ and on the direction of the inequality:
\begin{enumerate}[(i)]
    \item If the constraint is of the form $z \leq f(w)$, we truncate $\dom{z}$ from above at $f(\hat{w})$; that is, we update $\dom{z} \gets \dom{z} \cap (-\infty, f(\hat{w})]$.
    \item If the constraint is of the form $z \geq f(w)$, we truncate $\dom{z}$ from below at $f(\hat{w})$; that is, we update $\dom{z} \gets \dom{z} \cap [f(\hat{w}),\infty)$.
    \item If the constraint is of the form $f(z) \leq w$ and $f$ is increasing, we compute the \textit{largest}\footnote{Note that such a value $\hat{z}$ exists and is the domain of $z$ since $f$ is permissively discontinuous (Observation~\ref{obs:feasible_solutions_compact}).} value $\hat{z} \in \dom{z}$ such that $f(\hat{z}) \leq \hat{w}$ and truncate $\dom{z}$ from \textit{above} at $\hat{z}$.
    If $f$ is decreasing instead, we compute the \textit{smallest} value $\hat{z} \in \dom{z}$ such that $f(\hat{z}) \leq \hat{w}$ and use it to truncate $\dom{z}$ from \textit{below} instead.
    \item If the constraint is of the form $f(z) \geq w$ and $f$ is increasing, we compute the \textit{smallest} value $\hat{z} \in \dom{z}$ such that $f(\hat{z}) \geq \hat{w}$ and truncate $\dom{z}$ from \textit{below} at $\hat{z}$.
    If $f$ is decreasing instead, we compute the \textit{largest} value $\hat{z} \in \dom{z}$ such that $f(\hat{z}) \geq \hat{w}$ and use it to truncate $\dom{z}$ from \textit{above} instead.
\end{enumerate} 
\begin{remark}\label{rmk:domains_after_retire_compact}
    We refer to this repeated series of truncations as the \EMPH{truncation phase} of \algretire.
    It is clear that each step of the truncation phase preserves the compactness of the domains of variables in $Z \setminus M$.
    Moreover, note that it increase the number of interval endpoints defining the domain of a variable.
\end{remark}
If the domain of any variable in $Z \setminus M$ becomes empty, \algretire returns \nullpoint instead of the promised tuple.
We let $\widetilde{Z} = Z \setminus M$, $\widetilde{t}$ denote an arbitrary variable in $\widetilde{Z}$, and $\widetilde{M} = \{\widetilde{t}\}$.
The domains of the variables in $\widetilde{Z}$ are the (now updated) domains of the variables in $Z$.
Let $\widetilde{\K}$ denote the set of constraints in $\K$ restricted to $\widetilde{Z}$; the domains of these constraints are unchanged.
From Remark~\ref{rmk:domains_after_retire_compact}, it is clear that $\widetilde{\I} = (\widetilde{Z},\widetilde{\K},\widetilde{M},\widetilde{t})$ is an instance of \AnnDiscoMonTwoSAT.

Unfortunately, $\widetilde{\I}$ might not be a \textit{nice} instance of \AnnDiscoMonTwoSAT: Specifically, there could be variables in $\widetilde{Z}$ which are not incident on any constraint in $\widetilde{\K}$.
This is easy to remedy: We pass $\widetilde{\I}$ to \algremoveisolated (defined in Section~\ref{sec:fpt_preprocessing}) and obtain a tuple $(\realization[m]'', \I')$.
Recall (from Section~\ref{sec:fpt_preprocessing}) that $\realization[m]''$ is the realization of the set of isolated variables of $\widetilde{\I}$ and $\I'$ contains the rest of the variables (it is \emptypoint if all variables of $\I'$ are isolated).
We let $\realization[m]$ denote the realization vector obtained by appending $\realization[m]'$ to $\realization[m]''$.
\algretire returns the tuple $(\realization[m],\I')$.

We will show that \algretire is correct in Lemma~\ref{lma:retirement_correct}, that the complexity of $\I'$ is bounded by that of $\I$ in Lemma~\ref{lma:retirement_comp}, and that it runs in $\order{n \log{n}}$ time in Lemma~\ref{lma:retirement_time}. 
We then remark that \algretire maintains our three important invariants: the \invnice, the \invprojectionimage, and the \invintrabubble.

\subsubsection{Correctness, complexity, and running time}\label{sec:retire_correct}

We begin by characterizing the cases where \algretire fails --- i.e., the cases where it returns \nullpoint.
This will be useful in proving Lemma~\ref{lma:retirement_correct}.
\begin{observation}\label{obs:retire_null}
    Let $\I$ denote an instance of \AnnDiscoMonTwoSAT.
    \algretire returns \nullpoint if, and only if, there exists \EMPH{no} feasible solution of $\I$ which assigns $\max{(\dom{t})}$ to the leading variable $t$ of $\I$.
\end{observation}
\begin{proof}
    Note that \algretire either returns \nullpoint or a tuple $(\realization[m],\I')$.
    Assume that the input instance $\I = (Z,\K,M,t)$ and that it has a feasible solution $\realization[z]^*$ which assigns $\hat{t}^* = \max{(\dom{t})}$ to $t$.
    Recall that \algretire begins by computing $\realization[m]'$, the realization of $M$ which assigns $\proj[\hat{t}^*]{t}{w}$ to $w$ for all $w \in M$.
    \algretire returns \nullpoint if, and only if, at the end of the truncation phase, there was a variable $z \in Z \setminus M$ whose domain became empty.
    Let $\hat{z}^*$ denote the value assigned by $\realization[z]^*$ to $z$.
    
    For a variable $w \in M$ and a constraint $f \in \K(z,w)$, \algretire updates $\dom{z}$ by intersecting it with an interval $I$.
    It is easy to check that in all four cases considered by each of the truncation phase, $\hat{z}^* \in I$. 
    Since $\hat{z}^*$ is initially in $\dom{z}$ ($\realization[z]$ is a feasible solution of $\I$); it follows that $\hat{z}^* \in \dom{z}$ at the end of the truncation phase.
    So \algretire does not return \nullpoint as required.
\end{proof}

\paragraph*{Correctness}
\begin{restatable}[Correctness of \algretire]{lemma}{retirementcorrect}\phantomsection\label{lma:retirement_correct}
    Let $\I$ be a \yes instance of \AnnDiscoMonTwoSAT for which there exists a feasible solution which assigns $\max{(\dom{t})}$ to the leading variable $t$ of $\I$.
    Then, given $\I$, \algretire returns a tuple $(\realization[m],\I')$.
    Moreover,
    \begin{enumerate}[(i)]
        \item Either $\I'$ is \emptypoint and $\realization[m]$ is a feasible solution of $\I$, or
        \item $\I'$ is a \yes instance of \AnnDiscoMonTwoSAT and for all feasible solutions $\realization[z]'$ of $\I'$, the realization $\realization[z]$ obtained by appending $\realization[m]$ to $\realization[z]'$ is a feasible solution of $\I$.
    \end{enumerate}
\end{restatable}
\begin{proof}
    It follows from Observation~\ref{obs:retire_null} that \algretire returns a tuple $(\realization[m],\I')$ on input $\I$.
    Assume that $\I = (Z,\K,M,t)$ and consider a feasible solution $\realization[z]^*$ of $\I$ which assigns $\max{(\dom{t})}$ to $t$.
    We have two cases: wither $Z \setminus M = \emptyset$, or it is not.
    In the former case, the second component that \algretire returns is \emptypoint.
    Moreover, $\realization[m]$ agrees with $\realization[z]^*$ on $Z = M$, so it is a feasible solution of $\I$. 
    
    In the latter case, $Z \setminus M \neq \emptyset$, \algretire first constructs $\widetilde{\I} = (\widetilde{Z},\widetilde{\K},\widetilde{M},\widetilde{t})$ which it passes on to \algremoveisolated.
    We prove the following claim about $\widetilde{\I}$:
    \begin{myclaim}\label{claim:halfway_retire}
        $\widetilde{\I}$ is a \yes instance of \AnnDiscoMonTwoSAT.
        Moreover, if $\realization[z]$ is a feasible solution of $\widetilde{\I}$, then appending $\realization[z]$ to $\realization[m]'$ gives a feasible solution of $\I$.
    \end{myclaim}
    \begin{claimproof}
    Recall that $\widetilde{Z} = Z \setminus M$ and $\widetilde{\K}$ is the subset of constraints of $\K$ restricted to $\widetilde{Z}$.
    Moreover, the domains of the variables in $\widetilde{Z}$ are (updated) domains of the variables in $Z$, and the domains of the constraints are unchanged.
    Therefore, $\realization[z]^*$ restricted to $\widetilde{Z}$ is a feasible solution of $\widetilde{\I}$ --- i.e., $\widetilde{\I}$ is a \yes instance of \AnnDiscoMonTwoSAT.
    The second part of the claim is a direct consequence of our construction.
    \end{claimproof}
    The lemma now follows from Lemma~\ref{lma:isolated_correct}. 
\end{proof}

\paragraph*{Complexity}
\begin{restatable}[Complexity of \algretire]{lemma}{retirementcomp}\phantomsection\label{lma:retirement_comp}
    Let $\I$ be an instance of \AnnDiscoMonTwoSAT.
    Given $\I$ as input, \algretire either returns \nullpoint or a tuple $(\realization[m],\I')$.
    The second component $\I'$ is either \emptypoint or an instance $(Z',\K',M',t')$ of \AnnDiscoMonTwoSAT.
    Moreover, in the latter case,
    \begin{enumerate}[(i)]
        \item $|Z'| \leq |Z \setminus M| < |Z|$, $|\K'| \leq k$, and $|M'| = 1$, and 
        \item $\sizeof{\I'} \leq n$.
    \end{enumerate}
\end{restatable}
\begin{proof}
    Assume that $\I'$ is an instance of \AnnDiscoMonTwoSAT.
    Consider the instance $\widetilde{\I} = (\widetilde{Z},\widetilde{\K},\widetilde{M},\widetilde{t})$ that \algretire passes to \algremoveisolated.
    From (the proof of) Claim~\ref{claim:halfway_retire}, we know that $\widetilde{Z} \subseteq Z \setminus M$ and that $\widetilde{\K} \subseteq \K$.
    From Remark~\ref{rmk:domains_after_retire_compact}, we have that $\sizeof{\widetilde{\I}} \leq n$.
    The proof of our lemma is now a consequence of Lemma~\ref{lma:isolated_comp}. 
\end{proof}
\paragraph*{Running time}
\begin{restatable}[Running time of \algretire]{lemma}{retirementtime}\phantomsection\label{lma:retirement_time}
    Given an instance $\I$ of \AnnDiscoMonTwoSAT with complexity $n$, \algretire runs in $\order{n \log{n}}$ time.
\end{restatable}
\begin{proof}
    Let $\I = (Z,\K,M,t)$.
    Recall that \algretire first computes $\realization[m]'$, which sets $\hat{t}$ to $\max{(\dom{t})}$ and assigns $\hat{w} = \proj[\hat{t}]{t}{w}$ to all $w \in M$.
    This can clearly be done in $n \log{n}$ time.
    Consider two variables $z$ and $w$ and any constraint $f \in \K(z,w)$.
    Let $\hat{w} \in \dom{w}$.
    From Observation~\ref{obs:can_be_done_in_log_time}, we know that we can compute the largest value (if one exists) $\hat{z}$ such that $(\hat{z},\hat{w})$ satisfies $f$ in $\order{\log{n}}$ time.
    It therefore follows that the truncation phase of \algretire takes $\order{n \log{n}}$ time.
    Since the complexity of $\widetilde{\I}$, the instance \algretire passes to \algremoveisolated, has complexity at most $n$ (proof of Lemma~\ref{lma:retirement_comp}), \algremoveisolated also runs in $\order{n \log{n}}$ time (Lemma~\ref{lma:isolated_time}); the overall runtime now follows.
\end{proof}
\begin{remark}[\algretire maintains invariants]
From Lemma~\ref{lma:retirement_comp}, it follows that if \algretire returns an instance $\I'$ of \AnnDiscoMonTwoSAT (as the second component of its tuple), then the size of its bubble is 1.
It therefore vacuously satisfies the \invprojectionimage and the \invintrabubble.
Since the input $\I$ to \algretire is a nice instance of \AnnDiscoMonTwoSAT, it follows that there is at most one constraint between of the form $w \leq f(z)$ and at most one of the form $w \geq f(z)$ for every pair of variables $(z,w)$ in $\widetilde{\I}$.
Since $\I'$ is the output of \algremoveisolated given $\widetilde{\I}$ it follows from Remark~\ref{rmk:isolated_bad} that $\I'$ satisfies the \invnice.
\end{remark}

\subsubsection{Relating back to ComputeRealizations}\label{sec:context_retire}
Let us take a step back to recall how \algretire interacts with our main algorithm \algcomputepi: Given an instance $\I$ of \AnnDiscoMonTwoSAT, \algcomputepi calls \algretire with $\I$.
If \algretire's output is a tuple $(\realization[m],\I')$, it then recursively computes the collection $\Pi'$ of realizations of $\I'$, appends $\realization[m]$ to each $\realization[z]' \in \Pi'$, and adds the resulting realization vector $\realization[z]$ to $\Pi$.
It follows, from Lemma~\ref{lma:retirement_correct}, that if there exists a feasible solution of $\I$ which assigns $\hat{t} = \max{(\dom{t})}$ to $\I$'s leading variable $t$, then there exists a feasible solution of $\I$ in $\Pi$ (recall that $\Pi$ is the collection of realizations of $\I$ that \algcomputepi returns).
We want to show (in Lemma~\ref{lma:realization_correct}) that if $\I$ is a \yes instance of \AnnDiscoMonTwoSAT, there exists a realization $\realization \in \Pi$ which is a feasible solution of $\I$.
To do so, we must deal with \textit{submaximal} instances of \AnnDiscoMonTwoSAT: A \yes instance $\I$ of \AnnDiscoMonTwoSAT is \EMPH{submaximal} if, for all feasible solutions $\realization[z]$ of $\I$, the value assigned by $\realization[z]$ to the leading variable $t$ of $\I$ is strictly less than $\max{(\dom{t})}$.  
We define two other subroutines (\algcollision and \algcleaning) of \algcomputepi for this purpose. 

For each variable pair $(z,w) \in (Z \setminus M) \times M$, \algcomputepi iteratively performs \algcollision and \algcleaning.
Given $\I$, \algcleaning returns a collection \EMPH{$\instances'(z,w)$} of instances of \AnnDiscoMonTwoSAT; each $\I' \in \instances'(z,w)$ is then passed to \algcleaning which returns an instance \EMPH{$\tilde{\I}$} of \AnnDiscoMonTwoSAT\footnote{It could also return \emptypoint; we defer this edge case to Section~\ref{sec:collision}.}.
Let \EMPH{$\widetilde{\instances}(z,w)$} denote the collection of such $\widetilde{\I}$: i.e., $\widetilde{\instances}(z,w) = \{\widetilde{\I} \mid \widetilde{\I} = \algcleaning(\I') \text{ where } \I' \in \instances'(z,w) \}$.
\EMPH{$\widetilde{\instances}$} is defined as the union of $\widetilde{\instances}(z,w)$ over all relevant $(z,w)$; that is:
\[
    \widetilde{\instances} = \cup_{(z,w) \in (Z \setminus M) \times M} \widetilde{\instances}(z,w)
\]

\algcomputepi recursively computes the collection of realizations of each $\widetilde{\I} \in \widetilde{\instances}$ and adds it to $\Pi$.
To prove Lemma~\ref{lma:realization_correct}, we must show:

\begin{restatable}{lemma}{collisioncleaning}\phantomsection\label{lma:collision_cleaning}
    Let $\I = (Z,\K,M,t)$ be a submaximal instance of \AnnDiscoMonTwoSAT. 
    Then, there exists a variable pair $(z,w) \in (Z \setminus M) \times M$ and an $\widetilde{\I} \in \widetilde{\instances}(z,w)$ which is a \yes instance of \AnnDiscoMonTwoSAT.
    Moreover, if $\realization[z]$ is a feasible solution of $\widetilde{\I}$, then it is a feasible solution of $\I$.
\end{restatable}

Proving Lemma~\ref{lma:collision_cleaning} (and showing bounds on the complexity and running times of \algcollision and \algcleaning) is the primary goal of Sections~\ref{sec:collision} and~\ref{sec:cleaning}.
Towards this end, we define the notion of a \textit{pinning pair} of a feasible solution of $\I$ below.

Consider a \yes instance $\I = (Z,\K,M,t)$ of \AnnDiscoMonTwoSAT.
Since the set of all feasible solutions of $\I$ is a compact subset of $\reals^{|Z|}$ (recall Observation~\ref{obs:feasible_solutions_compact}), there exists a feasible solution \EMPH{$\realization^*$} of $\I$ which maximizes the value assigned to $t$.
Formally, if $\hat{t}^*$ is the value assigned by $\realization[z]^*$ to $t$, then, for all feasible solutions $\realization[z]$ of $\I$, the value $\hat{t}$ assigned by $\realization[z]$ to $t$ is at most $\hat{t}^*$; i.e., $\hat{t} \leq \hat{t}^*$.
If $\I$ is a submaximal instance, then $\hat{t}^* < \max{(\dom{t})}$.

Let $\hat{z}^*$ denote the value assigned by $\realization[z]^*$ to each $z \in Z$.
A variable pair $(z,w) \in (Z \setminus M) \times M$ is a \EMPH{pinning pair} of $\realization^*$ if there exists a constraint $f \in \K(z,w)$ such that for all realizations $\hat{t} \in \dom{t}$ of $t$ with $\hat{t} > \hat{t}^*$, $(\hat{z}^*,\proj[\hat{t}]{t}{w})$ does \EMPH{not} satisfy $f$.
We say that such a constraint is \EMPH{tight} at $\realization[z]^*$.
We now observe that there must exist a pinning pair of $\realization^*$.

\begin{observation}\label{obs:pinning_pair_between_bubble_and outside}
    Let $\I = (Z,\K,M,t)$ be a submaximal instance of \AnnDiscoMonTwoSAT and let $\realization^*$ denote a feasible solution of $\I$ which maximizes the value assigned to $t$.
    Then, there exists a pinning pair $(z,w) \in (Z \setminus M) \times M$ of $\realization[z]^*$.
\end{observation}
\begin{proof}
    Assume otherwise.
    Then, there exists a $\hat{t} \in \dom{t}$ of $t$ with $\hat{t} > \hat{t}^*$ such that for all $(z,w) \in (Z \setminus M) \times M$ and for all constraints $f \in \K(z,w)$, $(\hat{z}^*,\proj[\hat{t}]{t}{w})$ satisfies $f$.
    Let $\realization[z]$ be the realization of $\I$ which assigns $\proj[\hat{t}]{t}{w}$ to all $w \in M$ and the same value as $\realization[z]^*$ to all variables in $Z \setminus M$.
    Let $\hat{z}$ denote the value assigned by $\realization[z]$ to each $z \in Z$.
    By the \invprojectionimage, it is clear that $\realization$ respects the domains of all variables and constraints of $\I$.
    Moreover, by the \invintrabubble, no constraint between two variables in $M$ is violated by $\realization$.
    Since $\realization$ agrees with $\realization^*$ on the values assigned to variables outside $M$, it follows that it satisfies every constraint between two variables outside $M$.
    By construction, $\realization$ satisfies every constraint between a variable in $M$ and one outside $M$.
    This implies that $\realization[z]$ is a feasible solution of $\I$; this contradicts our assumption that $\realization[z]^*$ is the feasible solution which maximizes the value assigned to $t$.
\end{proof}
\begin{remark}\label{rmk:proj_not_constant}
    Observe that if $(z,w)$ is a pinning pair of $\realization^*$, then $\proj{t}{w}$ cannot be a constant function.
    Assume otherwise and consider a constraint $f \in \K(z,w)$, which is tight at $f$.
    For any $\hat{t} \in \dom{t}$ where $\hat{t} > \hat{t}^*$, we have $\proj[\hat{t}^*]{t}{w} = \proj[\hat{t}]{t}{w}$; so $(\hat{z}^*, \proj[\hat{t}]{t}{w})$ satisfies $f$, a contradiction.
\end{remark}

In Section~\ref{sec:collision}, we show that if $(z,w)$ is a pinning pair of $\realization[z]^*$, then the collection $\instances'(z,w)$ of instances of \AnnDiscoMonTwoSAT returned by \algcollision contains at least one \yes instance of the problem (Lemma~\ref{lma:collision_is_correct}).
We will then prove (in Section~\ref{sec:cleaning}) that \algcleaning returns a \yes instance of \AnnDiscoMonTwoSAT given a \yes instance of the problem (Lemma~\ref{lma:cleaning_correct}); this suffices to prove Lemma~\ref{lma:collision_cleaning}.

\subsection{Collision}\phantomsection\label{sec:collision}
Given an instance $\I = (Z,\K,M,t)$ of \AnnDiscoMonTwoSAT and a variable pair $(z,w) \in (Z \setminus M) \times M$, the goal of \algcollision is to add $z$ to the bubble thereby reducing the number of variables outside it by 1.
More formally, \algcollision produces a collection $\instances'(z,w)$ of instances of \AnnDiscoMonTwoSAT where, for all instances $(Z',\K',M',t') \in \instances'(z,w)$, $M' = M \cup \{z\}$.
Moreover, we will show that the leading variable $t'$ in each of these instances is either $t$ or $z$.
We seek to prove:
\begin{restatable}[Correctness of \algcollision]{lemma}{collisioncorrect}\phantomsection\label{lma:collision_is_correct}
    Let $\instances'(z,w)$ be the collection of instances of \AnnDiscoMonTwoSAT that \algcollision returns given a submaximal instance $\I$ of \AnnDiscoMonTwoSAT and a variable pair $(z,w) \in (Z \setminus M) \times M$.
    Let $\realization^*$ denote a feasible solution of $\I$ which maximizes the value assigned to the leading variable $t$.
    If $(z,w)$ is a pinning pair of $\realization[z]^*$, there exists an $\I' \in \instances'(z,w)$ which is a \yes instance of \AnnDiscoMonTwoSAT.
    Moreover, if $\realization[z]$ is a feasible solution of $\I'$, then it is a feasible solution of $\I$.
\end{restatable}

Let $\realization^*$ denote a feasible solution of a submaximal instance $\I$ which maximizes the value assigned to $t$.
Let this value be $\hat{t}^*$ and let the value assigned to $z$ by $\realization[z]^*$ be $\hat{z}^*$.
If $(z,w)$ is a pinning pair of $\realization[z]^*$, 
then there exists a constraint $f \in \K(z,w)$ which is \EMPH{tight} at $\realization[z]^*$ --- that is, for all $\hat{t} \in \dom{t}$ with $\hat{t} > \hat{t}^*$, $(\hat{z}^*,\proj[\hat{t}]{t}{w})$ does \textit{not} satisfy $f$.

\begin{figure}[ht]
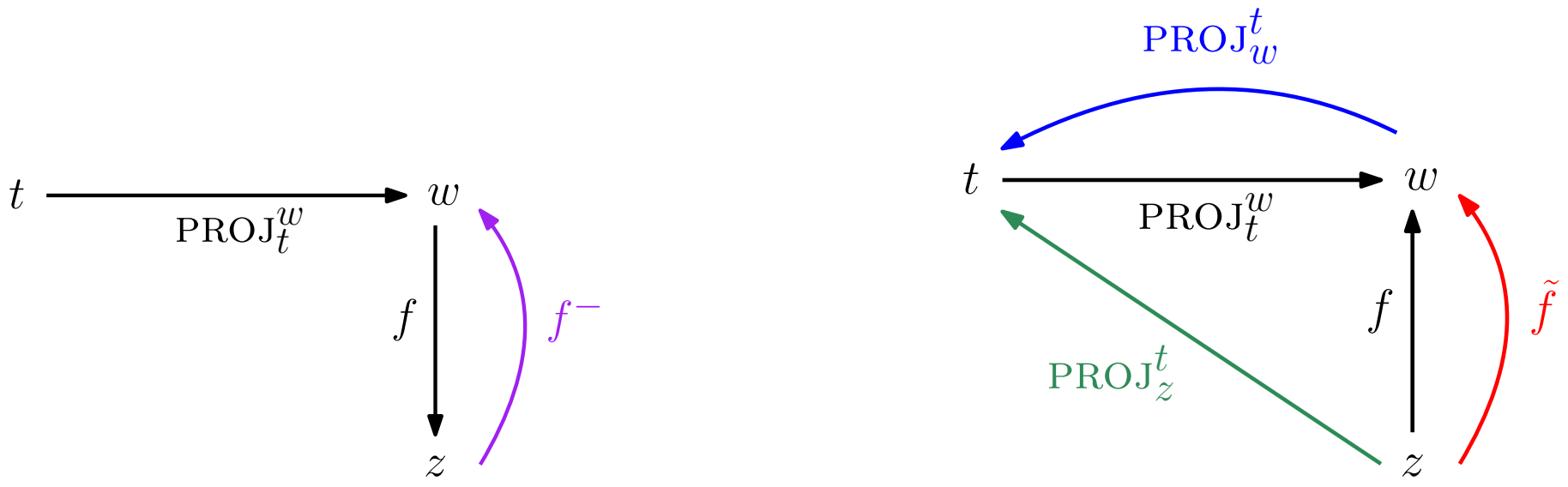

    \centering
    \includegraphics[width=0.33\textwidth,page=45]{packing_figures.pdf}
    \hspace{2.5cm}
    \includegraphics[width=0.33\textwidth,page=44]{packing_figures.pdf}
    \caption{We have two cases based on the tight constraint $f$ (marked black); in both of them we need to compute $\widetilde{f}$ (marked red). Left: If the constraint is of the form $z \leq f(w)$ or $z \geq f(w)$, $\proj{t}{z}$ (marked green) is computed as the composition of $\proj{t}{w}$ (marked black) and $\widetilde{f}$. In this case, $t$ remains the leading variable of the instance. Right: If the constraint is instead of the form $w \leq f(z)$ or $w \geq f(z)$, we additionally compute the inverse $\proj{w}{t}$ (marked blue) of $\proj{w}{t}$. The function $\proj{z}{t}$ (marked green) is the composition of $\proj{t}{w}$ and $\widetilde{f}$ and $z$ becomes the new leading variable.} 
    \label{fig:tight_constraint}
\end{figure}

We have two cases: Either this tight constraint $f$ acts on $w$ (i.e., it is of the form $z \leq f(w)$ or $z \geq f(w)$) or it acts on $z$ (i.e., it is of the form $w \leq f(z)$ or $w \geq f(z)$).
These cases are illustrated in Figure~\ref{fig:tight_constraint}.
In the first case, we want to retain $t$ as the leading variable.
To add $z$ to the bubble, we must construct a projection function \EMPH{$\proj{t}{z}$}, a function from $\dom{t}$ to $\dom{z}$.
A natural idea is to define $\proj[\hat{t}]{t}{z} = f(\proj[\hat{t}]{t}{w})$ for all $\hat{t} \in \dom{t}$ --- i.e., to compose $\proj{t}{w}$ and $f$.
Unfortunately, this does not work for two reasons.
First, we do not assume that $\dom{f} = \dom{w}$; so $f(\proj[\hat{t}]{t}{w})$ might not be well defined.
This challenge is somewhat easy to overcome: We can clip the domain of $t$ so that $\proj[\hat{t}]{t}{w}$ lies in $\dom{f}$ (we would, of course, need to argue that this produces an equivalent instance of the problem).
The second (and more serious) issue is that the \textit{image} of $f$ might not be a subset of $\dom{z}$, so $\proj[\hat{t}]{t}{w}$ might lie outside $\dom{z}$.
Recall that the \EMPH{image} of $f$, denoted by \EMPH{$\im{f}$}, is the set $\{f(\hat{w}) \mid \hat{w} \in \dom{f}\}$.
In Section~\ref{sec:pseudotops}, we show that we can address these challenges and (efficiently) compute a function $\widetilde{f} \colon \dom{w} \to \dom{z}$.
We will also prove (in Lemma~\ref{lma:pseudotops_correct}) that the instance that we obtain by replacing $f$ with $\widetilde{f}$ is equivalent to $\I$.
This allows us to safely define $\proj[\hat{t}]{t}{z} = \widetilde{f}(\proj[\hat{t}]{t}{w})$; thereby adding $z$ to the bubble. 

Now, assume that we are in the second case: i.e., the tight constraint is of the form $w \leq f(z)$ or of the form $w \geq f(z)$.
In this case, we will make $z$ the new leading variable.
To do so, we must define \EMPH{$\proj{z}{w'}$}, the projection function from $\dom{z}$ to $\dom{w'}$, for all $w' \in M' \setminus \{z\} = M$.
Recall that $\K$ has projection functions $\proj{t}{w'}$ between $t$ and all variables $w' \in M$.
Therefore, \textit{if} we can construct \EMPH{$\proj{z}{t}$}, we can obtain $\proj{z}{w'}$ for all $w' \in M$ by composing $\proj{z}{t}$ and $\proj{t}{w'}$.
We describe our strategy (and our reasons to employ it) to construct $\proj{z}{t}$ below (see also Figure~\ref{fig:tight_constraint}, \textit{Right}).

We compute the function $\widetilde{f}$ as in the first case; note that $\widetilde{f} \colon \dom{z} \to \dom{w}$ in this case.
Then, \textit{if} we can invert $\proj{t}{w}$ to obtain $\proj{\textcolor{BrickRed}{w}}{\textcolor{BrickRed}{t}}$, a function from $\dom{w}$ to $\dom{t}$, then we can write $\proj{z}{t}$ as $\proj[\widetilde{f}(\cdot)]{\textcolor{BrickRed}{w}}{\textcolor{BrickRed}{t}}$.
By the \invprojectionimage, we have that the $\proj{t}{w} \colon \dom{t} \to \dom{w}$ and that it is a monotone function.
It might not be invertible --- We will show in Section~\ref{sec:invertible_projections} that we can partition the domain of $t$ into a few pieces and that restricted to each piece, $\proj{t}{w}$ is invertible.
In Section~\ref{sec:collision_final}, we will prove the correctness lemma (Lemma~\ref{lma:collision_is_correct}).
We will also establish that the complexity of the instances \algcollision returns is ``small'' and that \algcollision runs ``quickly'' in that section.
Formally, we will show:

\begin{restatable}[Complexity of \algcollision]{lemma}{collisioncomp}\phantomsection\label{lma:collision_comp}
    Let $\instances'(z,w)$ be the collection of instances of \AnnDiscoMonTwoSAT that \algcollision returns given an instance $(Z,\K,M,t)$ of \AnnDiscoMonTwoSAT and a variable pair $(z,w) \in (Z \setminus M) \times M$.
    Then, 
    \begin{enumerate}[(i)]
        \item $|\instances'(z,w)| \leq 6$,
        \item For all $(Z',\K',M',t') \in \instances'(z,w)$, $|Z'| = |Z|$, $|\K'| \leq k+1$, and $|M'| = |M| + 1$, and 
        \item For all $\I' \in \instances'(z,w)$, $\sizeof{\I'} \leq 256k \cdot n$.
    \end{enumerate}
\end{restatable}
\begin{restatable}[Running time of \algcollision]{lemma}{collisiontime}\phantomsection\label{lma:collision_time}
    Given an instance $\I = (Z,\K,M,t)$ of \AnnDiscoMonTwoSAT with complexity $n$ and a variable pair $(z,w) \in (Z \setminus M) \times M$, \algcollision returns the collection $\instances'(z,w)$ of instances of \AnnDiscoMonTwoSAT in $\order{k \cdot n}$ time.
\end{restatable}
When composing $\proj{w}{t}$ with $\widetilde{f}$ to obtain $\proj{z}{t}$, we will no longer satisfy the \invprojectionimage: Specifically, we will lose the property that this projection function is interval-wise continuous\footnote{Recall that a function $f \colon D \mapsto \reals$, where $D$ is the disjoint union of intervals, is called \EMPH{interval-wise continuous} if, for each interval $[a,b]$ defining $D$, the restriction $f \vert_{[a,b]}$ of $f$ to $[a,b]$ is a continuous function.}.
Since the ideas of our subroutine to restore interval-wise continuity will be useful later on, we will begin our description of \algcollision by detailing this subroutine in Section~\ref{sec:two_color}.

\subsubsection{Restoring interval-wise continuity}
\begin{figure}[ht]
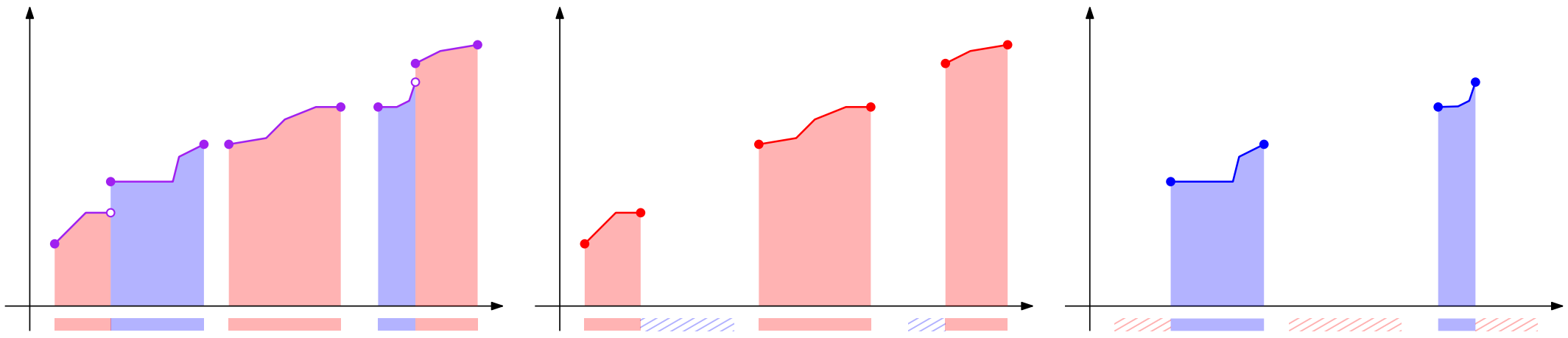

    \centering
    \includegraphics[width=0.32\linewidth,page=34]{packing_figures.pdf}
    \hfill
    \includegraphics[width=0.32\linewidth,page=35]{packing_figures.pdf}
    \hfill
    \includegraphics[width=0.32\linewidth,page=36]{packing_figures.pdf}
    \caption{Splitting the domain of $f$ based on points of discontinuity.}
    \label{fig:two_color_copy}
\end{figure}

\phantomsection\label{sec:two_color}
Consider an an instance $\I = (Z,\K,M,t)$ of \AnnDiscoMonTwoSAT and a constraint $f$ which is not interval-wise continuous.
Our goal in this section is to partition $\dom{f}$ into two subdomains \EMPH{$D_r$} (the \EMPH{red} domain) and \EMPH{$D_b$} (the \EMPH{blue} domain) so that $f$ restricted to both $D_r$ and $D_b$ is interval-wise continuous.
We will call the subroutine we develop \EMPH{\algmakecont}.
If $f$ is interval-wise continuous on its domain, we simply return $\I$; we will assume henceforth that it is not.
Our algorithm uses a simple coloring argument: We walk through the graph of $f$ marking points in $\dom{f}$ where $f$ has a discontinuity.
This divides $\dom{f}$ into subintervals; we traverse these subintervals from left to right and color them alternatively \textit{red} and \textit{blue}.
Endpoints of differently colored sections are included in \textit{both} sides.
$D_r$ and $D_b$ are the union of the blue and red subintervals respectively.
See Figure~\ref{fig:two_color_copy} for an illustration.

\algmakecont constructs two instances $\I_b$ and $\I_r$ (one each for $D_r$ and $D_b$) of instances of \AnnDiscoMonTwoSAT from the given instance $\I$ and returns $\{\I_b,\I_r\}$.
Both instances only change the domains of $t$ and $f$.
For each $c \in \{r,b\}$, the domain of $t$ in $\I_c$ is updated to $D_c$.
$f$ is updated to $f\vert_{D_c}$ and all points in its graph which were marked open are now marked closed to ensure that it is now interval-wise continuous.

\begin{remark}
    Note that each $D_c$ constructed above is a disjoint union of closed intervals of $\reals$: We included endpoints of differently colored sections on both sides while constructing $D_c$ for precisely this reason.
    It follows that each $\I_c$ is indeed an instance of \AnnDiscoMonTwoSAT.
\end{remark}
We now show that if the input instance $\I$ is a \yes instance of \AnnDiscoMonTwoSAT, then at least one of $\I_r$ or $\I_b$ is a \yes instance of the problem.
This is straightforward: Assume that $f \in \K(z,w)$ acts on the variable $z \in Z$ and consider a feasible solution $\realization[z]^*$ of $\I$. Let $\hat{z}^*$ and $\hat{w}^*$ denote the value $\realization[z]^*$ assigns to $z$.
Note that $\hat{z}^*$ belongs to at least one of $D_r$ or $D_b$; assume it belongs to exactly one of them, say $D_c$.
Then, $f\vert_{D_c}(\hat{z}^*) = f(\hat{z}^*)$.
Since $\hat{z}^* \in D_c$ and $(\hat{z}^*,\hat{w}^*)$ satisfies $f\vert_{D_c}$, it follows that $\realization[z]^*$ is a feasible solution of $\I_c$ thereby proving that it is a \yes instance.

If $\hat{z}^*$ belongs to both $D_r$ and $D_b$, then $f$ was discontinuous at $\hat{z}^*$.
By definition, either $f\vert_{D_b}$ or $f\vert_{D_r}$ evaluates to $f(\hat{z}^*)$; we let $D_c$ denote the domain where this is true.
It follows from our argument above that $\I_c$ is a \yes instance of \AnnDiscoMonTwoSAT.

In both cases, each $\I_c$ is more constrained than $\I$; so any feasible solution of $\I_c$ is obviously a feasible solution of $\I$.
In all, we have shown the following:

\begin{lemma}\phantomsection\label{lma:two_coloring_equivalence}
    Let $\I$ be a submaximal instance of \AnnDiscoMonTwoSAT and let $\realization[z]^*$ be a feasible solution of $\I$ which maximizes the value assigned to its leading variable.
    Let $\I_r$ and $\I_b$ denote the instances of \AnnDiscoMonTwoSAT constructed by \algmakecont.
    Then, there exists an $\I_c \in \{\I_r, \I_b\}$ such that:
    \begin{enumerate}[(i)]
        \item $\I_c$ is a submaximal instance of \AnnDiscoMonTwoSAT and $\realization[z]^*$ is a feasible solution of $\I_c$ which maximizes the value assigned to the leading variable in $\I_c$.
        \item If $\realization[z]$ is a feasible solution of $\I_c$, then $\realization[z]$ is a feasible solution of $\I$. 
    \end{enumerate}
\end{lemma}
\begin{remark}\label{rmk:two_coloring_fast_comp}
    Let $c \in \{r,b\}$.
    Clearly, $\sizeof{D_c} \leq \sizeof{\dom{f}} + \sizeof{f} \leq 2n$ and $D_c$ can be computed in $\order{n}$ time.
    It follows from Observation~\ref{obs:intersecting_domains} that $f \vert_{D_c}$ can be computed in $\order{n}$ time.
    Therefore, each $\I_c$ can be constructed in $\order{n}$ time and has complexity at most $2n$.
\end{remark}
\subsubsection{Making projections invertible}\phantomsection\label{sec:invertible_projections}
Consider an instance $\I = (Z,\K,M,t)$ of \AnnDiscoMonTwoSAT and a variable pair $(z,w) \in (Z \setminus M) \times M$.
In this section, we design a subroutine \EMPH{\algmakeinvertible} of \algcollision which, given $\I$ and $w$, returns a collection $\instances'$ of at most 3 instances of \AnnDiscoMonTwoSAT.
Each instance $\I' = (Z',\K',M',t') \in \instances'$ will have the following property: $Z' = Z$, $\K' = \K$, $M' = M$, and $t' = t$.
However, the domains of the variables $t$ and $w$, as well as the domain of the projection function $\proj{t}{w}$, are different in $\I$ and each $\I'$.
Our goal is ``clip'' the domain of $t$ and $w$ so that $\proj{t}{w}$ restricted to this subset is invertible.
Formally, we need to show:
\begin{restatable}{lemma}{makeinvertibleinvert}\phantomsection\label{lma:makeinvertible_invert}
    Let $\instances'$ be the collection of instances of \AnnDiscoMonTwoSAT that \algmakeinvertible returns given an instance $(Z,\K,M,t)$ of \AnnDiscoMonTwoSAT and a variable $w \in M$.
    Then, for all instances $\I' = (Z',\K',M',t') \in \instances'$, $t = t'$ and $w \in M'$.
    Moreover, the projection function $\proj{t}{w}$ in $\I'$ is invertible.
\end{restatable}

To ensure that \algcollision is correct (i.e., to prove Lemma~\ref{lma:collision_is_correct}), produces instances with bounded complexity (Lemma~\ref{lma:collision_comp}), and runs quickly (Lemma~\ref{lma:collision_time}); we need to prove the following for \algmakeinvertible: 
\begin{restatable}[Correctness of \algmakeinvertible]{lemma}{makeinvertiblecorrect}\phantomsection\label{lma:makeinvertible_correct}
    Let $\instances'$ be the collection of instances of \AnnDiscoMonTwoSAT that \algmakeinvertible returns given a submaximal instance $\I$ of \AnnDiscoMonTwoSAT and a variable pair $(z,w) \in (Z \setminus M) \times M$.
    Let $\realization^*$ denote a feasible solution of $\I$ which maximizes the value assigned to the leading variable $t$.
    If $(z,w)$ is a pinning pair of $\realization[z]^*$, there exists an instance $\I' \in \instances'$ such that:
    \begin{enumerate}[(i)]
        \item $\I'$ is a submaximal instance of \AnnDiscoMonTwoSAT and $\realization[z]^*$ is a feasible solution of $\I'$ which maximizes the value assigned to the leading variable in $\I'$.
        \item If $\realization[z]$ is a feasible solution of $\I'$, then $\realization[z]$ is a feasible solution of $\I$. 
    \end{enumerate}
\end{restatable}
\begin{restatable}[Complexity of \algmakeinvertible]{lemma}{makeinvertiblecomp}\phantomsection\label{lma:makeinvertible_comp}
    Let $\instances'$ be the collection of instances of \AnnDiscoMonTwoSAT that \algmakeinvertible returns given an instance $(Z,\K,M,t)$ of \AnnDiscoMonTwoSAT and a variable $w \in M$.
    Then, 
    \begin{enumerate}[(i)]
        \item $|\instances'| \leq 3$,
        \item For all $(Z',\K',M',t') \in \instances'$, $|Z'| = |Z|$, $|\K'| = k$, and $|M'| = |M|$, and 
        \item For all $\I' \in \instances'$, $\sizeof{\I'} \leq 4n$.
    \end{enumerate}
\end{restatable}
\begin{restatable}[Running time of \algmakeinvertible]{lemma}{makeinvertibletime}\phantomsection\label{lma:makeinvertible_time}
    Given an instance $\I = (Z,\K,M,t)$ of \AnnDiscoMonTwoSAT with complexity $n$ and a variable $w \in M$, \algmakeinvertible returns the collection $\instances'$ of instances of \AnnDiscoMonTwoSAT in $\order{n}$ time.
\end{restatable}

\algmakeinvertible has two steps: First, we subdivide the domain of $t$ three to ensure that $\proj{t}{w}$ is injective in each of them.
Second, we clip the function of $w$ appropriately to make the function bijective.
Of course, if $\proj{t}{w}$ is already interval-wise continuous on $\dom{t}$, we do not need to perform the first step and we skip forward to the second.
We begin by describing how we perform the first step of \algmakeinvertible.

\begin{figure}[ht]
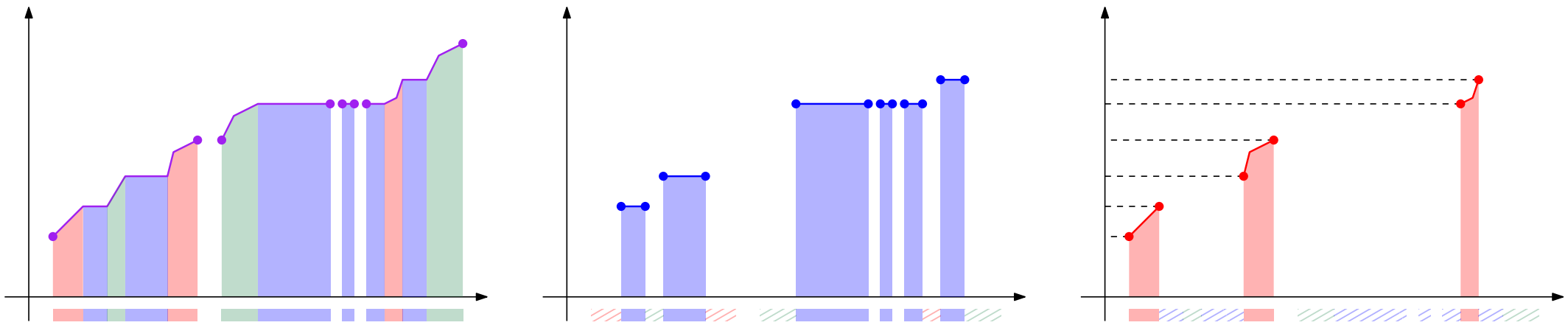

    \centering
    \includegraphics[width=0.31\linewidth,page=23]{packing_figures.pdf}
    \hfill
    \includegraphics[width=0.31\linewidth,page=24]{packing_figures.pdf}
    \hfill
    \includegraphics[width=0.31\linewidth,page=25]{packing_figures.pdf}
    \caption{Left: Splitting the domain of a monotone and interval-wise continuous function $f$ into 3 colors (red, green, and blue) so that $f$ is either interval-wise strictly increasing or piecewise constant in each color class.
    Middle: In the blue color class, $f$ is interval-wise constant.
    Right: In the red and green color class, $f$ is strictly monotone.}
    \label{fig:three_color_copy}
\end{figure}
\paragraph*{Step 1: Obtaining injectivity}
The subroutine we describe here will be similar to the one in Section~\ref{sec:two_color} in that we will describe a coloring strategy to partition $\dom{t}$ into subdomains in which $\proj{t}{w}$ has the required property. 
In this step, we will partition $\dom{t}$ into three sets \EMPH{$D_r$}, \EMPH{$D_g$}, and \EMPH{$D_b$} (the \EMPH{red}, \EMPH{green}, and \EMPH{blue} sets respectively).
Note that $D_r$ and $D_b$ are \textit{not} the same sets we considered in Section~\ref{sec:two_color}.
We walk through the edges of the graph of $\proj{t}{w}$ (recall that we store constraints as a collection of polylines) to determine the sections of $\dom{t}$ where this function is constant and color these sections blue.
Intervals of $\dom{t}$ of length 0 --- i.e., \textit{degenerate} intervals, are also colored blue.
The uncolored portion of the domain is a collection of subintervals; we alternate between the two other colors red and green to color them.
See Figure~\ref{fig:three_color_copy}, \textit{Left} for an illustration.
We will assume that the endpoints of each differently colored section are included in \textit{both} sections.
Let $D_r$, $D_g$, and $D_b$ denote the subsets of $\dom{t}$ colored red, green, and blue respectively.
For each $D_c$ (where $c \in \{r,g,b\}$) which is non-empty, we modify $\I$ to obtain an instance $\I_c$ of \AnnDiscoMonTwoSAT by restricting the domain of $t$ and $\proj{t}{w}$ to $D_c$.
Since $\proj{t}{w}$ is interval-wise continuous and each $D_c$ is a compact set, note that $\proj{t}{w}$ restricted to $D_c$ is also interval-wise continuous.
Let $\instances$ denote the set of instances created.
\begin{remark}\label{rmk:small_comp_three_color}
    Using the same arguments as in Remark~\ref{rmk:two_coloring_fast_comp}, we note that $\instances$ can be constructed in $\order{n}$ time and each constructed instance has complexity at most $2n$.
\end{remark}
The proof that at least one instances in $\instances$ is a \yes instance when $\I$ is a \yes instance is analogous to Lemma~\ref{lma:two_coloring_equivalence}; so we have:

\begin{lemma}\phantomsection\label{lma:three_coloring_equivalence}
    Let $\I$ be a submaximal instance of \AnnDiscoMonTwoSAT and let $\realization[z]^*$ be a feasible solution of $\I$ which maximizes the value assigned to its leading variable.
    Let $\instances$ denote the instances of \AnnDiscoMonTwoSAT constructed above.
    Then, there exists an $\I_c \in \instances$ such that:
    \begin{enumerate}[(i)]
        \item $\I_c$ is a submaximal instance of \AnnDiscoMonTwoSAT and $\realization[z]^*$ is a feasible solution of $\I_c$ which maximizes the value assigned to the leading variable in $\I_c$.
        \item If $\realization[z]$ is a feasible solution of $\I_c$, then $\realization[z]$ is a feasible solution of $\I$. 
    \end{enumerate}
\end{lemma}

We now show that restricted to each $D_c$, $\proj{t}{w}$ is ``well-behaved'' in some sense:
\begin{restatable}{lemma}{coloringdomains}\phantomsection\label{lma:coloring_domains}
    $\dom{t}$ can be partitioned into at most three sets such that for each set $D_c$ in the partition,
    \begin{enumerate}[(i)]
        \item $\proj{t}{w}$ restricted to $D_c$ is interval-wise constant, or
        \item $\proj{t}{w}$ restricted to $D_c$ is strictly monotone.
    \end{enumerate}
\end{restatable}
\begin{proof}
    Let $D_r$, $D_g$, and $D_b$ denote the partition of $\dom{t}$ that we obtained above.
    By construction, $\proj{t}{w}$ restricted to $D_b$ is interval-wise constant; we show that the other two functions are strictly monotone.
    Since we have colored degenerate intervals of $\dom{t}$ blue, note that both $D_r$ and $D_g$ are disjoint unions \textit{non-degenerate} intervals of $\reals$.
    If both $D_r$ and $D_g$ are empty sets, we are done.
    If exactly one of these two is empty, then note that the other is an interval of $\reals$ and $\proj{t}{w}$ is strictly monotone in this interval by construction.
    We now consider the case where both $D_r$ and $D_g$ are non-empty --- i.e., they are both non-empty collections of non-degenerate intervals of $\reals$.

    Let $c \in \{r,g\}$ and let $c'$ be the other color in the set.
    We will assume that $\proj{t}{w}$ is monotonically increasing, the proof is symmetric when it is monotonically decreasing.
    Consider $\hat{t}_1,\hat{t}_2 \in D_c$ where $\hat{t}_1 < \hat{t}_2$.
    We show that $\proj{t}{w} \vert_{D_c}$ is strictly increasing by proving that $\proj[\hat{t_1}]{t}{w} < \proj[\hat{t_2}]{t}{w}$.
    If $\hat{t}_1$ and $\hat{t}_2$ are in the same interval of $D_c$, then the claim is trivial.
    Otherwise, note that there exists a section of $\dom{t}$ colored $c'$ between $\hat{t}_1$ and $\hat{t}_2$.
    Therefore, there exists values $\hat{t}_3$ and $\hat{t}_4$ which lie in the same interval of $D_{c'}$ such that $\hat{t}_1 < \hat{t}_3 < \hat{t}_4 < \hat{t}_2$.
    Since $\hat{t}_3$ and $\hat{t}_4$ are in the same interval of $D_{c'}$, $\proj[\hat{t_3}]{t}{w} < \proj[\hat{t_4}]{t}{w}$; therefore:
    \[
        \proj[\hat{t_1}]{t}{w} \leq \proj[\hat{t_3}]{t}{w} < \proj[\hat{t_4}]{t}{w} \leq \proj[\hat{t_2}]{t}{w}
    \]
    Where the first and last inequality follows from the fact that $\proj{t}{w}$ is an increasing function.
    This proves that $\proj{t}{w}\vert_{D_c}$ is strictly monotone as required.
\end{proof}

In particular, Lemma~\ref{lma:coloring_domains} shows that $\proj{t}{w}$ restricted to $D_r$ and $D_g$ is strictly monotone --- i.e., it is \textit{injective}.
Updating the instance to make $\proj{t}{w}$ \textit{surjective} --- and therefore invertible --- is easy, we can safely trim the domain of $w$ to match its \textit{image}\footnote{For a function $f$ defined on a set $D$, recall that its image is denoted by $\im{f}$ and is $\{f(x) \mid x \in D\}$.}.
We describe these details later; we first deal with the case of $D_b$ where $\proj{t}{w}$ is not strictly monotone.
Of course, if $D_b = \emptyset$, we can safely skip ahead to step 3.

\begin{figure}[ht]
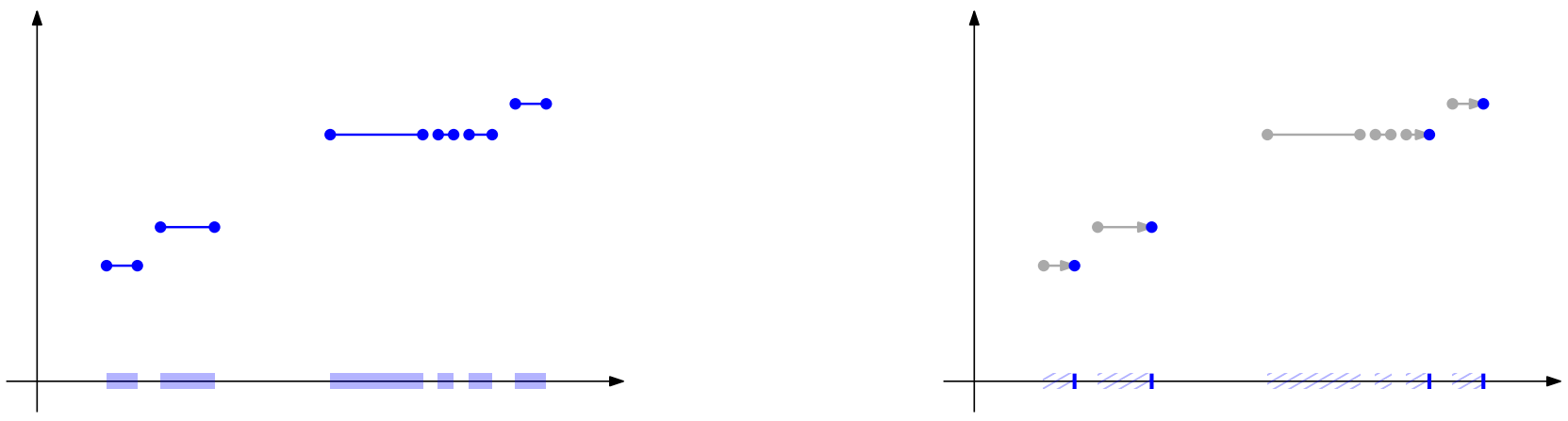

    \centering
    \includegraphics[width=0.31\linewidth,page=31]{packing_figures.pdf}
    \hspace{2cm}
    \includegraphics[width=0.31\linewidth,page=32]{packing_figures.pdf}
    \caption{When $\proj{t}{w}$ is interval-wise constant, we can assume that it is strictly increasing after maximizing $t$.}
    \label{fig:constant_to_bijective_copy}
\end{figure}

Since $\proj{t}{w}\vert_{D_b}$ is interval-wise constant, note that its image $W$ is a finite set and $|W| \leq n$.
For each $\hat{w} \in W$, let $\hat{t}_{\hat{w}}$ denote the largest value of $t$ whose projection onto $w$ is $\hat{w}$ (note that such a value exists by Lemma~\ref{obs:can_be_done_in_log_time}).
Let $D'_b = \{\hat{t}_{\hat{w}} \mid \hat{w} \in W \}$.
See Figure~\ref{fig:constant_to_bijective_copy} for an illustration of our construction.
\begin{remark}\label{rmk:still_compact}
$D_{b'}$ is finite, so it is a compact set.
It is also easy to see that it can be computed in $\order{n}$ by walking through the vertices defining the graph of $\proj{t}{w}\vert_{D_b}$. 
\end{remark}

We can therefore obtain an instance $\I'_b$ from $\I$ by restricting the domains of $t$ and $\proj{t}{w}$ to $D'_b$.
Note that $\proj{t}{w}$ restricted to $D'_b$ is strictly monotone: For each $\hat{w}$ in the image of $\proj{t}{w}$, there exists exactly one value (i.e., $\hat{t}_{\hat{w}}$) in $D'_b$.  
If we can show that $\I'_b$ and $\I_b$ are equivalent instances, we would have three equivalent instances to the input instance $\I$ where the projections from $t$ to $w$ are injective; we can make these invertible (and compute their inverse) by clipping the domain of $w$ appropriately.
We establish this equivalence below:
\begin{lemma}\phantomsection\label{lma:dealing_with_constant_color}
    Assume that $\I_b$ is a submaximal instance of \AnnDiscoMonTwoSAT and let $\realization^*$ denote a feasible solution of $\I_b$ which maximizes the value assigned to the leading variable $t$.
    If $(z,w)$ is a pinning pair of $\realization[z]^*$, then:
    \begin{enumerate}[(i)]
        \item $\I'_b$ is a submaximal instance of \AnnDiscoMonTwoSAT and $\realization[z]^*$ is a feasible solution of $\I'_b$ which maximizes the value assigned to the leading variable in $\I'_b$.
        \item If $\realization[z]$ is a feasible solution of $\I'_b$, then $\realization[z]$ is a feasible solution of $\I$. 
    \end{enumerate}
\end{lemma}
\begin{proof}
    Assume otherwise.
    Then, either $\I'_b$ is a \no instance or it has a feasible solution which assigns $\max{(D'_b)} = \max{(D_b)}$ to $t$.
    Consider first the latter case: Every feasible solution of $\I'_b$ is clearly a feasible solution of $\I_b$; this would imply that there is a feasible solution of $\I_b$ which assigns the $\max{(D_b)}$ to $t$, a contradiction to our assumption that $\I_b$ is a submaximal instance. 
    Now, consider that $\I'_b$ is a \no instance.
    
    Let $\hat{t}^*$, $\hat{w}^*$, and $\hat{z}^*$ denote the value assigned to $t$, $w$, and $z$ by $\realization[z]^*$.
    Note that the only difference between the instances $\I_b$ and $\I'_b$ is the domain of $t$: It is $D_b$ in the former case and $D'_b$ in the latter.
    Therefore, since $\realization[z]^*$ is not a feasible solution of $\I'_b$, $\hat{t}^* \in D_b \setminus D'_b$.
    Since $(z,w)$ is a pinning pair of $\realization[z]^*$, there exists tight constraints at $\realization[z]^*$; let $f \in \K(z,w)$ be one such constraint\footnote{Recall that $f$ is \EMPH{tight} at $\realization[z]$ if for all realizations $\hat{t} \in \dom{t}$ of $t$ with $\hat{t} > \hat{t}^*$, $(\hat{z}^*,\proj[\hat{t}]{t}{w})$ does \textit{not} satisfy $f$.}.
    
    Consider the unique value $\hat{t}_{\hat{w}^*}$ in $D'_{b}$ which satisfies $\proj[\hat{t}_{\hat{w}^*}]{t}{w} = \hat{w}^*$.
    Since $\realization[z]^*$ is a feasible solution, $(\hat{z}^*,\proj[\hat{t}_{\hat{w}^*}]{t}{w}) = (\hat{z}^*,\hat{w}^*)$ satisfies $f$.
    However, our construction assures that $\hat{t}_{\hat{w}^*} > \hat{t}^*$; this contradicts our assumption that our assumption that $f$ is a tight constraint and hence our assumption that $(z,w)$ is the pinning pair of $\realization[z]^*$.
\end{proof}

Enabled by Lemma~\ref{lma:dealing_with_constant_color}, we replace $\I_b$ with $\I'_b$ in $\instances$.
In each instance of $\instances$, $\proj{t}{w}$ is injective; we now update $\dom{w}$ to the image of $\proj{t}{w}$.

\paragraph*{Step 2: Obtaining invertibility}
Consider an instance $\I \in \instances$.
Since $\proj{t}{w}$ is interval-wise continuos in each $\I \in \instances$, its image is a disjoint union of closed intervals \cite{rudin1987real}; this implies that on updating $\dom{w} \gets \im{\proj{t}{w}}$, we maintain our desired property that the domain is a disjoint union of closed intervals.
Consider an interval $[\hat{t}_1,\hat{t}_2]\subseteq \dom{t}$ and let $\hat{w}_1 = \proj[\hat{t_1}]{t}{w}$ and $\hat{w}'_2 = \proj[\hat{t_2}]{t}{w}$
As $\proj{t}{w}$ is monotone, for all $\hat{t} \in [\hat{t}_1,\hat{t}_2]$, note that $\proj[\hat{t}]{t}{w}$ lies between between $\hat{w}_1$ and $\hat{w}_2$.
By the intermediate value theorem, it follows that we can compute $\im{\proj{t}{w}}$ by reporting the $w$--coordinates of the endpoints of each polyline defining $\proj{t}{w}$.

For each $\I \in \instances$, we update $\dom{w}$ to $\im{\proj{t}{w}}$.
\begin{remark}\label{rmk:restricting_equivalent}
    Note that this update yields an equivalent instance of \AnnDiscoMonTwoSAT: No feasible solution assigns a value outside $\im{\proj{t}{w}}$ to $w$ since it must satisfy $\proj{t}{w}$.
\end{remark}
We continue to use $\instances$ to denote these updated instances.
Note that these updates can be performed in $\order{n}$ time and the complexity of each instance in $\instances$ is at most $2n$ (see Remark~\ref{rmk:two_coloring_fast_comp}).

\paragraph*{Correctness, complexity, and running time}
To summarize, the first step of \algmakeinvertible produces at most 2 instances for a given instance $\I$ of \AnnDiscoMonTwoSAT.
For each of these instances, the second and third step of the algorithm produce at most 3 instances; therefore, \algmakeinvertible produces a total of at most 3 instances; let $\instances'$ denote the collection of the instances produced by the algorithm.
Note that all three steps only modify the domains of variables and constraints.
Our first desired result (Lemma~\ref{lma:makeinvertible_invert}) now follows; as the final results of this section, we prove the correctness, complexity, and running time of \algmakeinvertible in Lemmas~\ref{lma:makeinvertible_correct}, \ref{lma:makeinvertible_comp}, and \ref{lma:makeinvertible_time}.
\makeinvertibleinvert*

\makeinvertiblecorrect*
\begin{proof}
    Follows from Lemmas~\ref{lma:two_coloring_equivalence}, \ref{lma:three_coloring_equivalence}, \ref{lma:dealing_with_constant_color}, and Remark~\ref{rmk:restricting_equivalent}.
\end{proof}

\makeinvertiblecomp*
\begin{proof}
    The first two claims follow from the discussion following Remark~\ref{rmk:restricting_equivalent}.
    By the discussion prior to Lemma~\ref{lma:three_coloring_equivalence}, this complexity is at most doubled again in the first step.
    The second step also doubles the complexity; this proves the last claim of the lemma. 
\end{proof}

\makeinvertibletime*
\begin{proof}
    Since each step of the algorithm runs in time linear in the complexity of its input instance (Remarks~ \ref{rmk:small_comp_three_color} and \ref{rmk:still_compact} and the discussion following Remark~\ref{rmk:restricting_equivalent}) and the complexity of the input instances to each step is in $\order{n}$ (by Lemma~\ref{lma:makeinvertible_comp} (iii)), the lemma follows.
\end{proof}

\subsubsection{Computing pseudo-tops}\label{sec:pseudotops}
Consider an \AnnDiscoMonTwoSAT instance $\I = (Z,\K,M,t)$.
Let $f \in \K(z,w)$ be a constraint between variables $z$ and $w$ of $Z$ of the form\footnote{We will largely focus on constraints of this type in this section; all our arguments apply, via symmetry, to constraints of the form $w \geq f(z)$ --- i.e., when $f$ is the $\botfngen{z}{w}$.} $w \leq f(z)$ --- i.e., when $f = \topfngen{z}{w}$.
For a realization $\hat{z} \in \dom{z}$, note that $\topfngen[\hat{z}]{z}{w}$ might not belong to $\dom{w}$; so we cannot \textit{pin} $w$ to $z$ --- i.e., we cannot safely set $\hat{w} = \topfngen[\hat{z}]{z}{w}$.
Our goal in this section is to describe a subroutine \EMPH{\algcomputepseudotops} to replace $\topfngen{z}{w}$ in $\I$ with a new constraint (which we call the \EMPH{pseudo-top}) $\pseudotopfngen{z}{w} \colon \dom{z} \to \dom{w}$ and obtain an equivalent instance $\I'$.
\algcomputepseudotops also updates the domains of $z$ during this process; if it becomes empty during its execution, \algcomputepseudotops returns \nullpoint instead.
Informally, given $\hat{z} \in \dom{z}$, $\pseudotopfngen[\hat{z}]{z}{w}$ is the largest $\hat{w} \in \dom{w}$ such that $(\hat{z}, \hat{w})$ satisfies $\topfngen{z}{w}$\footnote{This section can be thought of as a generalization of our results in Observation~\ref{obs:can_be_done_in_log_time}; there, given a particular $\hat{z} \in \dom{z}$, we were interested in computing the value of $\pseudotopfngen[\hat{z}]{z}{w}$. Here, we want to compute this value for \textit{every} point in the domain of $z$.}.
See Figure~\ref{fig:bumping_constraints_feasible} for an illustration of $\pseudotopfngen{z}{w}$.
Formally, we show:
\begin{restatable}[Correctness of \algcomputepseudotops]{lemma}{pseudotopscorrect}\phantomsection\label{lma:pseudotops_correct}
    Given a \yes instance $\I$ of \AnnDiscoMonTwoSAT and a constraint $f$ between two variables $z$ and $w$, \algcomputepseudotops returns a \yes instance $\I'$ of \AnnDiscoMonTwoSAT.
    Moreover, $\realization[z]$ is a feasible solution of $\I'$ if, and only if, it is a feasible solution of $\I$.
\end{restatable}

We will also show that the instance that \algcomputepseudotops produces has ``small'' complexity and that the algorithm runs efficiently.
\begin{restatable}[Complexity of \algcomputepseudotops]{lemma}{pseudotopscomp}\phantomsection\label{lma:pseudotops_comp}
    Given an instance $\I$ of \AnnDiscoMonTwoSAT of complexity $n$ and a constraint $f$ between two variables $z$ and $w$, \algcomputepseudotops either returns \nullpoint or an an instance $\I'$ of \AnnDiscoMonTwoSAT with $\sizeof{\I'} \leq 8n$.
\end{restatable}
\begin{restatable}[Running time of \algcomputepseudotops]{lemma}{pseudotopstime}\phantomsection\label{lma:pseudotops_time}
    Given an instance $\I$ of \AnnDiscoMonTwoSAT of complexity $n$ and a constraint $f$ between two variables $z$ and $w$, \algcomputepseudotops runs in $\order{n}$ time.
\end{restatable}
 
\algcomputepseudotops has three major steps.
In the first two steps, we will iteratively restrict the domain of the $z$ (and $f$) to ensure that for every $\hat{z}$ that remains in the domain of $z$, there \textit{exists} a value $\hat{w}$ of $w$ such that $(\hat{z},\hat{w})$ satisfies $f$.
This allows us to compute $\widetilde{f}$ in the third step.
\paragraph*{Step 1: Matching the domains of $z$ and $f$}
Note that $\dom{z}$ and $\dom{f}$ might not be the same.
Since it will be useful to not refer to these two quantities separately, we update both domains as follows: 
\[
    \dom{z} \gets \dom{z} \cap \dom{f} \hspace{1cm} \dom{f} \gets \dom{z} \cap \dom{f}
\]

\begin{remark}\label{rmk:match_domains}
    Note that this intersection can be computed in linear time (Observation~\ref{obs:intersecting_domains}).
    If the intersection is empty, \algcomputepseudotops returns \nullpoint.
    Since feasible solutions must satisfy both these domains, if we return \nullpoint then the input instance $\I$ is a \no instance.
    Otherwise, we produce an instance $\I'$ of \AnnDiscoMonTwoSAT with these updated domains of $z$ and $f$; it is obvious that $\I'$ is equivalent to $\I$.
    Note that $\I$ has complexity at most $2n$ (Observation~\ref{obs:intersecting_domains}).
    To avoid introducing new notation, we hereon refer to the updated instance as $\I$ instead of $\I'$ and assume that $\dom{f} = \dom{z}$.
\end{remark}

\begin{figure}[ht]
    \centering
    \includegraphics[width = 0.45\textwidth,page =21]{packing_figures.pdf}
    \hfill
    \includegraphics[width = 0.45\textwidth,page =22]{packing_figures.pdf}
    \caption{Constructing the pseudotop $\pseudobotfngen{z}{w}$.
    $F(f,z,w) = (\dom{z} \times \dom{w}) \cap H(f)$ is marked green.
    The red region is the domain of $z$ and the blue region is the domain of $w$. 
    Their cross product is marked green.
    Regions not in $H(f)$ (whose boundary is marked purple) are shaded.
    Left: The subset of $\dom{z}$ for which $f$ or $\pseudotopfngen[\hat{z}]{z}{w}$ is not defined is also shaded.
    Right: The graph of $\pseudotopfngen{z}{w}$ is marked orange with filled and unfilled closed and open endpoints.
    The points $\hat{z}_i$ are marked red in the domain of $z$.}
    \label{fig:bumping_constraints_feasible}
\end{figure}
Recall that the \EMPH{hypograph} $H(f)$ of a $f$ is defined as the set of points on the plane \textit{below} its graph --- Formally, $H(f) := \{(\hat{z},\hat{w}) \mid \hat{z} \in \dom{z} \text{ and }\hat{w} \leq f(\hat{z})\}$.
Let \EMPH{$F(f,z,w) \subseteq \dom{z} \times \dom{w}$} denote the set of points that satisfy the constraint $f$ --- That is:
\begin{align*}
    F(f,z,w) &= \{(\hat{z},\hat{w}) \mid \hat{z} \in \dom{z} \text{, }\hat{w} \in \dom{w}\text{, and }(\hat{z},\hat{w}) \text{ satisfies constraint }f\}\\
    &= (\dom{z} \times \dom{w}) \cap H(f)
\end{align*}
See Figure~~\ref{fig:bumping_constraints_feasible}.
Since $f$ is upper semicontinuous in its domain, we have that $H(f)$ is a closed set \cite{rudin1987real}.
Moreover, the domains of $z$ and $w$ are compact, so:
\begin{corollary}\phantomsection\label{coro:space_is_compact}
    $F(f,z,w)$ is compact.
\end{corollary}

The \EMPH{slice} $F_{\hat{z}}(f,z,w)$ of $F(f,z,w)$ at $\hat{z} \in \dom{z}$ is defined to be the set $\{\hat{w} \mid (\hat{z}, \hat{w}) \in F(f,z,w)\}$. 
As a direct consequence of Corollary~\ref{coro:space_is_compact}, we have:
\begin{observation}\phantomsection\label{obs:slices_are_compact}
    For any $\hat{z} \in \dom{z}$, $F_{\hat{z}}(f,z,w)$ is a compact set.
\end{observation}

Inspired by Observation~\ref{obs:slices_are_compact}, we define now formally define \EMPH{$\pseudotopfngen{z}{w}$}:
\[
    \pseudotopfngen{z}{w} \colon{} \dom{z} \to \dom{w} \text{ where } \pseudotopfngen[\hat{z}]{z}{w} := \max\left(F_{\hat{z}}(f,z,w)\right) 
\]

Note that the above definition is not quite correct: When $F_{\hat{z}}(f,z,w) = \emptyset$, $\pseudotopfngen[\hat{z}]{z}{w}$ is not well defined!
See Figure~\ref{fig:bumping_constraints_feasible}, \textit{Left}.
To get past this, we must compute the subset of $\dom{z}$ for which $F_{\hat{z}}(f,z,w) \neq \emptyset$ and restrict $z$ to only take those values.

\paragraph*{Step 2: Computing values where the slices are non-empty}
Since $f$ is a constraint of the form $w \leq f(z)$, for an arbitrary $\hat{z} \in \dom{z}$, note that $F_{\hat{z}}(f,z,w) \neq \emptyset$ if, and only if, $\min{(\dom{w})} \in F_{\hat{z}}(f,z,w)$.
Now:
\begin{align*}
    f(\hat{z}) \geq \min{(\dom{w})} &\iff (\hat{z},\min{(\dom{w})}) \in F(f,z,w)\\
    &\iff \min{(\dom{w})} \in F_{\hat{z}}(f,z,w)\\
    &\iff F_{\hat{z}}(f,z,w) \neq \emptyset
\end{align*}
We therefore have:
\begin{observation}\phantomsection\label{obs:restrict_domain_for_bumping}
    $F_{\hat{z}}(f,z,w) = \emptyset$ if, and only if $f(\hat{z}) < \min{(\dom{w})}$.
\end{observation}
\begin{corollary}\phantomsection\label{coro:when_empty_bump}
    Let $\hat{z}_1$ and $\hat{z}_2$ denote the smallest and largest value in $\dom{z}$ respectively.
    $F(f,z,w) \neq \emptyset$ if, and only if, $\max{\{f(\hat{z}_1), f(\hat{z}_2)\}} \geq \min{(\dom{w})}$.
\end{corollary}
\begin{proof}
    This follows from Observation~\ref{obs:restrict_domain_for_bumping} and the fact that $f$ is either monotonically increasing or monotonically decreasing.
\end{proof}
By Corollary~\ref{coro:when_empty_bump}, we can determine, in $\order{\log{n}}$ time, if $F(f,z,w) = \emptyset$.
If so, there are no values of $z$ and $w$ which satisfy $f$, immediately implying that we have a \no instance of \AnnDiscoMonTwoSAT.
So, \algcomputepseudotops can safely return \nullpoint in this case.
Hereon, we assume $F(f,z,w) \neq \emptyset$.

Consider some point $\hat{w} \in \dom{w}$ and assume that $f$ is monotonically increasing.
Let \EMPH{$\Gamma$} denote the collection of polylines representing $f$'s graph.
By walking through $\Gamma$ from left to right, we compute the first point $p = (\hat{z}_0,\hat{w}_0)$ in $\Gamma$ which is at or above $\hat{w}$.
If $f$ is monotonically decreasing, then we compute $p$ by walking through $\Gamma$ from right to left instead.
Recall that $p$ might be marked ``open'' and thus not in the graph of $f$.
We now observe that $\hat{z}_0$ is the leftmost (resp. rightmost in the case where $f$ is monotonically decreasing) point whose functional value exceeds $\hat{w}$.
\begin{observation}\phantomsection\label{obs:first_z_above_w}
    Let $p = (\hat{z}_0,\hat{w}_0)$ denote the point on $\Gamma$ found by the procedure above.
    Then, $\hat{z}_0 \in \dom{z}$ and $f(\hat{z}_0) \geq \hat{w}$.
    Moreover, if $f$ is monotonically increasing, $f(\hat{z}) < \hat{w}$ for all $\hat{z} < \hat{z}_0$.
    If $f$ is monotonically decreasing, $f(\hat{z}) < \hat{w}$ for all $\hat{z} > \hat{z}_0$.
\end{observation}
\begin{proof}
    Since $p$ is on $\Gamma$, $\hat{z}_0 \in \dom{f} = \dom{z}$ (recall Remark~\ref{rmk:match_domains}).
    Moreover, since $f$ is upper semicontinuous, $f(\hat{z}_0) \geq \hat{w}_0$.
    Finally, if $f$ is monotonically increasing (resp. decreasing), all points in $\Gamma$ to the left (resp. right) of $\hat{z}_0$ lie strictly below $\hat{w}_0$ since $p$ was the first point on the walk whose $w$--coordinate was above $\hat{w}$.
\end{proof}
Let $\hat{z}_0 \in \dom{z}$ denote the point we obtain on applying the above observation to $\hat{w} = \min(\dom{w})$.
We truncate the domain of $z$ at $\hat{z}_0$ as follows:
\[
   \dom{z} \gets [\hat{z}_0, \infty) \cap \dom{z} \text{ if } f \text{ is monotonically increasing}
\]
\[
\dom{z} \gets (-\infty, \hat{z}_0] \cap \dom{z} \text{ if } f \text{ is monotonically decreasing} 
\]
Note that $\dom{z}$ is not empty (by the discussion following Corollary~\ref{coro:when_empty_bump}) post this update; it also remains a disjoint union of closed intervals of $\reals$.
\begin{remark}\label{remark:last_clip}
We obtain an instance $\I'$ of \AnnDiscoMonTwoSAT where the domain of $z$ is updated as explained above.
We also update $f$ so that its domain matches that of $z$ in $\I'$. 
As in Remark~\ref{rmk:match_domains}, note that the resulting instance $\I'$ is equivalent to $\I$, has complexity at most $2n$, and can be computed in $\order{n}$ time.
We again refer to the updated instance as $\I$.
\end{remark}
\paragraph*{Step 3: Replacing $f$ with $\widetilde{f}$}
We now have that $\pseudotopfngen{z}{w}$ is well-defined as a consequence of Observation~\ref{obs:restrict_domain_for_bumping}.

As we mentioned at the start of this section, all of our analysis carries over when the constraint $f$ is of the form $w \geq f(z)$. 
In that case, we would use the \EMPH{epigraph} $E(f) := \{(\hat{z},\hat{w}) \mid \hat{z} \in \dom{f} \text{ and }\hat{w} \geq f(\hat{z})\}$ instead of the hypograph to define $F(f,z,w)$.
Since $f$ is \textit{lower} semicontinuous, $E(f)$ is closed \cite{rudin1987real}; all our results through to Observation~\ref{obs:slices_are_compact} follow.
We then have a symmetric result to Observation~\ref{obs:restrict_domain_for_bumping}: $F_{\hat{z}}(f,z,w) = \emptyset$ if, and only if $f(\hat{z}) > \max{(\dom{w})}$.
We flip the procedure described prior to Observation~\ref{obs:first_z_above_w} to find the first point on $\Gamma$ which is below a given $\hat{w}$ and update the domain of $z$ by setting $\hat{w} = \max{(\dom{w})}$.
This enables us to formally define \EMPH{$\pseudobotfngen{z}{w}$}:
\[
    \pseudobotfngen{z}{w} \colon{} \dom{z} \to \dom{w} \text{ where } \pseudobotfngen[\hat{z}]{z}{w} := \min\left(F_{\hat{z}}(f,z,w)\right) 
\]

The following lemma is immediate.
\begin{lemma}\phantomsection\label{lma:pseudo_tops_monotone}
    $\pseudotopfngen{z}{w}$ and $\pseudobotfngen{z}{w}$ are monotone functions with permissive discontinuity.
    Moreover, both $\pseudotopfngen{z}{w}$ and $\pseudobotfngen{z}{w}$ map $\dom{z}$ to $\dom{w}$.
\end{lemma}
For a constraint $f \in \K(z,w)$, we let \EMPH{$\widetilde{f}$} denote $\pseudotopfngen{z}{w}$ if $f$ is of the form $w \leq f(z)$; if it is of the form $w \geq f(z)$, $\widetilde{f}$ denotes $\pseudobotfngen{z}{w}$ instead.
As a consequence of Lemma~\ref{lma:pseudo_tops_monotone}, we have replacing $f$ with $\widetilde{f}$ in the instance $\I$ gives us a valid instance $\I'$ of \AnnDiscoMonTwoSAT.
Formally, if $\I = (Z,\K,M,t)$, we have that $\I' = (Z,\K',M,t)$ where $\K' = \K \setminus \{f\} \cup \{f\}$.

To summarize, given an input instance $\I$ of \AnnDiscoMonTwoSAT and a constraint $f$ between variables $z$ and $w$, \algcomputepseudotops performs three steps: 
\begin{enumerate}[(i)]
    \item It sets the domains of $f$ and $z$ to the intersection of both (Remark~\ref{rmk:match_domains}),
    \item It restricts both these domains further so that for all $\hat{z}$ in the domain, the slice $F_{\hat{z}}(z,w)$ is non-empty (Remark~\ref{remark:last_clip}), and
    \item It replaces $f$ with $\widetilde{f}$ to obtain the output instance $\I'$.
\end{enumerate}

We have not shown yet how to \textit{construct} $\widetilde{f}$ efficiently, but we can already prove the correctness lemma (Lemma~\ref{lma:pseudotops_correct}) of \algcomputepseudotops:
\pseudotopscorrect*
\begin{proof}
    Follows from Remarks~\ref{rmk:match_domains} and~\ref{remark:last_clip} and our definition of $\widetilde{f}$.
\end{proof}
\paragraph*{Computing pseudo-tops efficiently}
We will revert back to only considering constraints of the form $w \leq f(z)$ for ease of exposition.
We know that $\dom{w}$ is the disjoint union of finitely-many closed intervals; say $\dom{w} = \cup^{n_w}_{i=1}[a_i, b_i]$ where $n_w = \sizeof{\dom{w}}/2 \leq n$. 
We use Observation~\ref{obs:first_z_above_w} to construct $\pseudotopfngen{z}{w}$ as follows.

We first compute the set $\{\hat{z}_i \mid 1 \leq i \leq n_w\} \subseteq \dom{z}$ where each $\hat{z}_i$ is the first point in $\dom{z}$ with $f(\hat{z}_i) \geq a_i$ using the subroutine discussed in Observation~\ref{obs:first_z_above_w}.
If $f$ is an increasing function, note that $\hat{z}_i \leq \hat{z}_{i'}$ when $1 \leq i \leq i' \leq n_w$.
On the other hand, $\hat{z}_i \geq \hat{z}_{i'}$ when $f$ is an decreasing function.
Either way, this shows that a single march through $\Gamma$ suffices to find $E = \{\hat{z}_i \mid 1 \leq i \leq n_w\}$ --- Once we have computed $\hat{z}_i$, we can begin our walk at $\hat{z}_i$ to compute $\hat{z}_{i'}$ using $\hat{w} = a_{i'}$.
We refer to \EMPH{$E$} as the set of \EMPH{event points} of $\dom{z}$.
See Figure~\ref{fig:bumping_constraints_feasible}, \textit{Right} for an illustration.
It follows that $\{\hat{z}_i \mid 1 \leq i \leq n_w\}$ can be found in $\order{n}$ time.
We show below that between these event points of $\dom{z}$, $\pseudotopfngen{z}{w}$ can be computed easily.
\begin{observation}\phantomsection\label{obs:between_z_c_is_easy}
    Assume that $f$ is monotonically increasing.
    Then, for a $\hat{z} \in \dom{z}$ with $\hat{z}_i \leq \hat{z} < \hat{z}_{i+1}$ where $1 \leq i \leq n_w - 1$, $\pseudotopfngen[\hat{z}]{z}{w} = \min{\{f(\hat{z}), b_i\}}$.
    If $f$ is monotonically decreasing, the above result holds for all $\hat{z} \in \dom{z}$ with $\hat{z}_{i+1} \leq \hat{z} < \hat{z}_{i}$.
\end{observation} 
\begin{proof}
    Assume that $f$ is monotonically increasing, the other case is symmetric.
    Consider a $\hat{z} \in \dom{z}$ with $\hat{z}_i \leq \hat{z} < \hat{z}_{i+1}$.
    By Observation~\ref{obs:first_z_above_w}, $f(\hat{z}) < a_{i+1}$ for all $\hat{z} < \hat{z}_{i+1}$.
    Since $a_i \leq f(\hat{z}_i)$ and $\hat{z}_i \leq \hat{z}$, we have:
    \[
        a_i \leq f(\hat{z}_i) \leq f(\hat{z}) < a_{i+1}
    \]
    So, $\pseudotopfngen[\hat{z}]{z}{w} \leq b_i$.
    By our definition of pseudo-tops, $\pseudotopfngen[\hat{z}]{z}{w} \leq f(\hat{z})$; so, $\pseudotopfngen[\hat{z}]{z}{w} = \min{\{f(\hat{z}), b_i\}}$ as required.
\end{proof}
Observation~\ref{obs:between_z_c_is_easy} informs a simple algorithm to construct $\pseudotopfngen{z}{w}$: Given $f$ (as its graph $\Gamma$), the endpoints $\{(a_i,b_i) \mid 1\leq i \leq n_w\}$ of the intervals defining $\dom{w}$, and the set of event points $E$; we compute the lower envelope of $w = b_i$ and $\Gamma$ within $\hat{z}_i$ and $\hat{z}_{i+1}$.
It is straightforward to see that this algorithm runs in time linear in the complexity of $\dom{z}$, $\dom{w}$, and $f$. 
We now show that $\sizeof{\pseudotopfngen{z}{w}}$ is ``small''.

\begin{observation}\phantomsection\label{obs:few_pseudotop_vertices}
    $\sizeof{\pseudotopfngen{z}{w}} \leq 2n$.
\end{observation}
\begin{proof}
    Let $\Gamma_T$ denote the collection of polylines representing $\pseudotopfngen{z}{w}$ and consider a vertex $v$ of $\Gamma_T$. 
    It is easy to see that one of three cases occur:
    \begin{enumerate}[(i)]
        \item $v$ is a vertex of the graph defining $f$.
        \item The $z$--coordinate of $v$ is an event point $\hat{z}_i \in E$.
        \item The $z$--coordinate of $v$ is one of the endpoints of the intervals defining $\dom{z}$.
        \item The $w$--coordinate of $v$ is $b_i$, for some $1 \leq i \leq n_w$.
    \end{enumerate}
    Clearly, each vertex of the graph defining appears at most once in $\Gamma_T$ and each event point in $E$ introduces at most two vertices of $\Gamma_T$; so the number of vertices of $\Gamma_T$ of the first two types type is bounded by $\sizeof{f} + 2 \cdot n_w $.
    Since $\pseudotopfngen{z}{w}$ is a permissively discontinuous function of $z$, a vertical line intersects $\Gamma_T$ at most twice. 
    Moreover, if it intersects it twice, then it must be the case that both points of intersection are vertices of the graph of $f$.
    Therefore, the number of vertices of the third type (which are also not the first) is bounded by $\sizeof{\dom{z}}$.
    Finally, consider a vertex $v$ of $\Gamma_T$ which does not fall into the first three types.
    Then, it must be the intersection of an edge of the graph of $f$ and a horizontal line through a $b_i$; since there can at most one of these the number of vertices of this type (and not any of the other three) is bounded by $n_w$.
    The total bound is therefore $\sizeof{f} + \sizeof{\dom{z}} + 3 \cdot n_w  \leq n + n_w \leq 2n$.
\end{proof}
\paragraph*{Complexity and running time}
As the final results of this section, we prove Lemmas~\ref{lma:pseudotops_comp} and~\ref{lma:pseudotops_time}.
\pseudotopscomp*
\begin{proof}
    Assume that \algcomputepseudotops returns an instance $\I'$ of \AnnDiscoMonTwoSAT.
    In each of its three steps we have shown that the complexity of instance constructed at most doubles (Remarks~\ref{rmk:match_domains} and~\ref{remark:last_clip} and Observation~\ref{obs:few_pseudotop_vertices}); our claim now follows.
\end{proof}

\pseudotopstime*
\begin{proof}
    Each step of our algorithm runs in time linear of the complexity of its input instance (see Remarks~\ref{rmk:match_domains} and~\ref{remark:last_clip} and the discussion after Observation~\ref{obs:between_z_c_is_easy}).
    Since the complexity of the instances considered in each step is $\order{n}$ (by Lemma~\ref{lma:pseudotops_correct}), our lemma follows.
\end{proof}

\subsubsection{Putting pieces together}\phantomsection\label{sec:collision_final}
Recall that as input to \algcollision, we are given an instance $\I$ of \AnnDiscoMonTwoSAT and a variable pair $(z,w) \in (Z \setminus M) \times M$.
Our goal is to produce a collection $\instances'(z,w)$ of instances of \AnnDiscoMonTwoSAT (using the two subroutines \algcomputepseudotops and \algmakeinvertible that we defined in Sections~\ref{sec:invertible_projections} and \ref{sec:pseudotops}) so that there exists a \yes instance $\I' \in \instances'$ if $\I$ is a submaximal instance with $(z,w)$ as its pinning pair.
Formally, on the correctness side, we want to show:

\collisioncorrect*

\begin{figure}[ht]
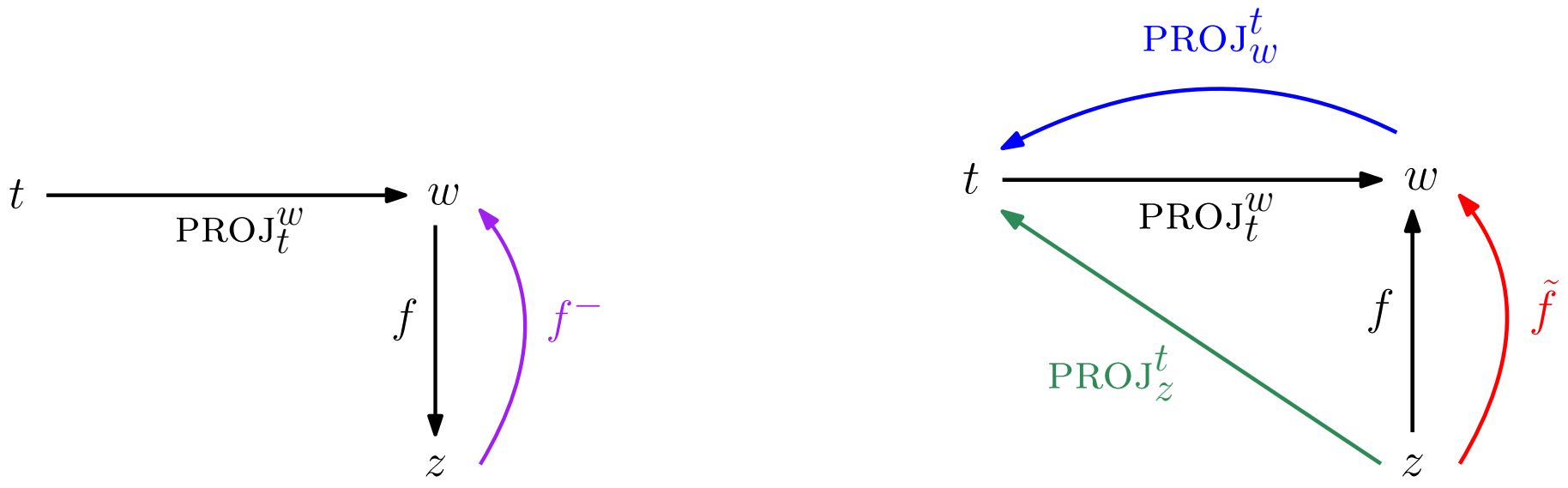

    \centering
    \includegraphics[width=0.33\textwidth,page=45]{packing_figures.pdf}
    \hspace{2.5cm}
    \includegraphics[width=0.33\textwidth,page=44]{packing_figures.pdf}
    \caption{We have two cases based on the tight constraint $f$ (marked black); in both of them we need to compute $\widetilde{f}$ (marked red). Left: If the constraint is of the form $z \leq f(w)$ or $z \geq f(w)$, $\proj{t}{z}$ (marked green) is computed as the composition of $\proj{t}{w}$ (marked black) and $\widetilde{f}$. In this case, $t$ remains the leading variable of the instance. Right: If the constraint is instead of the form $w \leq f(z)$ or $w \geq f(z)$, we additionally compute the inverse $\proj{w}{t}$ (marked blue) of $\proj{w}{t}$. The function $\proj{z}{t}$ (marked green) is the composition of $\proj{t}{w}$ and $\widetilde{f}$ and $z$ becomes the new leading variable. This is a copy of Figure~\ref{fig:tight_constraint}.} 
    \label{fig:tight_constraint_copy}
\end{figure}

Assume that the given instance $\I = (Z,\K,M,t)$ is a submaximal instance of \AnnDiscoMonTwoSAT and let $\realization^*$ denote a feasible solution of $\I$ which maximizes the value assigned to $t$.
Furthermore, let $(z,w)$ be a pinning pair of $\realization[z]^*$.
The subset $\K(z,w) \subseteq \K$ of constraints between $z$ and $w$ in $\I$ has size at most\footnote{Recall that all instances we consider are \textit{nice}; i.e., there exists at most one constraint of the form $w \leq f(z)$ and at most one of the form $w \geq f(z)$ for every pair $(z,w)$ of variables.} 4; moreover, since $(z,w)$ is a pinning pair of $\realization[z]^*$, at least one of these constraints is tight at $\realization[z]^*$. 
Depending on whether $\proj{t}{w}$ is increasing or decreasing, we characterize how a tight constraint at $\realization[z]^*$ behaves below.
This observation, along with the subroutines \algcomputepseudotops and \algmakeinvertible we defined in Sections~\ref{sec:invertible_projections} and \ref{sec:pseudotops}, will suffice to define a projection function from $z$ to $t$; i.e., $\proj{z}{t}$ (recall our goal of \algcollision using Figure~\ref{fig:tight_constraint_copy}). 
\begin{observation}\label{obs:only_two_types}
    If $\proj{t}{w}$ is monotonically increasing, then $f$ is the form:
    \begin{enumerate}[(i)]
        \item $w \leq f(z)$, or,
        \item $z \geq f(w)$ and $f$ is monotonically increasing, or
        \item $z \leq f(w)$ and $f$ is monotonically decreasing.
    \end{enumerate}

    Similarly, if $\proj{t}{w}$ is monotonically decreasing, then $f$ is of the form:
    \begin{enumerate}[(i)]
        \item $w \geq f(z)$, or,
        \item $z \leq f(w)$ and $f$ is monotonically increasing, or
        \item $z \geq f(w)$ and $f$ is monotonically decreasing.
    \end{enumerate}
\end{observation}
\begin{proof}
    Let $\hat{t}^*$, $\hat{w}^*$, and $\hat{z}^*$ denote the value assigned by $\realization[z]^*$ to $t$, $w$, and $z$ respectively.
    Since $\realization[z]^*$ is a feasible solution of $\I$, note that $\hat{w}^* = \proj[\hat{t}^*]{t}{w}$ and $(\hat{z}^*,\proj[\hat{t}^*]{t}{w})$ satisfies $f$.
    Since $\I$ is a submaximal instance, note that $\hat{t}^* < \max{\dom{t}}$; consider a $\hat{t} \in \dom{t}$ where $\hat{t} > \hat{t}^*$.
    Let $\hat{w}=\proj[\hat{t}]{t}{w}$.
    Since $f$ is a tight constraint, note that $(\hat{z}^*,\hat{w})$ does not satisfy $f$.

    If $\proj{t}{w}$ is monotonically increasing, $\hat{w} = \proj[\hat{t}]{t}{w} \geq \proj[\hat{t}^*]{t}{w} = \hat{w}^*$.
    Note that $f$ \textit{cannot} be a constraint of the form $w \geq f(z)$: If so, obtain that $(\hat{z},\hat{w})$ satisfies $f$, a contradiction:
    \[
        \hat{w} = \proj[\hat{t}]{t}{w} \geq \proj[\hat{t}^*]{t}{w} = \hat{w}^* \geq f(\hat{z}^*) \implies \hat{w} \geq f(\hat{z}^*)
    \]
    Now, assume that $\proj{t}{w}$ is monotonically increasing, $f$ is monotonically increasing, and is of the form $z \leq f(w)$. 
    Then, we arrive at a similar contradiction:
    \[
        \hat{z}^* \leq f(\hat{w}^*)  \leq f(\hat{w})  \implies \hat{z}^* \leq f(\hat{w})
    \]
    Similarly, if $\proj{t}{w}$ is monotonically increasing and $f$ is monotonically decreasing, $f$ cannot be of the form $z \leq f(w)$. 

    The proof when $\proj{t}{w}$ is monotonically decreasing is symmetric.
\end{proof}
\begin{remark}\label{rmk:only_two_for_real}
    From Remark~\ref{rmk:proj_not_constant}, note that $\proj{t}{w}$ cannot be a constant function if $(z,w)$ is a pinning pair of $\realization[z]^*$.
    Moreover, from the proof of Lemma~\ref{obs:only_two_types}, note that if $f$ is a constant, then it can \textit{neither} be of the form $z \leq f(w)$ \textit{nor} be of the form $z \geq f(w)$.
    Therefore, given a pinning pair $(z,w)$ of $\realization[z]$, there are at most two constraints in $\K(z,w)$ which are tight at $\realization[z]^*$.
    In fact, we also have that one of these two constraints act on $z$ while the other acts on $w$.
\end{remark}

Given an instance $\I = (Z,\K,M,t)$ of \AnnDiscoMonTwoSAT and a variable pair $(z,w) \in (Z \setminus M) \times M$, we proceed as follows.
We call a constraint $f \in \K(z,w)$ \EMPH{potentially tight} in $\I$ if it has the properties required by Observation~\ref{obs:only_two_types}: For example, if $\proj{t}{w}$ is monotonically increasing, then $f$ is potentially tight if it is of the form $w \leq f(z)$, or if $f$ is increasing and is of the form $z \geq f(w)$, or if $f$ is decreasing and is of the form $z \leq f(w)$.
From Remark~\ref{rmk:only_two_for_real}, note that there are at most two constraints in $\K(z,w)$ --- one acting $w$ and another on $z$ --- which are \textit{potentially tight} constraints.
We have three disjoint cases: 
\begin{enumerate}[(i)]
    \item There is a potential tight constraint in $\K(z,w)$ which acts on $w$ (i.e., one of the form $w \leq f(z)$ or $w \geq f(z)$), or
    \item There is only one potential tight constraint in $\K(z,w)$, and it acts on $z$ (i.e., it is of the form $z \leq f(w)$ or $z \geq f(w)$), or
    \item Neither potentially tight constraint exists in $\K(z,w)$.
\end{enumerate}
The third case is easy: We have \algcollision return $\instances' = \emptyset$ if neither potentially pinning constraint is in $\K(z,w)$.
Most of our effort will be toward dealing with the first case: We show that we can reduce the second case to the first.

\paragraph*{Case 1: A tight constraint of the form $w \leq f(z)$ or $w \geq f(z)$}
Given an instance $\I = (Z,\K,M,t)$ of \AnnDiscoMonTwoSAT and a variable pair $(z,w) \in (Z \setminus M) \times M$, we assume in this case that there is at least one constraint $f \in \K(z,w)$ of the form $w \leq f(z)$ or $w \geq f(z)$ which is potentially tight.
We pass $\I$ and $w$ to \algmakeinvertible to obtain a collection $\instances'$ of instances of the problem.
From Lemma~\ref{lma:makeinvertible_invert}, note that in each $\I' \in \instances'$, $\proj{t}{w}$ is invertible.
For each $\I' \in \instances'$, we pass the tuple $(\I,f)$ to \algcomputepseudotops to obtain a collection of instances of \AnnDiscoMonTwoSAT; we continue calling this resulting collection of instances $\instances'$.
Since \algcomputepseudotops only changes the domain of $z$ and replaces $f$ with $\widetilde{f}$; $\proj{t}{w}$ remains invertible in each resulting instance.
Neither subroutine changes anything in the bubble, so all instances in $\I'$ have $t$ as the leading variable;  it also follows that they maintain the \invprojectionimage.
We remark below that constructing $\instances'$ can be done efficiently.
\begin{remark}\label{rmk:getting_here_easy}
    Given an instance $\I$ of \AnnDiscoMonTwoSAT and a variable pair $(z,w) \in (Z \setminus M) \times M$ to \algcollision, note that $\instances'$ has size at most $3$: the subroutine \algmakeinvertible produces at most $3$ instances (Lemma~\ref{lma:makeinvertible_comp}).
    Since \algmakeinvertible produces instances whose complexities are at most four times their inputs and \algcomputepseudotops at most multiplies this by 8 (Lemmas~\ref{lma:makeinvertible_comp} and \ref{lma:pseudotops_comp}), the complexity of an instance in $\instances'$ is at most $32n$.
    It now follows that $\instances'$ can be computed in $\order{n}$ time (Lemmas~\ref{lma:makeinvertible_time} and \ref{lma:pseudotops_time}). 
\end{remark}

Assume that the input instance $\I$ to \algcollision is a submaximal instance of \AnnDiscoMonTwoSAT and let $\realization[z]^*$ be a feasible solution which maximizes the value assigned to $t$.
As before, let $\hat{t}^*$, $\hat{w}^*$, and $\hat{z}^*$ denote the value assigned by $\realization[z]^*$ to $t$, $w$, and $z$ respectively.
\begin{observation}\label{obs:pseudo_top_is_equal}
    If $f$ is a tight constraint at $\realization[z]^*$ of the form $w \leq f(z)$ or $w \geq f(z)$, then $\hat{w}^* = \widetilde{f}(\hat{z}^*)$ in each $\I' \in \instances'$.
\end{observation}
\begin{proof}
    First note from Lemma~\ref{lma:pseudotops_correct} that $\hat{z}^* \in \dom{\widetilde{f}}$, so $\widetilde{f}(\hat{z}^*)$ is well defined.
    Assume that $\proj{t}{w}$ is monotonically increasing; the other case is symmetric.
    From Observation~\ref{obs:only_two_types}, note that $f$ cannot be of the form $w \geq f(z)$; so we have $w \leq f(z)$.
    By our definition of a tight constraint, we have that $\hat{t}^*$ is the largest value of $t$ such that $(\hat{z}^*,\proj[\hat{t}]{t}{w})$ satisfies $f$.
    Since $\proj{t}{w}$ is increasing, it follows that $\hat{w}^*$ is the largest value in $\dom{w}$ such that $(\hat{z}^*,\hat{w}^*)$ is feasible; i.e., it is $\hat{w}^* = \max{(F_{\hat{z}^*}(f,z,w))} = \widetilde{f}(\hat{z}^*)$ (recall Observation~\ref{obs:slices_are_compact}).
\end{proof}

Inspired by Observation~\ref{obs:pseudo_top_is_equal}, our strategy is now clear: in each $\I' \in \instances'$, we define $\proj{\textcolor{BrickRed}{z}}{\textcolor{BrickRed}{t}}$ as the composition of $\widetilde{f}$ and $\proj{\textcolor{BrickRed}{w}}{\textcolor{BrickRed}{t}}$, where $\proj{\textcolor{BrickRed}{w}}{\textcolor{BrickRed}{t}}$ is the inverse of $\proj{\textcolor{BrickRed}{t}}{\textcolor{BrickRed}{w}}$.

Note that computing the inverse of $\proj{t}{w}$ is trivial: we walk along the vertices defining its graph and switch the $t$ and $w$--coordinates of its vertices. 
Since $\widetilde{f}$ maps from $\dom{z}$ to $\dom{w}$, the composition $\proj{\textcolor{BrickRed}{z}}{\textcolor{BrickRed}{t}} = \proj[\widetilde{f}(\cdot)]{w}{t}$ is well-defined; We can compute the composition using Observation~\ref{obs:comp_easy}.
Unfortunately, note that $\proj{\textcolor{BrickRed}{z}}{\textcolor{BrickRed}{t}}$ might not be interval-wise continuous: Indeed, $\widetilde{f}$ need not be interval-wise continuous, so the composition might not be.
To remedy this, we will pass  each $\I' \in \instances$ and $\widetilde{f}$ to \algmakecont (see Section~\ref{sec:two_color}) to obtain a collection of instances; we continue calling these instances $\instances'$. In each of them, note that $\widetilde{f}$ is interval-wise continuous. Since the composition of interval-wise continuous functions is interval-wise continuous \cite{rudin1987real}, $\proj{\textcolor{BrickRed}{z}}{\textcolor{BrickRed}{t}} = \proj[\widetilde{f}(\cdot)]{w}{t}$ is now interval-wise continuous as required.

Now that we have defined $\proj{z}{t}$, we can derive $\proj{z}{w'}$, for all $w' \in M$ simply by composing $\proj{z}{t}$ and $\proj{t}{w'}$ as above; note that this is well-defined since the domain of each $\proj{t}{w'}$ is $\dom{t}$ by the \invprojectionimage.
We call this subroutine \EMPH{\algmakenewleader} we define it formally below.

Given an instance $\I' = (Z',\K',M',t') \in \instances'$, \algmakenewleader returns an instance $\I'' = (Z'',\K'',M'',t'')$ of \AnnDiscoMonTwoSAT, where:
\begin{itemize}
    \item Let $Z'' = Z'$, $M'' = M' \cup \{z\}$, and $t'' = z$.
    \item Replace all constraints $w' = \proj{t}{w'}$ for all $w' \in M' \setminus \{t\}$ in $\K'$ with the constraints $w' = \proj{z}{w'}$ for all $w' \in M'$ (recall that each equality constraint is actually two inequaities) to obtain $\K''$. Also, discard $\tilde{f}$ from $\K''$.
\end{itemize}
Let $\instances''$ denote the collection of instances of \AnnDiscoMonTwoSAT obtained by performing \algmakenewleader for each $\I' \in \instances'$; \algcollision returns this collection to \algcomputepi.
Before moving to the second case (where the tight constraint is of the form $z \leq f(w)$ or $z \geq f(w)$), we make remark that \algmakenewleader is correct, runs efficiently, and produces instances of comparable complexity to its input.

\begin{lemma}[Correctness of \algmakenewleader]\label{lma:new_leader_correct}
    Consider an instance $\I' \in \instances'$.
    If $\realization[z]^*$ is a feasible solution of $\I'$, then $\realization[z]^*$ is a feasible solution of the instance $\I''$ produced by \algmakenewleader given $\I'$ as input.
    Moreover, if $\realization[z]$ is a feasible solution of $\I''$, then $\realization[z]$ is a feasible solution of $\I'$. 
\end{lemma}
\begin{proof}
    Let $\hat{t}^*$, $\hat{w}^*$, and $\hat{z}^*$ denote the value assigned by $\realization[z]^*$ to the leading variable $t$ of $\I'$, and $w$ and $z$ respectively.
    By Observation~\ref{obs:pseudo_top_is_equal}, we have:
    \[
        \widetilde{f}(\hat{z}^*) = \hat{w}^* = \proj[\hat{t}^*]{t}{w} \implies \proj[\widetilde{f}(\hat{z}^*)]{w}{t} = \hat{t^*} \implies \proj[\hat{z}^*]{z}{t} = \hat{t}^*
    \]
    For all variables $u$ in the bubble of $\I'$, we have that $\proj[\hat{t}^*]{t}{u} = \hat{u}^*$, where $\hat{u}^*$ is the value assigned to $u$ by $\realization[z]^*$.
    Since $\proj{z}{u}$ is the composition of $\proj{z}{t}$ and $\proj{t}{u}$, it follows that $\proj[\hat{z}^*]{z}{u} = \hat{u}^*$.
    As the difference in constraints of $\I'$ and $\I''$ are between variables with the bubble of $\I''$, it follows that $\realization[z]^*$ is a feasible solution of $\I''$.
    The second claim of the lemma is straightforward.
\end{proof}

\begin{lemma}[Complexity of \algmakenewleader]\label{lma:new_leader_comp}
    Let $\I'' = (Z'',\K'',M'',t'')$ denote the instance of \AnnDiscoMonTwoSAT that \algmakenewleader returns given an instance $(Z',\K',M',t') \in \instances'$.
    Then,
    \begin{enumerate}[(i)]
        \item $|Z''| = |Z'|$, $|\K''| \leq k+1$, $|M''| = |M'| + 1$, and
        \item $\sizeof{\I''} \leq 2k \cdot n$.
    \end{enumerate}
\end{lemma}
\begin{proof}
    Since $\proj{\textcolor{BrickRed}{w}}{\textcolor{BrickRed}{t}}$ has the same complexity as $\proj{t}{w}$, from Observation~\ref{obs:comp_easy} we infer that $\proj{\textcolor{BrickRed}{z}}{\textcolor{BrickRed}{t}}$ has complexity at most $\sizeof{\widetilde{f}} + \sizeof{\proj{t}{w}}$.
    Therefore, $\proj{z}{w'}$ for each $w' \in M'$, has complexity at most $\sizeof{\widetilde{f}} + \sizeof{\proj{t}{w}} + \sizeof{\proj{t}{w'}}$.
    It follows that $\sizeof{\I''} \leq 2k \cdot n$.
    Note that $\I''$ has at most one extra constraint as compared to $\I'$ --- for all $w' \in M' \setminus \{t\}$, we remove $\proj{t}{w'}$ and add $\proj{z}{w'}$, so no change in incident constraints for all such variables.
    Moreover, we add $\proj{z}{t}$ (which, recall, is actually two constraints) and remove $\widetilde{f}$; this is one extra constraint in total.
\end{proof}
\begin{lemma}[Running time of \algmakenewleader]\label{lma:new_leader_time}
    Given an instance $\I' \in \instances'$ which has $k$ constraints and total complexity $n$, \algmakenewleader runs in $\order{k\cdot n}$ time.
\end{lemma}
\begin{proof}
    We noted that $\proj{\textcolor{BrickRed}{w}}{\textcolor{BrickRed}{t}}$ can be computed from $\proj{t}{w}$ in $\order{n}$ time.
    From Observation~\ref{obs:comp_easy} and Lemma~\ref{lma:new_leader_comp}, it follows that for each $w' \in M'$, $\proj{z}{w}$ can be computed in $\order{n}$ time; the overall running time now follows.
\end{proof}

\paragraph*{Case 2: A tight constraint of the form $z \leq f(w)$ or $z \geq f(w)$}

\begin{figure}[ht]
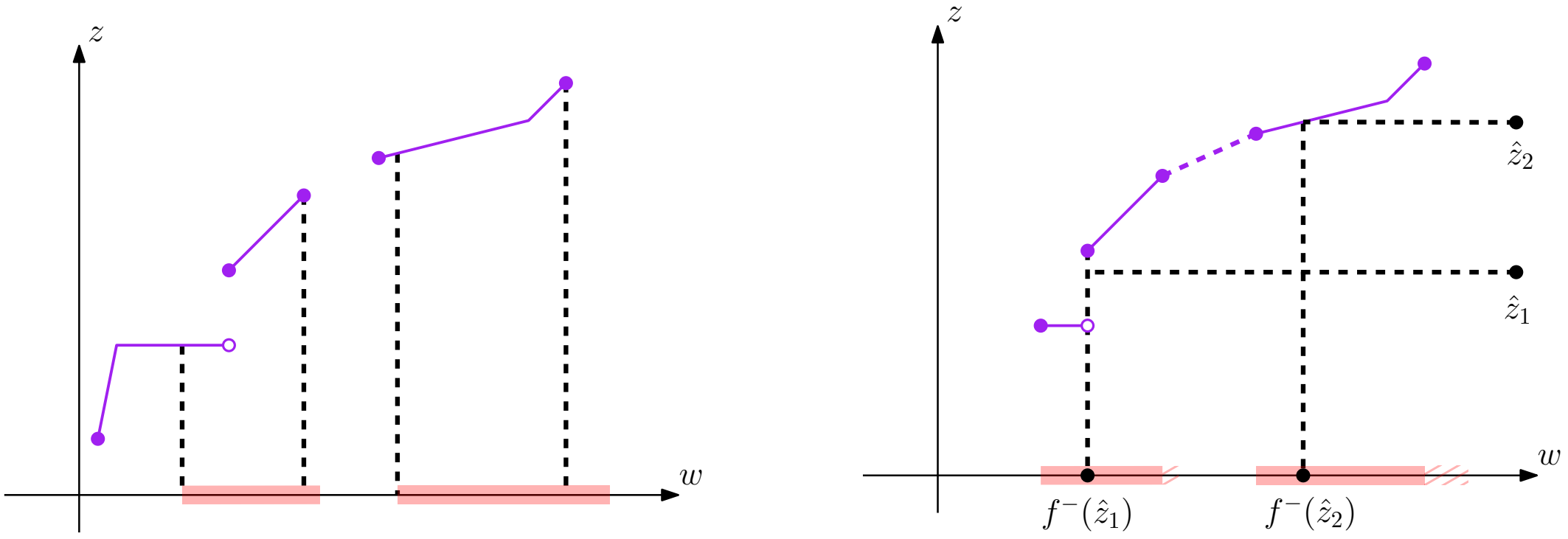

    \centering
    \includegraphics[width = 0.45\textwidth,page =47]{packing_figures.pdf}
    \hfill
    \includegraphics[width = 0.45\textwidth,page =48]{packing_figures.pdf}
    \caption{
    Left: The red region is the domain of $w$, the constraint $f$ is marked purple.
    Right: The domain of both $f$ and $w$ is updated to their intersection (the shaded regions are what are removed).
    We update $f$ so that it is defined over $[\min(\dom{w}), \max{(\dom{w})}]$ by adding the linear interpolation of successive right and left endpoints of intervals to its graph (dashed purple).
    The evaluations of $f^-$ at two points $\hat{z}_1$ and $\hat{z}_2$ are marked.}
    \label{fig:spanning_domain}
\end{figure}

Consider the case where the tight constraint $f$ is of the form $z \leq f(w)$ or $z \geq f(w)$.
We assume that the constraint $f$ is $z \leq f(w)$ and that $f$ is a monotonically increasing function --- the other cases are similar.
Note, from Observation~\ref{obs:only_two_types}, that $\proj{t}{w}$ must be a monotonically decreasing function.
We will describe the so-called \textit{generalized inverse} of $f$ shortly; this description is easier when $\dom{f}$ is a single interval.
To this end, we update the input instance $\I$ of \AnnDiscoMonTwoSAT as follows:
Update $\dom{w}$ and $\dom{f}$ to $\dom{f} \cap \dom{w}$ (recall, from  from Remark~\ref{rmk:match_domains}, that this yields and equivalent instance and can be computed efficiently).
We will now show that we can modify $f$ so that its domain becomes the interval $[\min(\dom{w}), \max{(\dom{w})}]$.
Assume that $\dom{w} = \dom{f}$ is the disjoint union of $n_w$ closed intervals of $\reals$ (i.e., $n_w = \sizeof{\dom{w}}/2$) and say $\dom{f} = \cup^{n_w}_{i=1} [a_i,b_i]$.
We update $f$ by adding the linear interpolation between $f(b_i)$ and $f(a_{i+1})$, for each $1 \leq i < n_w$, to its graph.
See Figure~\ref{fig:spanning_domain} for an illustration.
It is straightforward to see that $f$ remains permissively discontinuous and monotone; further, since the graph of $f$ is unchanged in $\dom{w}$, it follows that the resulting instance $\I'$ is equivalent to $\I$.
\begin{remark}\label{rmk:updating_domain_adding_interpolation}
Note that $\sizeof{f}$ is unchanged and that the linear interpolations can be computed by a linear walk through the graph defining $f$.
The total complexity of $\I'$ is at most $2n$ (by Remark~\ref{rmk:match_domains}).
We will refer to $\I'$ as $\I$ hereon to avoid introducing new notation.    
\end{remark}

We now define the \EMPH{generalized inverse $f^-$} of $f$ as in \cite{Embrechts2013}; $f^- \colon \dom{z} \to \extreals$ and:
\[
    f^-(\hat{z}) := \inf_{\hat{w} \in \dom{f}} \{\hat{w} \mid \hat{z} \leq f(\hat{w})\}
\]

Informally, $f^-(\hat{z})$ is the leftmost point in $\dom{f}$ which satisfies the constraint $f$ (we follow their convention that $\inf \emptyset = + \infty$).
See Figure~\ref{fig:spanning_domain}, \textit{Right}.
Embrechts and Hofert \cite{Embrechts2013} prove that $f^-$ is a monotone function and, since $f$ is monotonically increasing, $f^-$ is lower semicontinuous \cite[Proposition 2.3 (2)]{Embrechts2013}.
Therefore, replacing the constraint $z \leq f(w)$ in $\I$ with the constraint $w \geq f^-(z)$ gives us an instance $\I'$ of \AnnDiscoMonTwoSAT.
\begin{remark}\label{rmk:generalized_inverse_fast}
    Embrechts and Hofert \cite{Embrechts2013} also show that $f^-$ can be constructed from $f$ through a linear scan of its graph and that $\sizeof{f^-} = \sizeof{f}$.
    Therefore, $\I'$ can be constructed from $\I$ in $\order{n}$ time and $\sizeof{\I'} \leq n$.
\end{remark}

We now prove that if $\I$ is a submaximal instance, then so is $\I'$. 
It will follow, as a corollary, that $\realization[z]^*$ (recall that $\realization[z]^*$ is a feasible solution of $\I$ which maximizes its leading variable and $f$ is a tight constraint at $\realization[z]^*$) is a feasible solution of $\I'$ and that $f^-$ is tight at $\realization[z]^*$ in $\I'$.

\begin{observation}\label{obs:remains_feasible}
    Let $\I$ be a submaximal instance of \AnnDiscoMonTwoSAT and let $\realization[z]^*$ be a feasible solution of $\I$ which maximizes the value assigned to its leading variable.
    Let $\I'$ denote the instance of \AnnDiscoMonTwoSAT constructed above.
    Then,
    \begin{enumerate}[(i)]
        \item $\I'$ is a submaximal instance of \AnnDiscoMonTwoSAT and $\realization[z]^*$ is a feasible solution of $\I'$ which maximizes the value assigned to the leading variable in $\I'$.
        \item If $\realization[z]$ is a feasible solution of $\I'$, then $\realization[z]$ is a feasible solution of $\I$. 
    \end{enumerate}
\end{observation}
\begin{proof}
    We will first show that $\I'$ is a feasible instance of $\I$.
    Let $\hat{t}^*$, $\hat{w}^*$, and $\hat{z}^*$ denote the values assigned by $\realization[z]^*$ to $t$, $z$, and $w$.
    Since $(\hat{z}^*,\hat{w}^*)$ satisfy $f$, it follows that $\hat{w}^* \geq \inf_{\hat{w} \in \dom{f}} \{\hat{w} \mid \hat{z} \leq f(\hat{w})\}$; so $(\hat{z}^*,\hat{w}^*)$ satisfies $f^-$.
    The only difference between the two instances is this function, so $\realization[z]^*$ is a feasible solution of $\I'$ proving that $\I'$ is a \yes instance of \AnnDiscoMonTwoSAT.
    
    Now, we show that $\I'$ is submaximal by proving that $(z,w)$ is a pinning pair of $\realization[z]^*$ in $\I'$.
    Consider a $\hat{t} > \hat{t}^*$ and let $\hat{w} = \proj[\hat{t}]{t}{w}$.
    If $(\hat{z}^*,\hat{w})$ satisfies $f^-$, then $(\hat{z}^*, \hat{w})$ satisfies $f$ as above; this contradicts our assumption that $f$ is tight at $\realization[z]^*$ in $\I$.

    The second claim of the lemma is straightforward.
\end{proof}
\begin{corollary}\label{coro:remains_tight}
    $f^-$ is tight at $\realization[z]^*$.
\end{corollary}

To summarize, given as input an instance $\I$ and a variable pair $(z,w)$, we replace $f$ with its generalized inverse $f^-$ to construct the instance $\I'$ as described above.
Note that $\I'$ has only one potential pinning pair between $z$ and $w$ --- the generalized inverse $f^-$ --- and it acts on $z$.
Therefore, $\I'$ satisfies the preconditions required for the first case; so we proceed as in that case.

\begin{remark}\label{rmk:case_2_conversion_easy}
    Note that given $\I$, $\I'$ can be constructed in $\order{n}$ time (Remarks~\ref{rmk:updating_domain_adding_interpolation} and~\ref{rmk:generalized_inverse_fast}) and $\sizeof{\I'} \leq 2n$.
    We will use Remark~\ref{rmk:updating_domain_adding_interpolation}, Observation~\ref{obs:remains_feasible}, and Corollary~\ref{coro:remains_tight} to prove correctness of \algcollision in Lemma~\ref{lma:collision_is_correct}.
\end{remark}

\subsubsection{Correctness, complexity, and running time}\label{sec:collision_correct}
We can finally prove Lemmas~\ref{lma:collision_is_correct}, \ref{lma:collision_comp}, and \ref{lma:collision_time}.
\paragraph*{Correctness}

\collisioncorrect*
\begin{proof}
    We assume that $\proj{t}{w}$ is monotonically increasing, the other case is symmetric.
    Consider a constraint $f \in \K(z,w)$ which is tight at $\realization[z]^*$.
    From Observation~\ref{obs:only_two_types}, $f$ is either of the form $w \leq f(z)$ or it acts on $w$.
    Assume that it is the former --- i.e., that we are in the first case of \algcollision.
    Then, we produce an instance $\I' \in \instances'(z,w)$ with the required properties from Lemma~\ref{lma:makeinvertible_correct}, Lemma~\ref{lma:pseudotops_correct}, and Lemma~\ref{lma:new_leader_correct}.
    
    Now, assume that we are in the second case --- i.e., there is only one potentially feasible constraint in $\K(z,w)$ and it is of the form $z \leq f(w)$ or $z \geq f(w)$.
    Then, we have that the instance $\I'$ we obtain by replacing $f$ with its generalized inverse $f^-$ is a submaximal instance of \AnnDiscoMonTwoSAT and $\realization[z]^*$ is a feasible solution of $\I'$ which maximizes the value assigned to $t$ (from the discussion prior to Remark~\ref{rmk:updating_domain_adding_interpolation} and Observation~\ref{obs:remains_feasible}).
    Furthermore, by Corollary~\ref{coro:remains_tight}, $f^-$ is tight at $\realization[z]^*$ and acts on $z$; so $\I'$ satisfies all preconditions required for the correctness through the first case we discussed above.
\end{proof}

\paragraph*{Complexity}

\collisioncomp*
\begin{proof}
    Follows from Remarks~\ref{rmk:two_coloring_fast_comp}, ~\ref{rmk:case_2_conversion_easy}, and ~\ref{rmk:getting_here_easy} and Lemma~\ref{lma:new_leader_comp}.
\end{proof}

\paragraph*{Running Time}

\collisiontime*
\begin{proof}
    By Remarks~\ref{rmk:getting_here_easy} and \ref{rmk:case_2_conversion_easy}, note that the complexity of an instance given as input to \algmakenewleader is at most $128n$.
    Thus, from Lemma~\ref{lma:new_leader_time}, \algmakenewleader runs in $\order{k \cdot n}$ time; the overall runtime now follows from Remarks~\ref{rmk:getting_here_easy} and \ref{rmk:case_2_conversion_easy}.
\end{proof}
\paragraph*{Relating back to ComputeRealizations}
Given an instance $\I = (Z,\K,M,t)$ of \AnnDiscoMonTwoSAT, we showed (in Section~\ref{sec:retirement}) that \algretire produces an equivalent instance of $\I$ if there exists a feasible solution of $\I$ which assigned $\max{(\dom{t})}$ to $t$ (Lemma~\ref{lma:retirement_correct}).
Therefore, to prove the correctness of \algcomputepi (i.e., Lemma~\ref{lma:realization_correct}), we must deal with the case where $\I$ is a submaximal instance: Assume that $(z,w) \in (Z \setminus M) \times M$ is a pinning pair of $\realization[z]^*$, where $\realization[z]^*$ is a feasible solution of $\I$ which maximizes $t$.
We have shown in Lemma~\ref{sec:collision_correct} that on input $\I$ and the variable pair $(z,w)$, \algcollision returns at least one instance $\I' \in \instances'(z,w)$ which is a \yes instance of \AnnDiscoMonTwoSAT. 
Note that the instances in $\instances'(z,w)$ produced \algcollision (specifically, by \algmakenewleader) might not satisfy our two main invariants: the \invintrabubble and the \invprojectionimage.
Specifically, we need to clip the domain of the new leading variable $z$ so that all constraints between variables in the bubble are satisfied for all values of $z$ in $\dom{z}$.
Our goal in Section~\ref{sec:cleaning} is to do precisely that.
In particular, we will show that if $\I' \in \instances'(z,w)$ is a \yes instance of \AnnDiscoMonTwoSAT, then \algcleaning returns a \yes instance $\widetilde{\I}$ of \AnnDiscoMonTwoSAT.
Formally, we show:
\begin{restatable}[Correctness of \algcleaning]{lemma}{cleaningcorrect}\phantomsection\label{lma:cleaning_correct}
    Given a \yes instance $\I$ of \AnnDiscoMonTwoSAT, \algcleaning returns a \yes instance $\I'$ of \AnnDiscoMonTwoSAT.
    Moreover, if $\realization[z]$ is a feasible solution of $\I'$, then it is a feasible solution of $\I$.
\end{restatable}
We will also show that \algcleaning produces instances whose complexity is ``small'' and that it is efficient (Lemmas~\ref{lma:cleaning_comp} and \ref{lma:cleaning_time}).
Let $\widetilde{\instances}(z,w)$ denote the collection of instances produced by passing each instance $\I' \in \instances'(z,w)$ to \algcleaning.
As a direct consequence of Lemmas~\ref{lma:collision_is_correct} and~\ref{lma:cleaning_correct}, note that we have:
\collisioncleaning*

\subsection{Cleaning}\phantomsection\label{sec:cleaning}
Consider an instance $\I = (Z,\K,M,t)$ of \AnnDiscoMonTwoSAT; crucially, we do not assume that $\I$ satisfies the \invprojectionimage and the \invintrabubble invariant.
Indeed, the goal of the subroutine \EMPH{\algcleaning} of \algcomputepi that we describe in this section is to produce an instance $\I'$ of \AnnDiscoMonTwoSAT which is, in some sense, equivalent to $\I$.
However, we \textit{will} assume that $\proj{t}{w}$ is interval-wise continuous for $w \in M$; this is precisely the nature of instances that we obtain from \algcollision.
More precisely, on input $\I$, \algcleaning either returns \nullpoint or an instance $\I'$ of \AnnDiscoMonTwoSAT; in the former case, we will show that $\I$ is a \no instance of the problem, and in the latter, we show that the instance it returns satisfies our two invariants.
Formally, we show:
\cleaningcorrect*
\begin{lemma}\label{lma:clean_actually_cleans}
    Assume that \algcleaning returns an instance $\I'$ of \AnnDiscoMonTwoSAT given an instance $\I$ of the problem.
    Then, $\I'$ satisfies the \invprojectionimage and \invintrabubble.
\end{lemma}

Let us recall the two invariants of interest:
\invProjectionImage*
\invIntrabubble*
While the \invprojectionimage will be easy to restore (for each projection function, we have to update its domain --- and its graph --- to match that of $t$.), the \invintrabubble requires more care.
To ensure that we maintain the latter, we need to identify which values in $\dom{t}$ map to values that invalidate constraints in $\K(w,w')$, or rather the complement.
It is easier for us to identify the set \EMPH{$V_t(w,w')$} of \emph{valid} values in $\dom{t}$ that \emph{satisfy} all constraints in $\K(w,w')$, so we do this instead.
We start by explicitly constructing the image of two projection functions $(\proj{t}{w},\proj{t}{w'})$ in $(w,w')$-space; i.e., we compute the graph \EMPH{$\Gamma$} of the function $t \mapsto (\proj[t]{t}{w}, \proj[t]{t}{w'})$.

\begin{figure}[ht]
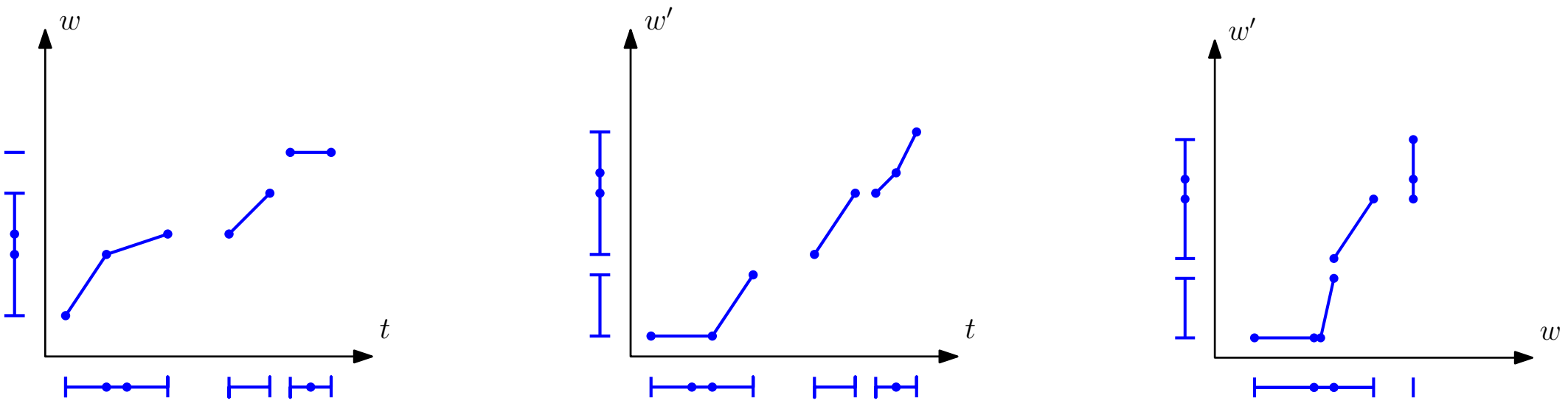

    \centering
    \includegraphics[width=0.25\textwidth,page=51]{packing_figures.pdf}
    \hfill
    \includegraphics[width=0.25\textwidth,page=50]{packing_figures.pdf}
    \hfill
    \includegraphics[width=0.25\textwidth,page=52]{packing_figures.pdf}
    \caption{Given two projection functions $\proj{t}{w}$ and $\proj{t}{w'}$, we can map out the curve $\Gamma$ in $(w,w')$-space.}
    \label{fig:computing_gamma}
\end{figure}

\begin{remark}\label{rmk:can_construct_gamma}
    Since both $\proj{t}{w}$ and $\proj{t}{w'}$ are piecewise-linear and monotone functions, note that $\Gamma$ can be constructing using a standard sweeping algorithm \cite{BentleySweep} by treating any slope change in either function an event.
    Constricted to a subinterval where both functions are linear, $\Gamma$ is simply a line segment, so we simply need to identify its endpoints.
    Mapping out these segments, we get a collection of polygonal chains which move monotonically in both $w$ and $w'$. 
    Note that $\Gamma$ can be computed in $\order{n}$ time (recall that domains of projection functions are already sorted) and the number of vertices of $\Gamma$ is at most $\sizeof{\proj{t}{w}} + \sizeof{\proj{t}{w'}}$.
\end{remark}
\begin{remark}\label{rmk:gamma_compact}
    Since both $\proj{t}{w}$ and $\proj{t}{w'}$ are interval-wise continuous and their domains are compact sets, note that $\Gamma$ is a compact set.
\end{remark}
\begin{remark}\label{rmk:not_one_one}
    It is important to note that a point in $\Gamma$ might not uniquely map to a $\hat{t} \in \dom{t}$ --- if $\proj[\hat{t}]{t}{w}$ and $\proj[\hat{t}]{t}{w'}$ are both constant for all values between in $[a,b] \subseteq \reals$ then the point $(\proj[\hat{t}]{t}{w},\proj[\hat{t}]{t}{w'}) \in \Gamma$ maps to $\dom{t} \cap [a,b]$.
    The converse is also clearly true: Since $\proj{t}{w}$ and $\proj{t}{w'}$ are interval-wise continuous, the set of values that a point in $\Gamma$ maps to is $\dom{t} \cap [a,b]$ for some closed interval $[a,b] \subseteq \reals$.
\end{remark}

\paragraph*{Computing $V_t(w,w')$}

Consider a constraint $f \in \K(w,w')$; assume that $f$ is either $\topfngen{w}{w'}$ or $\topfngen{w'}{w}$, the other cases are all symmetric.
Recall from Section~\ref{sec:pseudotops} that \EMPH{$H(f)$} is the \textit{hypograph} of $f$; i.e., it is the set of points in the plane below its graph\footnote{If $f$ is $\botfngen{w}{w'}$, then we consider the \textit{epigraph} --- the set of points on the plane above $f$'s graph --- instead.}.
Our goal is to compute which portions of $\Gamma$ lie inside $H(f)$; by iteratively computing these values for each $f \in \K(w,w')$ we can map back to the values in $t$ which satisfy all constraints in $\K(w,w')$ --- i.e., we will determine $V_t(w,w')$. 

\begin{figure}[ht]
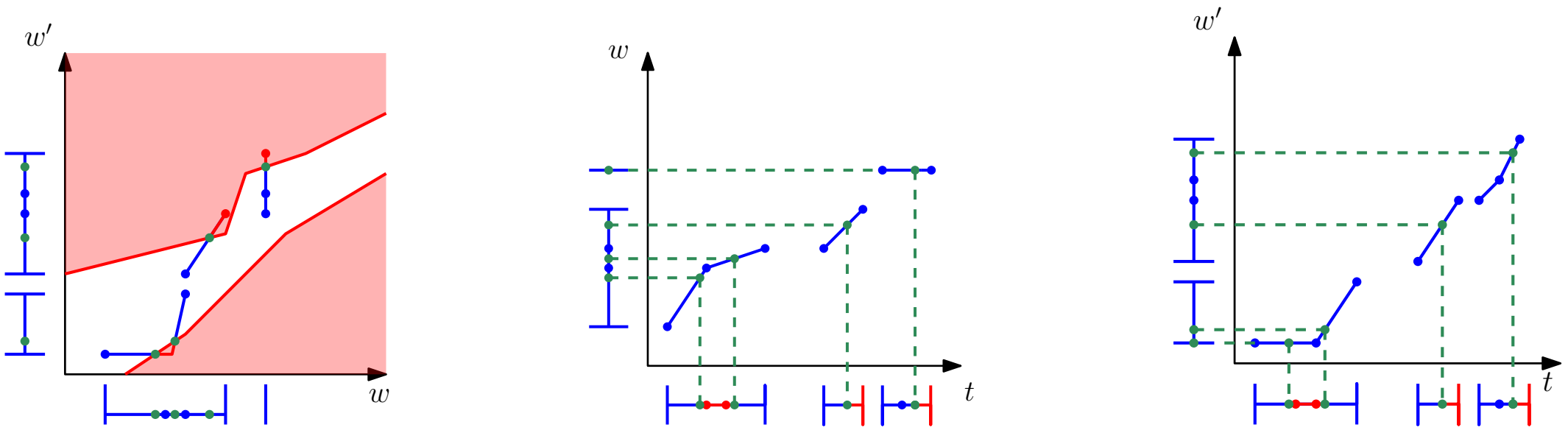

    \centering
    \includegraphics[width=0.25\textwidth,page=53]{packing_figures.pdf}
    \hfill
    \includegraphics[width=0.25\textwidth,page=54]{packing_figures.pdf}
    \hfill
    \includegraphics[width=0.25\textwidth,page=55]{packing_figures.pdf}
    \caption{Left: Checking the curve against the constraints of $\K(w,w')$. Middle and Right: After checking, we can determine which values of $t$ are invalid.}
    \label{fig:computing_feasible_t}
\end{figure}

Computing $\Gamma \cap H(f)$ is straightforward: We first compute the intersection of $\Gamma$ with the graph of $f$ using a linear march \cite{de_berg_computational_2008}; after identifying these intersection points, we can check if each segment of $\Gamma$ is in $H(f)$ using an orientation test.
Since $|\K(w,w')| \leq 4$ (recall the \invnice), it follows that we can compute the portions of $\Gamma$ which satisfy all constraints in $\K(w,w')$.
We can now compute $V_t(w,w')$ by slightly modifying our algorithm to compute $\Gamma$ (see Remark~\ref{fig:computing_gamma}) --- we sweep through $\dom{t}$ to mark its subintervals which correspond to the portions of $\Gamma$ which satisfy all constraints in $\K(w,w')$.
See Figure~\ref{fig:computing_feasible_t} for an illustration.
\begin{remark}\label{rmk:v_t_small}
    Since each $\Gamma \cap H(f)$ can be computed in linear time, it follows from Remark~\ref{rmk:can_construct_gamma} that $V_t(w,w')$ can be constructed in linear time.
    Moreover, note that the number of intersection between $\Gamma$ and the graph of $f$ is at most $\sizeof{\Gamma} + \sizeof{f}$ since they are both monotone \cite[Chapter 7]{preparata1985textbook}.
    Since $|\K(w,w')| \leq 4$, it follows from Remarks~\ref{rmk:can_construct_gamma} and~\ref{rmk:not_one_one} that $\sizeof{V_t(w,w')} \leq 8n$.
\end{remark}

\paragraph*{Restoring the intrabubble constraint invariant}
For each pair $(w,w')$ of variables in the bubble, we determine $V_t(w,w')$ and iteratively update $\dom{t}$ to $\dom{t} \cap V_t(w,w')$.
If $\dom{t}$ is $\emptyset$ at the end of this procedure, \algcleaning returns \nullpoint.
Otherwise, we consider the instance $\I'$ of \AnnDiscoMonTwoSAT with this updated domain.
The following observations are clear:
\begin{observation}\label{obs:cleaning_bubble}
    $\I'$ satisfies the \invintrabubble.
\end{observation}
\begin{observation}\label{obs:small_dom_still_good}
    If the input instance $\I$ to \algcleaning is a \yes instance of \AnnDiscoMonTwoSAT, then the instance $\I'$ constructed above is a \yes instance of the problem.
    Moreover, if $\realization[z]$ is a feasible solution of $\I'$, then it is a feasible solution of $\I$.
\end{observation}
\begin{remark}\label{rmk:getting_intrabubble_fast}
    Since the total number of intrabubble constraints is at most $k$, it follows from Remark~\ref{rmk:v_t_small} that $\I'$ can be constructed in $\order{k \cdot n}$ time and that $\sizeof{\I} \leq 8k \cdot n$.
\end{remark}

\paragraph*{Restoring the projection invariant}
Now that we restored the \invintrabubble, we can work on restoring the \invprojectionimage.
Specifically, we want to update the domains of all projection functions in $\I'$ so that they are defined on $\dom{t}$.
We do so by updating $\dom{\proj{t}{w}}$ (as well its graph) to $\dom{t}$ for each $w$ in the bubble; note that this can be done efficiently by Observation~\ref{obs:intersecting_domains}.
Let $\widetilde{\I}$ denote the instance obtained by updating each $\proj{t}{w}$ to $\dom{t}$ in $\I'$;
\algcleaning returns $\widetilde{\I}$.
\begin{observation}\label{obs:cleaning_bubble_proj}
    $\widetilde{\I}$ satisfies both the \invprojectionimage and \invintrabubble.
\end{observation}
\begin{proof}
    Since $\I'$ satisfies \invintrabubble (Observation~\ref{obs:cleaning_bubble}) and $\widetilde{\I}$ is obtained by only hanging the domains of projection functions, it follows that $\widetilde{\I}$ satisfies the \invintrabubble; it satisfies the \invprojectionimage by construction.
\end{proof}
\begin{observation}\label{obs:cleaning_still_good}
    If $\I'$ is a \yes instance of \AnnDiscoMonTwoSAT, then the instance $\widetilde{\I}$ constructed above is a \yes instance of the problem.
    Moreover, if $\realization[z]$ is a feasible solution of $\widetilde{\I}$, then it is a feasible solution of $\I'$.
\end{observation}
\begin{remark}\label{rmk:projection_domain_small}
    It follows from Observation~\ref{obs:intersecting_domains} and Remark~\ref{rmk:getting_intrabubble_fast} that $\sizeof{\widetilde{\I}} \leq 8k^2 \cdot n$ and that it can be constructed in $\order{k^2 \cdot n}$ time.
\end{remark}

\paragraph*{Correctness, complexity, and running time}
\cleaningcorrect*
\begin{proof}
    Follows from Observations~\ref{obs:small_dom_still_good} and~\ref{obs:cleaning_still_good}.
\end{proof}
\begin{restatable}[Complexity of \algcleaning]{lemma}{cleaningcomp}\phantomsection\label{lma:cleaning_comp}
    Given an instance $(Z',\K',M',t')$ of \AnnDiscoMonTwoSAT, \algcleaning either returns \nullpoint or an instance $(\widetilde{Z},\widetilde{\K},\widetilde{M},\widetilde{t})$ of \AnnDiscoMonTwoSAT. 
    If it is the latter, then, 
    \begin{enumerate}[(i)]
        \item $|\widetilde{Z}| = |Z'|$, $|\widetilde{\K}| = k$, and $|\widetilde{M}| = |M'|$, and
        \item $\sizeof{\widetilde{Z},\widetilde{\K}} \leq 8k^2 \cdot n$.
    \end{enumerate}
\end{restatable}
\begin{proof}
    We only change the domains of projection functions in this subroutine, so the first claim is true.
    The second claim follows from Remark~\ref{rmk:projection_domain_small}.
\end{proof}
\begin{restatable}[Running time of \algcleaning]{lemma}{cleaningtime}\phantomsection\label{lma:cleaning_time}
    Given an instance $\I'$ of \AnnDiscoMonTwoSAT, \algcleaning returns an instance $\widetilde{\I}$ of \AnnDiscoMonTwoSAT in $\order{k^2 \cdot n}$ time.
\end{restatable}
\begin{proof}
    Follows from Remark~\ref{rmk:projection_domain_small}.
\end{proof}

\subsection{Final analysis}\phantomsection\label{sec:fpt_final_analysis}

The goal of this section is to put together our results on the subroutines \algretire, \algcollision, and \algcleaning to prove the following lemmas about \algcomputepi{} (we include a copy of its pseudocode below to improve readability):
\realizationcorrect*
\realizationcomp*
\realizationtime*

\begin{algorithm}[ht]
\caption{\algcomputepi}\label{alg:construct_pi_copy}
\begin{algorithmic}[1]
\State \textbf{Input:} An instance $\I = (Z,\K,M,t)$ of \AnnDiscoMonTwoSAT or \nullpoint.
\State \textbf{Output:} A collection $\Pi$ of realizations of $Z$.

\If{the input is \nullpoint}
    \State \Return $\emptyset$.
\EndIf

\State $\Pi \gets \emptyset$ and $\widetilde{\instances} \gets \emptyset$.

\State $(\realization[m],\I') \gets \algretire(\I)$.
\State $\Pi' \gets \algcomputepi(\I')$.
\State Append $\realization[m]$ to each $\realization[z]' \in \Pi'$ to get $\realization[z]$ and add $\realization[z]$ to $\Pi$.
\For{each $z \in Z \setminus M$ and $w \in M$}
    \State $\instances' \gets \algcollision(\I,(z,w))$.
    \State For each $\I' \in \instances'$, add $\algcleaning(\I')$ to $\widetilde{\instances}$ .
\EndFor
\State For each $\widetilde{\I} \in \widetilde{\instances}$, add $\algcomputepi(\widetilde{\I})$ to $\Pi$ .
\State \Return $\Pi$.
\end{algorithmic}
\end{algorithm}

Before proving these three lemmas, we define a notion of a \textit{tokens} in an instance $\I = (Z,\K,M,t)$ of \AnnDiscoMonTwoSAT.
We let \EMPH{$\tokens{\I}$}, the number of \EMPH{tokens} in $\I$, denote the sum of the number of variables in $Z$ and twice the number of variables \textit{outside} the bubble $M$.
Succinctly, $\tokens{\I} := |Z| + 2 \cdot |Z \setminus M|$.
We will show that the number of tokens strictly decreases in each recursive call of \algcomputepi.
As a corollary of Lemmas~\ref{lma:retirement_comp} (i), \ref{lma:collision_comp} (ii), and \ref{lma:cleaning_comp} (i), we first observe that \algcomputepi{}' subroutines --- \algretire, \algcollision, and \algcleaning{} --- return instances with fewer tokens than their input instances:
\begin{observation}\label{obs:tokens_reduce}
    Consider an instance $\I = (Z,\K,M,t)$ of \AnnDiscoMonTwoSAT.
    Then,
    \begin{enumerate}[(i)]
        \item If $\I'$ is the instance \algretire returns on input $\I$, $\tokens{\I'} \leq \tokens{\I} - 1$.
        \item If $\I' \in \instances'$, where $\instances'$ is the collection of instances \algcollision returns on input $\I$ and a variable pair $(z,w) \in (Z \setminus M) \times M$, $\tokens{\I'} \leq \tokens{\I} - 1$.
        \item If $\I'$ is the instance \algcleaning returns on input $\I$, $\tokens{\I'} = \tokens{\I}$.
    \end{enumerate}
\end{observation}

We use Observation~\ref{obs:tokens_reduce} to prove Lemmas~\ref{lma:realization_correct}, \ref{lma:realization_comp}, and \ref{lma:realization_time} using induction on the number of tokens of an input instance of \algcomputepi.
The three proofs follow similar arguments using the guarantees of \algretire, \algcollision, and \algcleaning: Lemma~\ref{lma:realization_correct} invokes their correctness lemmas (Lemmas~\ref{lma:retirement_correct}, \ref{lma:collision_is_correct}, and \ref{lma:cleaning_correct}), Lemma~\ref{lma:realization_comp} invokes their complexity lemmas (Lemmas~\ref{lma:retirement_comp}, \ref{lma:collision_comp}, and \ref{lma:cleaning_comp}), and Lemma~\ref{lma:realization_time} invokes their running-time lemmas (Lemmas~\ref{lma:retirement_time}, \ref{lma:collision_time}, and \ref{lma:cleaning_time}).
\paragraph*{Correctness}
\realizationcorrect*
\begin{proof}
    We prove our claim through an induction on the number of tokens $\tokens{\I}$, where $\I$ is the input instance $(Z,\K,M,t)$ to \algcomputepi.
    The base case is when $\tokens{\I} = 1$; this is only possible when $|Z| = |M| = 1$ and $|\K| = 0$.
    Let $Z = \{t\}$.
    Clearly, \algcomputepi does not run \algcollision and \algcleaning in this case; only \algretire.
    Consider the tuple $(\realization[m],\I')$ that \algretire returns given $\I$.
    Moreover, $\I'$ is \nullpoint since $Z \setminus M = \emptyset$; so $\Pi = \{\realization[m]\}$.
    Note that $\realization[m] \in \reals$ and sets $t$ to $\hat{t} = \max{(\dom{t})} \in \dom{t}$ (see Lemma~\ref{lma:retirement_correct}).
    Since $\K = \emptyset$, it follows that $\realization[m]$ is a feasible solution of $\I$ as required.

    Assume that our claim is true whenever $\tokens{\I} \leq \tau^*$ for some $\tau^* \in \naturals$; assume that in our input instance $\I$, we have $\tokens{\I} = \tau^* + 1$.
    We have two cases: either there exists a feasible solution of $\I$ where $t$ is assigned $\max{(\dom{t})}$ or there is not.
    Assume that we are in the former case.
    By Observation~\ref{obs:tokens_reduce} (i), $\tokens{\I'} \leq \tokens{\I} - 1 \leq \tau^*$, where $\I'$ is the instance returned by \algretire on input $\I$.
    Let $\Pi'$ denote the collection of realizations that \algcomputepi returns given $\I'$.
    Since $\I'$ is a \yes instance (by Lemma~\ref{lma:retirement_correct} (i)), it follows from the induction hypothesis that there exists a feasible solution $\realization[z]' \in \Pi'$ of $\I'$.
    Moreover, from Lemma~\ref{lma:retirement_correct} (ii), we know that the realization $\realization[z]$ of $Z$ formed by appending $\realization[z]'$ to $\realization[m]$ is a feasible solution of $\I$.
    Since $\realization[z] \in \Pi$, this case is true.

    Now, consider the latter case.
    By Lemma~\ref{lma:collision_cleaning}, there exists a pinning pair $(z,w)$ and an\footnote{Recall that $\widetilde{\instances}(z,w)$ denotes the collection of instances of \AnnDiscoMonTwoSAT produced by \algcollision followed by \algcleaning given the pair $(z,w)$.}
    $\widetilde{\I} \in \widetilde{\instances}(z,w)$ which is a \yes instance of \AnnDiscoMonTwoSAT.
    From Observation~\ref{obs:tokens_reduce} (ii) and (iii), we get $\tokens{\widetilde{\I}} \leq \tokens{\I} -1 \leq \tau^*$; by the induction hypothesis, we infer that there exists feasible solution $\realization[z] \in \Pi_{\widetilde{\I}}$ of $\widetilde{\I}$, where $\Pi_{\widetilde{\I}}$ is the collection of realizations \algcomputepi returns given $\widetilde{\I}$.
    By Lemmas~\ref{lma:collision_is_correct} and \ref{lma:cleaning_correct}, $\realization[z]$ is a feasible solution of $\I$; this proves our claim as $\Pi_{\widetilde{\I}} \subseteq \Pi$.
\end{proof}

\paragraph*{Complexity}
\realizationcomp*
\begin{proof}
    For a given instance $\I= (Z,\K,M,t)$ to \algcomputepi, we will show that $|\Pi| \leq (12\cdot(k + \tokens{\I})^2)^{\tokens{\I}}$.
    Since $|Z| \leq 2k + 1$, $\tokens{\I} \leq 2 \cdot (k+1)$; so our lemma follows.
    
    We prove our claim through an induction on $\tokens{\I}$.
    When $\tokens{\I} = 1$, we have that $|\Pi| = 1$ (see the first paragraph of the proof of Lemma~\ref{lma:realization_correct}); this proves the base case.
    Assume that our claim is true whenever $\tokens{\I} \leq \tau^*$ for some natural number $\tau^* \geq 1$; say that in our input instance $\I$, we have $\tokens{\I} = \tau^* + 1$.
    
    By Observation~\ref{obs:tokens_reduce} (i), $\tokens{\I'} \leq \tokens{\I} - 1 \leq \tau^*$, where $\I'$ is the instance returned by \algretire on input $\I$.
    Moreover, $|\K'| = k$, where $\K'$ is the set of constraints of $\I'$ by Lemma~\ref{lma:retirement_comp} (i).
    Therefore, if $\Pi'$ is the collection of realizations that \algcomputepi returns given $\I'$, we have:
    \[
        |\Pi'| \leq (3\cdot(k + \tau^*)^2)^{\tau^*}
    \]

    For a pair $(z,w) \in (Z \setminus M) \times M$ and each instance $\widetilde{\I} \in \widetilde{\instances}(z,w)$, we have, from Observation~\ref{obs:tokens_reduce} (ii) and (iii), that $\tokens{\widetilde{\I}} \leq \tokens{\I} -1 \leq \tau^*$.
    If $\widetilde{\K}$ denotes the set of constraints of $\widetilde{\I}$, $|\widetilde{\K}| \leq k + 1$ by Lemmas~\ref{lma:collision_comp} (ii) and ~\ref{lma:cleaning_comp} (i).
    For the collection $\Pi_{\widetilde{\I}}$ of realizations \algcomputepi returns given $\widetilde{\I}$, we therefore have:
    \[
        |\Pi_{\widetilde{\I}}| \leq (12\cdot((k+1) + \tau^*)^2)^{\tau^*}
    \]
    
    If $\widetilde{\instances}$ is the union of $\widetilde{\instances}(z,w)$ over all pairs $(z,w) \in (Z \setminus M) \times M$, note that $|\widetilde{\instances}| \leq 12k(k+1)$: Each $|\widetilde{\instances}(z,w)| \leq 6$ (by Lemma~\ref{lma:collision_comp}) and there are at most $\binom{2k+1}{2}$ many variable pairs since $|Z| \leq 2k +1$. 
    Since $|\Pi| = |\Pi'| + \sum_{\widetilde{\I} \in \widetilde{\instances}} |\Pi_{\widetilde{\I}}|$, we have:
    \begin{align*}
        |\Pi| &\leq (12\cdot(k + \tau^*)^2)^{\tau^*} + 12k(k+1) \cdot (12\cdot((k+1) + \tau^*)^2)^{\tau^*}\\
        &\leq (12\cdot(k + \tau^*)^2)^{\tau^*} + 12k(k+1) \cdot (12\cdot(k + (\tau^* + 1))^2)^{\tau^*}\\
        &\leq (12k(k+1) + 1 )\cdot (12\cdot(k + (\tau^* + 1))^2)^{\tau^*}\\
        &\leq (12\cdot(k + (\tau^* + 1))^2)^{\tau^* + 1}
    \end{align*}
    
    The third inequality follows from the second since $(12\cdot(k + \tau^*)^2)^{\tau^*} \leq (12\cdot(k + (\tau^* + 1))^2)^{\tau^*}$ and the final inequality follows as:
    \[
      12k(k+1) + 1 \leq 12\cdot (k+2)^2 \leq 12\cdot (k+ (\tau^* + 1))^2
    \] 
    This completes our proof by induction.
\end{proof}

\paragraph*{Running time}
\realizationtime*
\begin{proof}
    Our proof is very similar to that of Lemma~\ref{lma:realization_comp}.
    Let $c_1 \geq 1$, $c_2 \geq 1$, and $c_3 \geq 1$ denote constants which bound the running times of \algretire, \algcollision, and \algcleaning respectively: i.e., given an instance of total complexity $n$, we assume that \algretire runs in at most $c_1 \cdot n \log{n}$ time (Lemma~\ref{lma:retirement_time}); \algcollision in $c_2 \cdot \cdot n$ time (Lemma~\ref{lma:collision_time}), and \algcleaning in $c_3 \cdot \cdot k \cdot n$ time (Lemma~\ref{lma:cleaning_time}).
    Outside these subroutines and the recursive calls, note that \algcomputepi takes linear time; assume that it takes at most $c_0 \cdot n$ time where $c_0 \geq 1$.
    Let $c = \sum_{i=0}^{3}c_i$.
    We will show that given an instance $\I= (Z,\K,M,t)$, \algcomputepi runs in at most $(10^5c\cdot(k + \tokens{\I})^4)^{\tokens{\I}} \cdot n \log{n}$ time.
    As in Lemma~\ref{lma:realization_comp}, this suffices since $\tokens{\I} \in \Theta(k)$.

    When $\tokens{\I} = 1$, \algcomputepi executes only \algretire, and does so exactly once (see the first paragraph of the proof of Lemma~\ref{lma:realization_correct}).
    Since \algretire runs in $\order{n \log{n}}$ time (by Lemma~\ref{lma:retirement_time}), the base case is true.

    Assume our claim is true whenever $\tokens{\I} \leq \tau^*$ for some $\tau^* \in \naturals$; assume that in our input instance $\I$, we have $\tokens{\I} = \tau^* + 1$.
    If $\I' = (Z',\K',M',t')$ is the instance returned by \algretire on input $\I$, we know that $\tokens{\I'} \leq \tokens{\I} - 1 \leq \tau^*$ (by Observation~\ref{obs:tokens_reduce} (i)), $|\K'| = k$, and that $\sizeof{Z',\K'} \leq n$ (from Lemma~\ref{lma:retirement_comp}).
    By the induction hypothesis, we therefore infer that given $\I'$, \algcomputepi runs in time:
    \[
        T_1 \leq (10^5c\cdot(k + \tau^*)^4)^{\tau^*} \cdot n \log{n}
    \]

    Let $\widetilde{\instances}$ be the union of $\widetilde{\instances}(z,w)$ over all pairs $(z,w) \in (Z \setminus M) \times M$ and consider an $\widetilde{\I} = (\widetilde{Z},\widetilde{\K},\widetilde{M},\widetilde{t}) \in \widetilde{\instances}$.
    We have, from Observation~\ref{obs:tokens_reduce} (ii) and (iii), that $\tokens{\widetilde{\I}} \leq \tokens{\I} -1 \leq \tau^*$.
    Since $|\widetilde{\K}| \leq k + 1$ and $\sizeof{\widetilde{\I}} \leq 2048k^3 \cdot n$ by Lemmas~\ref{lma:collision_comp} and ~\ref{lma:cleaning_comp}, given $\widetilde{\I}$, \algcomputepi runs in time:
    \[
        T_2 \leq (10^5c\cdot((k+1) + \tau^*)^4)^{\tau^*} \cdot 2048k^3 \cdot n\log{n}
    \]
    As $|\widetilde{\instances}| \leq 12 \cdot k (k+1)$ (see Lemma~\ref{lma:realization_comp}), the total time $T$ required to compute $\Pi$ is at most
    \begin{align*}
        T &\leq c \cdot n + T_1 + 2048 k^3 \cdot T_2\\
        &\leq (c + (10^5c\cdot(k + \tau^*)^4)^{\tau^*} + 10^5k^4 \cdot (10^5c\cdot((k+1) + \tau^*)^4)^{\tau^*})\cdot n\log{n}\\
        &\leq (c + 10^5c + 10^5k^4)\cdot (10^5c\cdot(k+ (\tau^* + 1))^4)^{\tau^*}\cdot n\log{n}\\
        &\leq (10^5c\cdot(k + (\tau^* + 1))^4)^{\tau^* + 1}\cdot n\log{n}
    \end{align*}
    The last equality follows since $c + 10^5c + 10^5k^4 \leq 10^5c\cdot(k + (\tau^* + 1))^4$.
    This completes our inductive proof.
\end{proof}

As shown in at the start of this section (see Page~\pageref{lma:realization_time}, this proves the main theorem of this section. 

\discfpttheorem*

\section{EPTAS}\label{sec:eptas}
Using our algorithm for \SquarePacking which runs in time $2^{\O(L\log L)} n \log n$ time for \SquarePacking in a polygonal domain $P$ of complexity $n$ and diameter $L$, we now want a near-linear EPTAS that runs in $f(\frac{1}{\eps}) \cdot n \log n$ time for some function $f$.

\subsection{Reducing to trapezoids}\phantomsection\label{sec:reduction_eptas}

Our method follows the partitioning into bounded diameter regions and long trapezoids as described in Section~\ref{sec:overvieweptas} in the overview. In this section we first primarily point out arguments that need elaboration, and then show the correctness and analyze the runtime of the approach.

\noindent\textbf{Strips and buckets.} We will maintain the \emph{bucket} of the current vertex $v$ being processed. Recall that once an offset $\delta$ is selected, the bucket is the strip of width $\delta$ or $\frac{1}{\eps}$  that contains $v$ and which corresponds to the problem instance constructed by horizontal grid-shifting as in Hochbaum and Maass. We will identify each bucket with an integer, simply its index in the left-to-right ordering of buckets. Note that while we reset the width to $\delta$ after encountering a pair of vertices $u$ and $v$ with $x$-distance at least $3/\eps$, we keep incrementing the bucket index. For each bucket, we also store the length (either $\delta$ or $1/\eps$) and the leftmost $x-$coordinate.

\noindent\textbf{Sweeping for safety.} We need to perform several tasks using a sweep of $P$ with a vertical line. We start by sorting the vertices of $P$ in $x$-order, which we will treat as events for the sweeping algorithm.
During the sweep, we will maintain a binary tree of the edges in vertical order, much like that used in Bentley and Ottmann's \cite{BentleySweep} algorithm for line segment intersections. However, we will only include \emph{spanning edges}, as the purpose of this step is to identify which sections of the spanning edges are safe. Recall that a spanning edge is one that connects vertices that are separated by at least one strip, and a spanning edge is safe in a bucket if it is not one of the at most two spanning edges immediately above or below some vertex in this bucket.

\begin{figure}[ht]
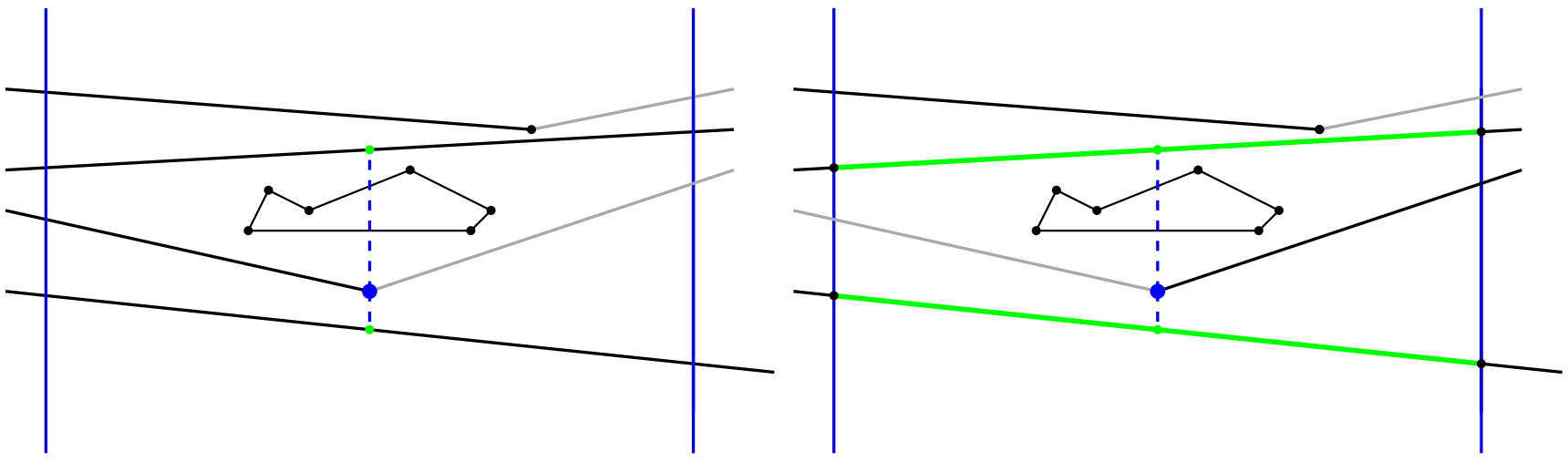

    \centering
    \includegraphics[width=0.4\linewidth,page=27]{reilly_figs.pdf}
    \includegraphics[width=0.4\linewidth,page=28]{reilly_figs.pdf}
    \caption{Left: Considering a blue vertex $v$, we identify two spanning edges that are adjacent to $v$ in vertical order, Right: marking the neighbors as safe for the current bucket and updating the binary tree of edges.}
    \label{fig:sweep_line_status}
\end{figure}

After identifying and storing the \emph{bucket} corresponding to the current vertex $v$, we identify which spanning edges $v$ lies between using a binary search on the binary tree. The (at most two) adjacent edges to $v$ will be marked as safe for this bucket, and the others are left unchanged. After identifying $v$'s vertical location relative to the spanning edges, we process the spanning edges incident on $v$. We remove spanning edges with $v$ as its rightmost endpoint from the binary tree, and add spanning edges with $v$ as its leftmost endpoint to the binary tree. We give an example in Figure~\ref{fig:sweep_line_status}.

In addition to the original vertices of $P$, we add $\O(n)$ degenerate vertices that are used to identify subproblems. After identifying which buckets are safe for the spanning edges, we add as vertices at the points of intersection between the spanning edges and the vertical boundary lines of the strip defining the safe bucket. Importantly, we only add these vertices to an edge $e$ if $e$ is safe for this bucket. For local edges, we also add vertices at points where edges cross the strip boundaries. Charging to the vertices of $P$, this incurs at most $\O(n)$ new vertices. 

With these new degenerate vertices now included in our representation of $P$, perform a trapezoidalization of $P$. We remove from $P$ all trapezoids with width larger than $\frac{1}{\eps}$. We pack squares in these long trapezoids separately, but in order to ensure independence of the subproblems we will shave 1 unit of width from each end of such a trapezoid. Thus the trapezoids we pack will have length at least $\frac{1}{\eps}-2$. For the remaining domain $P'$, we split by the bucket boundaries and perform the same procedure horizontally within each bucket, obtaining a collection $P''$ of regions, each of diameter at most $\O(1/\eps)$. As outlined in Section~\ref{sec:overvieweptas}, we run the algorithm in Theorem~\ref{thm:fpt} on each region. Assuming we have a solver for packing the long trapezoids as in Lemma~\ref{lma:trapezoid_solver}, we first prove the approximation guarantee, and then the runtime, of our algorithm.

\paragraph*{Correctness of the approximation guarantee}

From Hochbaum and Maass \cite{Hochbaum}, explicitly performing the grid-shifting technique with buckets of width $\frac{1}{\eps}$ gives a $1-O(\eps)$ approximation. Note that do not we use their algorithm directly as it is computationally inefficient for our claimed time bounds, and only use the arguments in their analysis.

It suffices to show that the first round of our reduction loses only a factor $\O(\eps))$, since we only apply the technique twice (once for each axis). For the analysis, we will assume that the polygon was split into more subproblems (thus incurring more loss) than in the algorithm: assume all bucket lines are enforced even in large trapezoids of the decomposition. Since large trapezoids are cut at bucketing lines, enforcing these extra lines can only lower the number of squares that can be packed, and thus we are over-counting the loss with this argument.

We will show that any square $s$ in an optimal solution is split by a bucket boundary in at most one shift $\delta \in [0,\frac{1}{\eps}-1]$. This would mean that the best shift splits at most $\eps \cdot \opt$ squares.

Consider the center point $c_s$ of square $s$, and let the nearest vertex by $x$-coordinate to $c_s$'s left be $u$ and the nearest vertex by $x$-coordinate to $c_s$'s right be $v$. If $u$ and $v$ are within $3/\eps$ of each other, then $\delta$ has not ``reset'' (i.e., the strips are width $1/\eps$), and thus the argument is identical to Hochbaum and Maass \cite{Hochbaum}. The fact that $s$ has $x$-diameter 1 and $\frac{1}{\eps}>1$, only vertical lines $x=\lfloor x(c_s)+.5 \rfloor \text{ (mod }\frac{1}{\eps})$ can pierce $s$ (adjusted for the beginning of this streak of bucketing). This is the only value of $\delta$ that can split $s$. 
    
If $u$ and $v$ have a gap greater than $3/\eps$, then either $c_s$ is within $1/\eps+1$ of exactly one of the two, or larger than $1/\eps-2$ distance from both. In the latter case, $s$ is safe and can never be split by a bucketing line. In the former case, we are in the same case as before since we are again in a bucketing zone, and thus at most one offset $\delta$ can get within 0.5 of $c_s$.

Since only an $\eps$ fraction of $\opt$ can be lost in this process, repeating this for the vertical direction and solving the subproblems loses only a $\O(\eps)$ approximation factor over the subproblem solvers.

\begin{figure}
    \centering
    \includegraphics[width=0.5\linewidth,page=32]{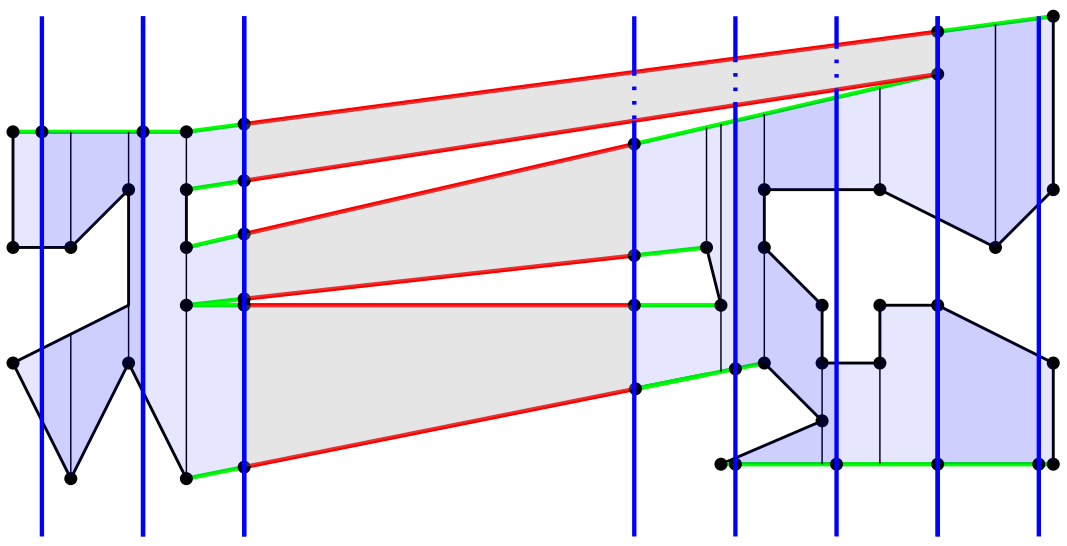}
    \caption{ After performing trapezoidalization, we split into subproblems. In blue, the bucket subproblems that get reduced again vertically. In grey, the large trapezoids that are solved by the trapezoid solver.}
    \label{fig:trapezoid_subproblems}
\end{figure}

\paragraph*{Runtime}

The runtime of the reduction procedure primarily relies on the ability to perform the bucketing efficiently. 

\begin{lemma}\phantomsection\label{lma:bucketing_time_eptas}
    For a given offset $\delta$, identifying the safe buckets for each spanning edge takes $\O(n \log n)$ total time.
\end{lemma}
\begin{proof}
    The bottleneck for this procedure are the binary tree operations. Whether a point lies above a line can be computed in $\O(1)$ time, so identifying the two spanning edges that a vertex $v$ lies between takes $\O(\log n)$ time. We insert the new edges in the exact same spot as their left vertex, which takes $\O(\log n)$ time for all of them. This amortizes to $\O(n \log n)$ overall.
\end{proof}

To complete the runtime analysis of the time taken to decompose $P$ into subproblems, observe the following. Identifying the safe sections of spanning edges and bucketing the  takes $\O(n \log n)$ time as per Lemma~\ref{lma:bucketing_time_eptas}. Performing trapezoidalization takes $\O(n \log n)$ time \cite{chan2026}. Removing the long trapezoids and restricting to buckets is equivalent to finding the union of the safe regions in the buckets. Thus we spend $\O(n \log n)$ for every pair of vertical and horizontal offsets, for a total of $\O(\eps^{-2}n \log n)$. This decomposition procedure runtime is dominated by the time taken to pack the regions and the long trapezoids as we outline in Section~\ref{sec:overvieweptas}, so the overall runtime is as claimed, and all that remains to prove is Lemma~\ref{lma:trapezoid_solver}.

\subsection{Solving Trapezoids}\phantomsection\label{sec:trapezoids_eptas}

To find an estimate for the number of squares to pack into a trapezoid $T$, we use techniques from \cite{socg26}. For efficiency, we express the differences resulting from the fact that our problem is a \emph{packing} problem instead of the \emph{covering} problem solved in \cite{socg26}. 

We will modify $T$ in a way where $F_T$, the \emph{feasible packing region}, remains equivalent after our modification. The new resulting $T'$ will possibly have smaller diameter, so in the case that the diameter is less than $\frac{1}{\eps}$ we can approximate the packing with the FPT-in-diameter algorithm. If the diameter is large, then the analysis from \cite{socg26} will apply. In this section, \opt will denote the optimum value of \SquarePackingEstimate in $T$.

\begin{figure}[ht]
    \centering
    \includegraphics[width=0.1\linewidth,page=62]{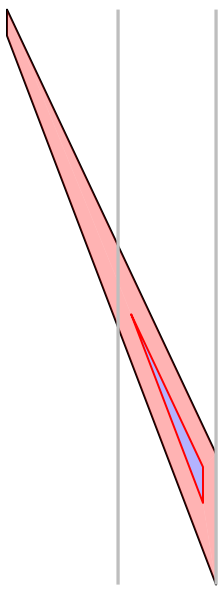}
    \caption{Example of reducing the diameter of the trapezoid $T$. The strip of interest is shown with grey vertical lines.}
    \label{fig:reducing_trapezoid}
\end{figure}

 To start the modification, identify the leftmost and rightmost points in $F_T$. If $F_T$ is empty, then we cannot pack any squares, so we just return 0. Otherwise, we take $T'$ to be the intersection of $T$ with the vertical strip that extends .5 on either side of $F_T$, as in Figure~\ref{fig:reducing_trapezoid}.

\begin{observation}
    For any set of squares $\S$, $\S$ can be packed in $T$, if and only if $\S$ can be packed in $T'$. 
\end{observation}
\begin{proof}
    This holds by construction, since $F_{T'} = F_{T}$ and $\S$ is only a valid square packing in $T$ ($T'$) if the squares are disjoint and lie inside of the feasible packing region of $T$ ($T'$).
\end{proof}

Under this transformation, we can show that splitting $T'$ into width $\frac{1}{\eps}$ regions in $T'$ only loses a factor $\O(\eps)$, as in Lemmas 19 and 20 of \cite{socg26}. We will state this in terms of a \EMPH{section} $C$ which is defined as the intersection of a vertical strip of width $\frac{1}{\eps}$ with $T'$. 

\begin{lemma}[Analogous to Lemma 19 of \cite{socg26}]\label{lma:splitting_lines}
    Fix a section $C \subset T'$. The number of squares of $\opt$ that lie completely in $C$ is at least $\Omega(\frac{1}{\eps})$ times as large as the number of squares of $\opt$ properly intersected by $\partial C$.   
\end{lemma}
\begin{proof}
    Let $\ell_i^{(1)}$ and $\ell_i^{(2)}$ denote the lengths of the left and right vertical sides of $C$. We know that at most $\lceil \ell_i^{(1)} \rceil + \lceil \ell_i^{(2)} \rceil$ squares of $\opt$ can be pierced by the vertical sides, and since the remaining sections of $\partial C$ are inherited from $T'$, we have that the total number of squares properly intersected by $\partial C$ is at most $\lceil \ell_i^{(1)} \rceil + \lceil \ell_i^{(2)} \rceil$. 

    By the construction of $T'$, we are guaranteed that there must be points of $F_{T
    }$ within 0.5 of the left and right vertical sides of $C$. Specifically, by the definition of the Minkowski sum and the existence of points of $F_{T'}$ at these points, if the vertical chord of $T'$ through some point $p \in F_{T'}$ has length $\ell_p$, then we can pack $\lceil \ell_p -1 \rceil$ squares along the vertical chord. Taking chords evenly spaced by one, starting $.5$ to the right of the left side of $T'$, we get that the number of squares that can be packed in $C$ with this method is $\Omega(\frac{\lceil \ell_i^{(1)} \rceil + \lceil \ell_i^{(2)} \rceil}{2}(\frac{1}{\eps}-1))$. As, $\lceil \ell_i^{(1)} \rceil + \lceil \ell_i^{(2)} \rceil$ is within a $\O(\frac{1}{\eps}$) factor of the number of squares in our packing, the lemma holds.
\end{proof}

Lemma~\ref{lma:splitting_lines} allows us to treat our $T'$ the same way as \cite{socg26} treat their trapezoids. In particular, in the places of the case analysis where splitting lines incur an additive cost of $\eps \opt$ to their solution, we incur a subtractive cost of $\eps \opt$.  For the remainder of this section, we will refer to $T'$ simply as $T$.

Aamand, Abrahamsen, Browne, Goswami, Kasturirangan, Kleist, Mitchell, and Polishchuk \cite[Section B.3]{socg26} split their evaluation of trapezoids into 4 cases which depend on the slopes of the non-parallel sides and the lengths $\ell_1,\ell_2$ of the parallel sides. Assume wlog that $\ell_1 \leq \ell_2$.
\begin{itemize}
    \item \textbf{Case A}: One slope is in [-2,2] and $\ell_2 \geq \frac{1}{\eps}$
    \item \textbf{Case B}: One slope is in [-2,2] and $\ell_2 \leq \frac{1}{\eps}$
    \item \textbf{Case C}: Both slopes are in $(-\infty,-2)$ or both are in $[2,\infty)$
    \item \textbf{Case D}: One slope is in $(-\infty,-2]$ and the other is in $[2,\infty)$
\end{itemize}

\begin{figure}[ht]
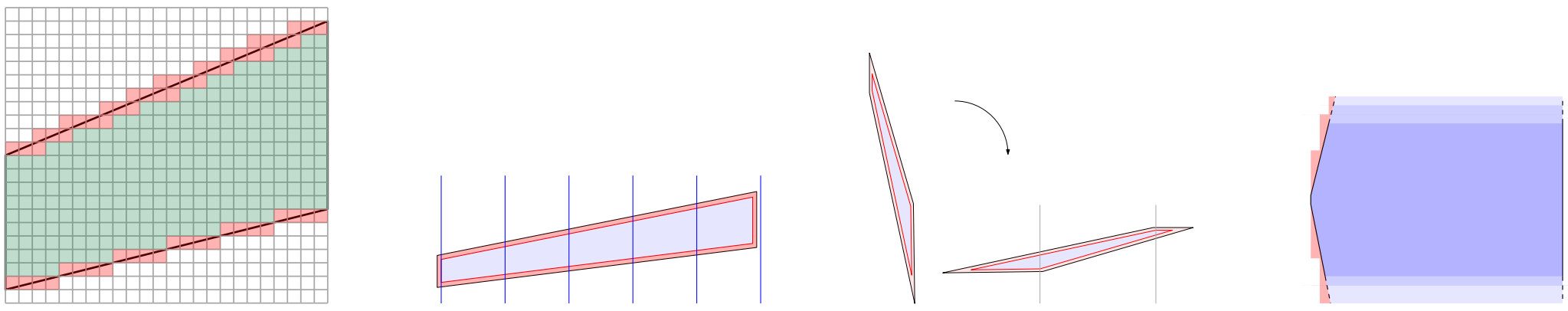

    \centering
    \includegraphics[width=0.2\linewidth,page=33]{reilly_figs.pdf}
    \hspace{.05\linewidth}
    \includegraphics[width=0.2\linewidth,page=34]{reilly_figs.pdf}
    \hspace{.05\linewidth}
    \includegraphics[width=0.2\linewidth,page=35]{reilly_figs.pdf}
    \hspace{.05\linewidth}
    \includegraphics[width=0.2\linewidth,page=36]{reilly_figs.pdf}
    \caption{Far Left: an example of Case A. Middle Left: an example of Case B, with $F$ in blue. Middle Right: an example Case C with $F$ in blue. Far Right: a partial figure of Case D, since the diverging slopes make it much much taller than it is wide.}
    \label{fig:trapezoid_cases}
\end{figure}

We give an example of each case in Figure~\ref{fig:trapezoid_cases}

We note the differences in each case:

In \textbf{Case A}, instead of using $A:=\text{area}(T)$ as a lower bound, we must use it as an upper bound for the number of squares that can be packed. Since the squares of the integer grid that lie entirely within $T$ form a valid square packing, we instead want to estimate the number of these interior cells, not the number of cells intersecting $T$. Using the parameter $\alpha$ as in the notation of \cite{socg26}, we have that $A-\alpha \eps \leq \opt \leq A$, so we can report the value $A-\alpha \eps$ as our estimator $\lambda$.

In \textbf{Case B}, we use largely the same machinery, but require a preliminary check that a large number of squares can be packed inside of $T$ to begin with. This can be done quickly by checking whether the trapezoid $F_T$ corresponding to the \emph{feasible packing regions} of $T$ has $x$-diameter at least $\frac{1}{\eps}$. If not, then by $\ell_1 \leq \ell_2 \leq \frac{1}{\eps}$ and the slope restriction, $F$ has diameter $\O(\frac{1}{\eps})$ and we can apply our FPT-in-diameter algorithm in Theorem~\ref{thm:fpt}.

From here, we proceed as in Case B of \cite{socg26}. Using the exact same sampling technique and analysis, we get an estimate $\lambda'$ with $\opt \leq \lambda' \leq (1+c\eps) \opt$ for some constant $c$. Since we seek an underestimate (our problem is a maximization problem, not a minimization problem), we return estimator $\lambda = \frac{\lambda'}{1+c\eps}  = (1-O(\eps))\opt$.

In \textbf{Case C}, we will rotate 90 degrees and consider the same split into 3 parts as in \cite{socg26}, but with a caveat. While the argument that the splitting lines carries over directly thanks to our Lemma~\ref{lma:splitting_lines}, it will be necessary to reapply the transformation from $T$ to $T'$ again within the subcases to use Cases A, B, or D. Otherwise, the argument is exactly the same reduction to the other cases.

\textbf{Case D}, like A, ensures that the area is large in comparison to the boundary, and thus provides a $1-O(\eps)$ approximation with the same argument.

In all 4 cases, we get an estimator which is less than $\opt$ and at least $(1-O(\eps)) \opt$.

\paragraph*{Runtime} We have shown the correctness above in each of the 4 cases. Now it suffices to show the runtime of our trapezoid estimator.
\begin{proof}
    [Proof of Lemma~\ref{lma:trapezoid_solver}] It suffices to show that our runtime is $\eps^{-4} \cdot f(4,\frac{1}{\eps})$ in all 4 cases. In cases A and D, we simply need to compute the area of $T$, and then perform a simple division to get the estimate, which takes constant time.
    
    In case B, we need to perform a Minkowski sum between a square and a trapezoid, taking $\O(1)$ time. We then perform a series of $\frac{1}{\eps}$ runs of the input algorithm $\A$. In the worst case, this is $\eps^{-4}$ runs of $\A$, followed by a series of $\eps^{-4}$ multiplications and additions for the final estimate. This case is the bottleneck, either in itself or as a subroutine of case C, and takes $\eps^{-4} f(4,\frac{1}{\eps})$ time overall.

    In case C, we also perform a Minkowski sum in $\O(1)$ time and check the 3 lengths to see which of the previous cases to reduce to. This only requies $\O(1)$ time to decide, with the remaining runtime belonging to the other method(s). 
\end{proof}

This completes the proof of Theorem~\ref{thm:eptastheoremestimate}. If we want to solve \SquarePacking, we show:

 \eptastheoremexplicit*
\begin{proof}
 First, we compute an estimate using Theorem~\ref{thm:eptastheoremestimate}. The only places where this algorithm did not explicitly construct the squares of interest are in large trapezoids. This requires modification of our Lemma~\ref{lma:trapezoid_solver}. After finding the \emph{feasible packing region} $F$, we either have to use an area estimate ({Cases A, D and subcases of C}) or use a small sample of $F$ for which explicit construction is used to estimate the rest ({Case B and subcases of C}). In the area-based cases, returning the square lattice points that lie in $F$ as square centers suffices, and each can be reported in amortized $\O(1)$ time. In the sampling case, we can run the explicit algorithm from Theorem~\ref{thm:fpt} on all instances instead of just the sample. In both cases, we can charge the work of these instances to \opt and match the stated time bound.
\end{proof}

\bibliography{arxiv_bib}

\end{document}